\documentclass[%
 reprint,
 amsmath,amssymb,
 aps,
]{revtex4-2}

\usepackage{graphicx}
\usepackage{dcolumn}
\usepackage{bm}
\usepackage{hyperref}

\usepackage{subcaption}
\usepackage{xcolor}

\newcommand{\Edft}{E_{\mathrm{DFT}}}
\newcommand{\Ennp}{E_{\mathrm{NNP}}}
\newcommand{\Fdft}{F_{\mathrm{DFT}}}
\newcommand{\Fnnp}{F_{\mathrm{NNP}}}

\begin{document}

\preprint{APS/123-QED}

\title{High-Dimensional Neural Network Potentials for Silicon/Graphene  Interfaces, Graphene, and Bulk Silicon}

\author{Rumana Hasan}
\email [Contact author: ]{rh432@njit.edu}
\author{Dibakar Datta}%
 \email [Contact author: ]{dibakar.datta@njit.edu}
\affiliation{%
Department of Mechanical and Industrial Engineering, 
New Jersey Institute of Technology, 
Newark, NJ 07102, USA.\\
}%




\date{\today}

\begin{abstract}

Interfaces between dissimilar materials govern the structural, mechanical, and transport properties of many functional devices. Silicon/graphene heterostructures are promising for energy storage, as graphene can provide mechanical confinement and conductive pathways while accommodating structural changes in Si. Their atomistic description is nevertheless challenging: the interfacial region combines disordered Si, graphitic carbon, lattice defects, and heterogeneous Si--C and van der Waals interactions, while density-functional theory (DFT), although accurate, is restricted to small systems and short timescales. To address this, we develop three high-dimensional neural network potentials (HDNNPs) based on atom-centered symmetry functions for amorphous Si/graphene interfaces, graphene, and bulk Si, trained on DFT and \textit{ab initio} molecular dynamics reference data. The datasets comprise 4811, 5346, and 4200 configurations, respectively, sampled between 300 and 1600~K from pristine and defective structures, including monolayer graphene with divacancy, single-vacancy, and Stone--Wales defects, bilayer graphene in three stackings, amorphous Si interfaced with each graphene structure, and crystalline Si with interstitial and vacancy defects. The descriptor, network, and optimizer settings of each potential are selected through a sequential five-stage hyperparameter screening, which shows that the optimal angular exponents, symmetry-function scaling, cutoff function, cutoff radius, and Kalman-filter parameters are system dependent. The final potentials achieve test root-mean-square errors of 0.989, 0.724, and 4.268~meV/atom for energies and 155.0, 66.2, and 128.2~meV\,\AA$^{-1}$ for forces for the Si/graphene, graphene, and bulk-Si models, respectively, with small generalization gaps. Validation on independent structures shows that test-level accuracy is retained for configurations whose local environments are represented in the reference data, whereas larger deviations arise for multilayer graphene, double interfaces, and new defect combinations that are absent from the training data. These results establish the HDNNPs as reliable models for Si/graphene interfaces, graphene, and bulk Si within their reference domain, providing a foundation for large-scale atomistic simulations at near-DFT accuracy. Because their accuracy is governed primarily by the coverage of the reference data, the HDNNPs can be improved systematically by extending these data without modifying the network architecture.

\end{abstract}

\maketitle


\section{Introduction}
\label{sec:introduction}

Accurate atomistic modeling requires an interatomic description that combines high predictive fidelity with computational efficiency over the length and time scales relevant to materials phenomena. Density-functional theory (DFT) and ab initio molecular dynamics (AIMD) simulations provide accurate potential-energy surfaces (PESs), but their high computational cost limits simulations to tens of picoseconds and a few thousand atoms, thereby limiting the investigation of long-time or large-scale phenomena \cite{kohn1965self}. Empirical potentials, including Lennard-Jones \cite{fennell2006ewald}, AIREBO \cite{stuart2000reactive}, embedded-atom-method \cite{daw1984embedded}, Tersoff \cite{tersoff1988new}, and OPLS-AA \cite{jorgensen1984optimized,jorgensen1996development} formulations, are much faster but rely on fixed functional forms with parameters fitted to experimental or AIMD data. Their rigid structure often limits flexibility, leading to reduced accuracy in chemically or structurally complex environments. Moreover, their development is time-consuming, requiring extensive fitting to a predefined functional form that may not suit all conditions. These limitations have motivated the development of machine learning interatomic potentials (MLIPs), which offer a flexible, data-driven architecture to represent PESs with near-DFT accuracy. By learning directly from reference datasets, MLIPs capture complex energy landscapes and enable molecular dynamics simulations of large systems, being orders of magnitude faster than DFT. 

Because MLIPs learn interatomic interactions from reference data, their development and reliability depend strongly on the quality, diversity, and coverage of the underlying datasets. Computational repositories supporting this development include the Materials Project, AFLOWLIB, NOMAD and its artificial-intelligence toolkit, JARVIS, the Open Quantum Materials Database (OQMD), Open Materials 2024, Alexandria, LeMat-Bulk, Lemat-traj, MatPES, Materials Project Trajectory (MPtrj) dataset, Graph Networks for Materials Exploration (GNoME) dataset, and Open Molecules 2025 \cite{jain2013commentary,curtarolo2012aflowlib,draxl2018nomad,sbailo2022nomad,choudhary2020joint,kirklin2015open,barroso2024open,ghahremanpour2018alexandria,siron2025lemat,ramlaoui2025lemat,kaplan2025foundational,deng2023chgnet,merchant2023scaling,levine2025open}, and by experimental resources such as the Inorganic Crystal Structure Database (ICSD), Cambridge Structural Database, Crystallography Open Database, and High Throughput Experimental Materials Database \cite{hellenbrandt2004inorganic,groom2016cambridge,gravzulis2009crystallography,zakutayev2018open}. These collections span crystalline, molecular, biomolecular, complex, and electrolyte systems, but their breadth does not replace a reference set matched to a task-specific model and electronic-structure description \cite{behler2021four,bartok2018machine}. Much computational reference information originates from DFT packages: VASP, Gaussian, CP2K, and Quantum ESPRESSO \cite{PhysRevB.54.11169,harl2010assessing,frisch2009gaussian,kuhne2020cp2k,giannozzi2009quantum}. By employing DFT calculations, these databases model electronic structures and build PES for a wide range of structures.

\begin{table*}[t]
\caption{
Machine-learning interatomic potentials developed for, or applied to,
interfaces, heterostructures, and grain boundaries.
}
\label{tab:interface_mlips_2020_2026}

\scriptsize
\setlength{\tabcolsep}{3.5pt}
\renewcommand{\arraystretch}{1.05}

\begin{ruledtabular}
\begin{tabular}{llcl}

\textbf{Interface/material system} &
\textbf{MLIP} &
\textbf{Year} &
\textbf{Reference} \\

\hline

Ni--Bi grain-boundary interfaces
& Data-driven machine-learning potential
& 2020
& \cite{korolev2020accelerated} \\

Graphene/borophene lateral heterostructures
& Moment Tensor Potential (MTP)
& 2020
& \cite{mortazavi2020machine} \\

Ge/GaAs interface
& SNAP and hybrid SNAP
& 2021
& \cite{wyant2021machine} \\

Graphene/borophene lateral heterostructures
& MTP
& 2021
& \cite{mortazavi2021first} \\

CdS/CdTe heterostructure
& NNP
& 2022
& \cite{su2022exploring} \\

Graphene grain boundaries
& Gaussian Approximation Potential (GAP-SUM)
& 2023
& \cite{guo2023small} \\

Li$_7$La$_3$Zr$_2$O$_{12}$/LiCoO$_2$ solid--solid interface
& Behler--Parrinello NNP
& 2024
& \cite{kim2024probing} \\

$\alpha$-Fe grain boundaries
& MTP
& 2024
& \cite{ito2024machine} \\

MoS$_2$/WS$_2$ lateral heterostructure
& DeepPot-SE (DeePMD-kit/DP-Gen)
& 2024
& \cite{liu2024first} \\

Defected bilayer graphene interfaces
& NequIP
& 2024
& \cite{ying2024effect} \\

Al-, Zr-, Mo-, and Au/diamond interfaces
& MTP
& 2024
& \cite{adnan2024thermal} \\

GaN/diamond interfaces
& Neuroevolution Potential (NEP)
& 2025
& \cite{sun2025heat} \\

Si/diamond interface
& MTP
& 2025
& \cite{rajabpour2025accurate} \\

Cu/diamond interfaces
& NEP
& 2025
& \cite{sun2025comprehensive} \\

Multilayer TMD heterostructures
& Dispersion-aware Behler--Parrinello NNP
& 2025
& \cite{shaidu2025transferable} \\

Pt(111)/electrolyte interface
& Hybrid dielectric-response MLP
& 2025
& \cite{zhu2025machine} \\

Li-metal/liquid- and solid-electrolyte interfaces
& MTP within the HAML framework
& 2025
& \cite{lai2025machine} \\

Graphene/$h$-BN van der Waals heterostructure
& NEP4
& 2025
& \cite{liang2025probing} \\

GaN/AlN heterostructures
& MTP
& 2025
& \cite{zhou2025thermal} \\

Li-metal/ethylene-carbonate interfaces
& GPR-assisted ANN (GPR--ANN)
& 2025
& \cite{yeu2025scalable} \\

Si/AlN heterointerfaces
& Physics-informed neural-network atomic potential (NNAP)
& 2026
& \cite{chen2026atomic} \\

$h$-BN/graphene lateral heterostructures
& NEP
& 2026
& \cite{wang2026machine} \\

MoS$_2$/WS$_2$ heterostructures
& NequIP
& 2026
& \cite{zhao2026intermediates} \\

Pt(111)/water electrochemical interface
& DP$\chi$
& 2026
& \cite{chen2026dpchi} \\

Au/Cu/Rh(111)--aqueous NaCl interfaces
& MACE with active learning
& 2026
& \cite{mathanker2026estimating} \\

SrTiO$_3$ grain boundaries
& Allegro with minima-hopping method (MHM–Allegro)
& 2026
& \cite{chou2026predicting} \\

Na-cathode/solid-electrolyte interfaces
& Fine-tuned CHGNet
& 2026
& \cite{shin2026machine} \\

Graphene/metallene lateral interfaces
& Pretrained MatterSim-v1 (M3GNet)
& 2026
& \cite{bagheri2026lateral} \\

Twisted graphene, $h$-BN, and MoS$_2$ bilayers
& Fine-tuned MACE
& 2026
& \cite{tran2026fine} \\

Nanocrystalline Si grain boundaries
& GAP and MACE
& 2026
& \cite{rezgui2026phonon} \\

Electrified interfaces
& Multiple potential-aware MLIP approaches
& 2026
& \cite{aouichaoui2026machine} \\

\end{tabular}
\end{ruledtabular}
\end{table*}

Beyond the coverage of the reference data, the representation of atomic environments is another central component of MLIP construction. Available descriptors include atom-centered symmetry functions (ACSFs) \cite{behler2011atom}, smooth overlap of atomic positions (SOAP)\cite{bartok2013representing}, many-body tensor representations \cite{huo2022unified}, Coulomb \cite{rupp2012fast}, sine and Ewald-sum matrices \cite{faber2015crystal}, bispectrum features \cite{bartok2010gaussian,thompson2015spectral}, weighted ACSFs \cite{gastegger2018wacsf}, atomic cluster expansion \cite{drautz2019atomic}, moment tensors \cite{shapeev2016moment}, graph descriptors \cite{xie2018crystal}, and composition-based Magpie descriptors \cite{ward2016general}. Physics-informed approaches include atomistic neural-network formulations \cite{pun2019physically} and neural networks constrained by governing equations \cite{raissi2019physics}. These representations differ in how they encode locality, symmetry, chemical identity, and many-body structure. A variety of open-source software packages and computational libraries have been developed to generate numerical descriptors suitable for materials data analysis and machine-learning applications. Notable examples include DScribe \cite{himanen2020dscribe}, Magpie \cite{ward2016general}, matminer \cite{ward2018matminer}, pymatgen \cite{ong2013python}, JARVIS-Tools \cite{choudhary2020joint}, ChemML \cite{haghighatlari2020chemml}, QML \cite{christensen2017qml}, librascal \cite{musil2021efficient}, featomic \cite{bigi2026metatensor}, Amp \cite{khorshidi2016amp}, n2p2 \cite{behler2007generalized, singraber2019library}, \ae{}net \cite{artrith2016implementation}, PyXtal\_FF \cite{yanxon2021pyxtal_ff}, FitSNAP \cite{rohskopf2023fitsnap}, PACE \cite{lysogorskiy2021performant}, ACEpotentials.jl \cite{witt2023acepotentials}, and QUIP \cite{klawohn2023gaussian}. 

Since the advent of MLIPs, neural network architectures have been widely employed to represent the potential energy surface. Early neural-network potentials (NNPs) employed feed-forward neural networks to represent potential-energy surfaces, but their application was largely restricted to relatively small systems because of limitations associated with system-size dependence and the treatment of fundamental atomic symmetries \cite{behler2007generalized,behler2016perspective,behler2021four}. The introduction of high-dimensional neural-network potentials (HDNNPs) by Behler and Parrinello marked a major conceptual advance by expressing the total energy as a sum of environment-dependent atomic contributions, thereby enabling HDNNPs to be applied to systems containing arbitrary numbers of atoms \cite{behler2007generalized}. In HDNNPs, each atomic environment is represented by atom-centered symmetry functions (ACSFs), which encode local structural information while preserving translational, rotational, and permutational invariance \cite{behler2011atom}. This local, symmetry-preserving formulation transformed neural-network potentials from models primarily suited to small systems into scalable interatomic potentials capable of describing complex and multicomponent systems such as interfaces, amorphous systems, and organic--inorganic hybrid systems \cite{behler2021four,kim2024probing,gabardi2015microscopic,eckhoff2019molecular}. This expanded capability has enabled HDNNPs to be applied across diverse molecular and materials systems, including water, metals, alloys, oxides, MOFs, NiTi martensite, and boron carbide \cite{morawietz2013density,schran2020automated,schran2021transferability,montero2024comparing,ghorbanfekr2020insights,tokita2025free,abedi2023high,artrith2011high,eckhoff2019molecular,tayfuroglu2025modeling,watanabe2021high,akhmerov2024neural,marchand2022machine,varughese2024active,omranpour2025high,jarovs2026high,sheikhi2025development}. These studies demonstrate the broad applicability of HDNNPs across chemically and structurally complex systems.

Among the complex environments accessible to MLIPs, heterogeneous interfaces present a particularly demanding atomistic modeling problem because they combine chemically and structurally distinct material domains. Interfaces between dissimilar materials play a decisive role in determining the structural, mechanical, electronic, and transport properties of heterogeneous systems and functional devices including energy-storage devices, electrochemical and catalytic systems, photovoltaic devices, and thermal-management applications \cite{su2022exploring,wyant2021machine,huang2019surface,pan2020structural,xie2020surface,chen2020electrolyte,basu2018utilizing}. Unlike bulk phases, where atomic environments are comparatively regular, interfacial regions may exhibit local strain, structural reconstruction, defects, and changes in bonding that arise from chemical and structural mismatch between the constituent materials. These effects make the atomic-scale description of interfaces substantially more challenging than that of the individual bulk phases. Si/graphene systems are representative of this complexity and have attracted considerable interest, particularly in Si/graphene heterostructure where graphene can provide mechanical confinement and conductive pathways while accommodating structural changes in Si \cite{basu2018utilizing,zhou2019atomic,cong2021characteristics,chang2023defect}. At the atomic scale, however, the coexistence of structurally disordered Si, graphitic carbon environments, defects, and heterogeneous Si--C interactions produces a broad configurational space that requires an accurate and transferable description of the interatomic interactions. Table~\ref{tab:interface_mlips_2020_2026} summarizes the recent development and application of machine-learning interatomic potentials for interfaces, heterostructures, and grain boundaries. The reported studies span a broad range of material systems, including metallic and semiconductor interfaces, two-dimensional heterostructures, solid-state battery interfaces, electrochemical interfaces, and grain boundaries, reflecting the growing role of MLIPs in chemically and structurally heterogeneous environments \cite{korolev2020accelerated,mortazavi2020machine,wyant2021machine,mortazavi2021first,su2022exploring,guo2023small,kim2024probing,ito2024machine,liu2024first,ying2024effect,adnan2024thermal,sun2025heat,rajabpour2025accurate,sun2025comprehensive,shaidu2025transferable,zhu2025machine,lai2025machine,liang2025probing,zhou2025thermal,yeu2025scalable,chen2026atomic,wang2026machine,zhao2026intermediates,chen2026dpchi,mathanker2026estimating,chou2026predicting,shin2026machine,bagheri2026lateral,tran2026fine,rezgui2026phonon,aouichaoui2026machine}. Early interface-focused studies employed approaches such as SNAP, Gaussian approximation potentials, moment tensor potentials, and conventional neural-network potentials, whereas more recent work increasingly adopts equivariant graph neural networks, neuroevolution potentials, MACE, NequIP, CHGNet, and other pretrained or fine-tuned atomistic models. These potentials have been used to investigate interfacial energetics, structure prediction, thermal transport, mechanical response, ion transport, electrochemical behavior, defect formation, and interfacial reconstruction at length and time scales that are generally inaccessible to direct first-principles simulations. 

Building upon these advances in HDNNPs, the present work develops three system-specific HDNNPs for Si/graphene interfaces, graphene, and bulk Si using reference configurations generated from DFT and AIMD simulations. The settings of each potential are selected through a sequential hyperparameter screening, and the resulting models are assessed against DFT energies and forces and on independent structures outside the training data. The article is organized as follows. Section~\ref{sec:methodology} describes the construction of the atomic systems, the DFT and AIMD calculations, the generation and preprocessing of the reference datasets, the ACSFs representation and HDNNP formulation, the hyperparameter optimization and final training procedure. Section~\ref{sec:results} presents the hyperparameter screening results, the accuracy of the HDNNPs, and their performance on the independent validation set. Section~\ref{sec:conclusion} summarizes the principal findings and outlines directions for extending the reference data. Additional structural models, dataset distributions, screening results, and the DFT works of separation are provided in the Supplemental Material.

\section{Methods}
\label{sec:methodology}

Three separate high-dimensional neural-network potentials (HDNNPs) were developed for (i) Si/graphene interfaces, (ii) graphene, and (iii) bulk Si. The workflow comprised construction of representative atomic systems, generation of density-functional-theory (DFT) energies and forces through static calculations and ab initio molecular dynamics (AIMD), conversion and subsampling of the resulting configurations, representation of local atomic environments by atom-centered symmetry functions (ACSFs) \cite{behler2011atom}, and system-specific optimization and training of the HDNNPs. Atomic structures were visualized and constructed with VESTA \cite{momma2011vesta}, DFT and AIMD calculations were performed with VASP \cite{PhysRevB.54.11169}, configuration data were processed with the Atomic Simulation Environment (ASE) \cite{larsen2017atomic}, and the HDNNPs were trained with n2p2 \cite{singraber2019library,singraber2019parallel}.

\subsection{Construction of atomic systems}
\label{subsec:atomic_systems}

\subsubsection{Graphene structures}
\label{subsec:Graphene structures}

\begin{figure}[!htbp]
\centering
\includegraphics[width=\linewidth]{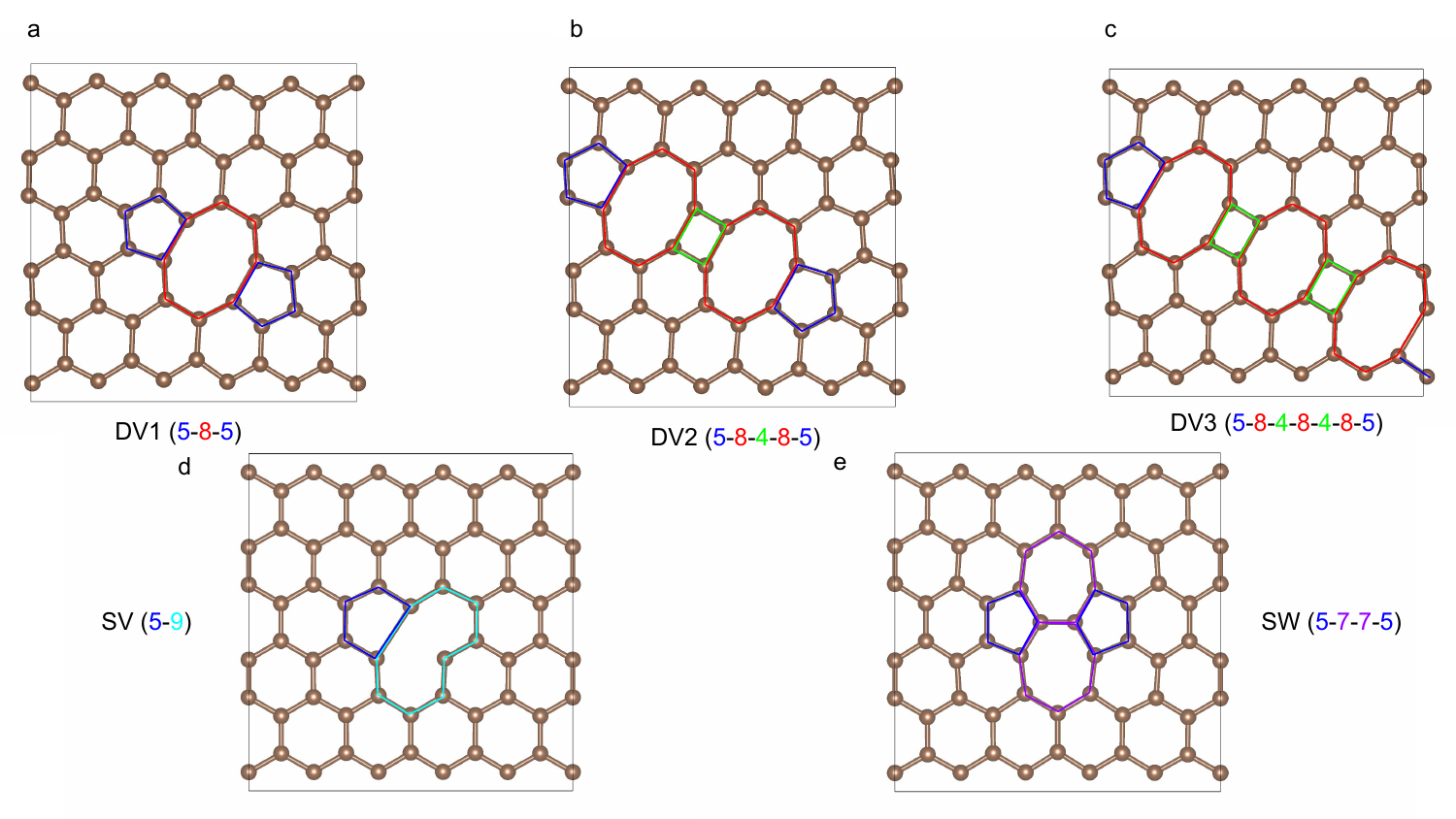}
\caption{\label{fig:graphene_defect}Point defects introduced into monolayer graphene: (a) one divacancy DV1 (5-8-5), (b) two divacancies DV2 (5-8-4-8-5), (c) three divacancies DV3 (5-8-4-8-4-8-5), (d) a single vacancy SV (5-9), and (e) a Stone--Wales defect SW (5-7-7-5). The non-hexagonal rings created by each defect are highlighted.}
\end{figure}

The four-atom graphene unit cell was obtained from the Materials Project (mp-937760) \cite{jain2013commentary}. A $5\times3\times1$ unit cell transformation in VESTA produced a 60-atom pristine monolayer with in-plane dimensions $a=12.28$~\AA{} and $b=12.76$~\AA{} (Fig. S1). Five defective monolayers were generated from this structure. Three divacancy structures were formed by removing one, two, or three adjacent carbon pairs and are denoted DV1 (5--8--5), DV2 (5--8--4--8--5), and DV3 (5--8--4--8--4--8--5), respectively. The corresponding cells contain 58, 56, and 54 C atoms. A single-vacancy (SV) structure containing 59 C atoms was obtained by removing one carbon atom, while a Stone--Wales (SW) defect was produced by rotating a C--C bond by $90^{\circ}$ without changing the 60-atom composition (Fig.~\ref{fig:graphene_defect}).

Three 120-atom bilayers were constructed from the pristine monolayer. In AA stacking, atoms in the upper layer were placed directly above those in the lower layer. Two AB variants were formed by translating the upper layer by 1.22805~\AA{} along the $x$ direction (AB-X), corresponding to half of the 2.45610~\AA{} non-bonded C--C distance or by 1.41765~\AA{} along the $y$ direction (AB-Y), corresponding to the bonded C--C distance. The initial interlayer separation was 3.5~\AA{} (Fig. S2). The graphene structures were constructed as listed in Table~\ref{tab:configs}. The nine graphene systems used for dataset generation therefore comprised pristine, DV1, DV2, DV3, SV, and SW monolayers together with AA, AB-X, and AB-Y bilayers (Figs.~\ref{n2p2_graphene_SiC} and S7). 

\begin{table}[!t]
\caption{Supercell dimensions, atom counts, and lattice parameters of the
graphene and silicon structures used to build the interface systems. All cells
are orthogonal ($\alpha=\beta=\gamma=90^{\circ}$). c-Si refers to crystalline silicon and a-Si refers to amorphous silicon.}
\label{tab:configs}
\begin{ruledtabular}
\begin{tabular}{lccc}
System & Supercell & Atoms & $a$, $b$, $c$ (\AA) \\
\colrule
Monolayer pristine & $5\times3\times1$ & C$_{60}$  & 12.28, 12.76, 4.00 \\
Monolayer DV1      & $5\times3\times1$ & C$_{58}$  & 12.28, 12.76, 4.00 \\
Monolayer DV2      & $5\times3\times1$ & C$_{56}$  & 12.28, 12.76, 4.00 \\
Monolayer DV3      & $5\times3\times1$ & C$_{54}$  & 12.28, 12.76, 4.00 \\
Monolayer SV       & $5\times3\times1$ & C$_{59}$  & 12.28, 12.76, 4.00 \\
Monolayer SW       & $5\times3\times1$ & C$_{60}$  & 12.28, 12.76, 4.00 \\
Bilayer AA         & $5\times3\times2$ & C$_{120}$ & 12.28, 12.76, 8.00 \\
Bilayer AB-X       & $5\times3\times2$ & C$_{120}$ & 12.28, 12.76, 8.00 \\
Bilayer AB-Y       & $5\times3\times2$ & C$_{120}$ & 12.28, 12.76, 8.00 \\
c-Si (mp-149)    & $2\times2\times2$ & Si$_{64}$ & 10.88, 10.88, 10.88 \\
c-Si (mp-149)    & $2\times2\times1$ & Si$_{32}$ & 10.88, 10.88, 5.44 \\
a-Si             & $2\times2\times2$ & Si$_{64}$ & 10.88, 10.88, 10.88 \\
c-Si (mp-92)     & $3\times3\times2$ & Si$_{72}$ & 14.23, 14.23, 5.32 \\
c-Si (mp-92)     & $3\times3\times1$ & Si$_{36}$ & 14.23, 14.23, 2.66 \\
\end{tabular}
\end{ruledtabular}
\end{table}

\subsubsection{Silicon structures}

Crystalline Si structures were obtained from the Materials Project entries mp-149 (cubic) and mp-92 (tetragonal) \cite{jain2013commentary}. The silicon supercells were constructed as listed in Table~\ref{tab:configs}. For the bulk-Si HDNNP dataset, the c-Si 64-atom cell was used as the pristine structure. An interstitial structure was formed by adding one Si atom as the 65th atom, and an SV structure was formed by removing the 57th atom, leaving 63 atoms (Fig. S3).

A $2\times2\times2$ supercell of mp-149 containing 64 atoms (c-Si) and having $a=b=c=10.88$~\AA{} was used as the starting structure for modeling amorphous Si (Table~\ref{tab:configs}). Amorphous Si was generated from this 64-atom crystalline cell by a melt--quench procedure (Fig. S4) \cite{chan2019first}. The crystal was heated to 2500~K, a temperature above the melting point of silicon (1684.15~K) \cite{gayler1938melting,chan2019first}, and then subsequently quenched to 300~K. Each AIMD stage comprised 5000 steps with a 1~fs time step in the canonical ($NVT$) ensemble \cite{sharma2021understanding,basu2018utilizing}, with temperature controlled by a Nos\'e--Hoover thermostat \cite{martyna1992nose}. The quenched structure was then relaxed at fixed cell shape and volume until the magnitude of the residual force satisfied the 0.02~eV~\AA$^{-1}$ convergence criterion. The pair-correlation function of the relaxed structure retains a sharp first-neighbor peak at 2.36~\AA\ and a broadened second-neighbor peak at 3.84~\AA\ but lacks the third-neighbor peak and long-range order of c-Si, confirming the formation of amorphous Si (Fig.~S4 and Supplementary Note~1).

\subsubsection{Si/graphene interfaces}

\begin{figure*}[!htbp]
  \centering
  \includegraphics[width=\textwidth]{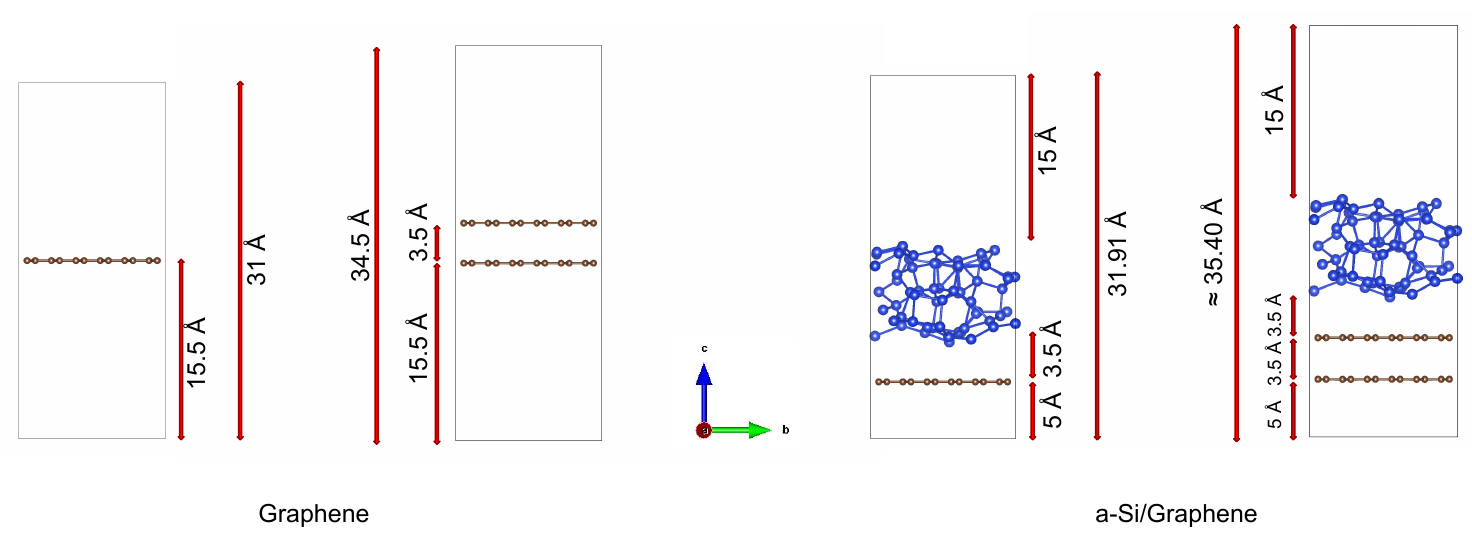}
  \caption{Construction of the graphene and Si/graphene interfaces used for dataset generation.}
  \label{n2p2_graphene_SiC}
\end{figure*}

\begin{figure*}[!htbp]
    \centering
    \begin{subfigure}{.33\textwidth}
        \centering
        \includegraphics[width=\linewidth]{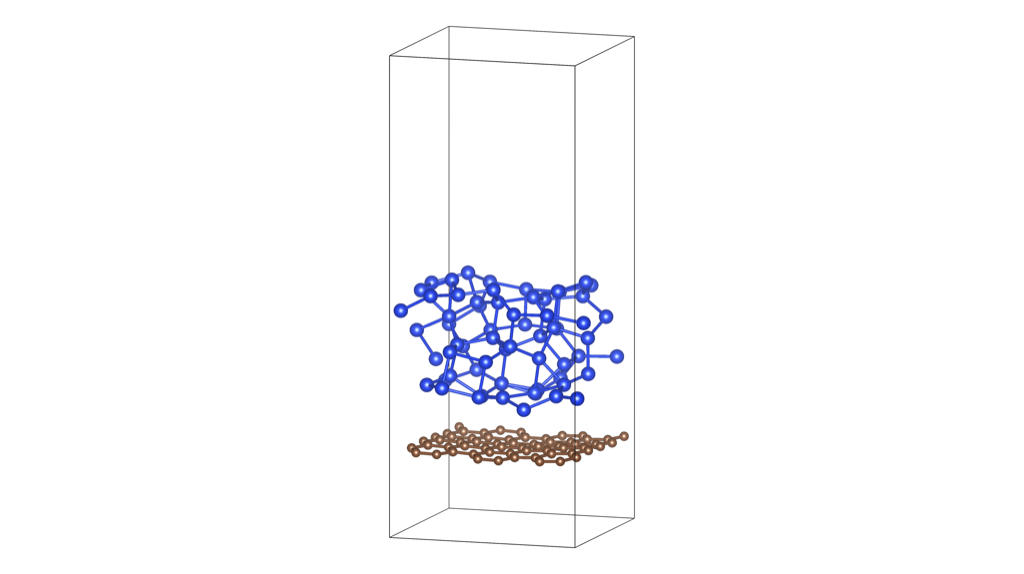}
        \caption{a-Si$_{64}$/Monolayer Pristine}
        \label{fig:sic-a}
    \end{subfigure}%
    \hfill
    \begin{subfigure}{.33\textwidth}
        \centering
        \includegraphics[width=\linewidth]{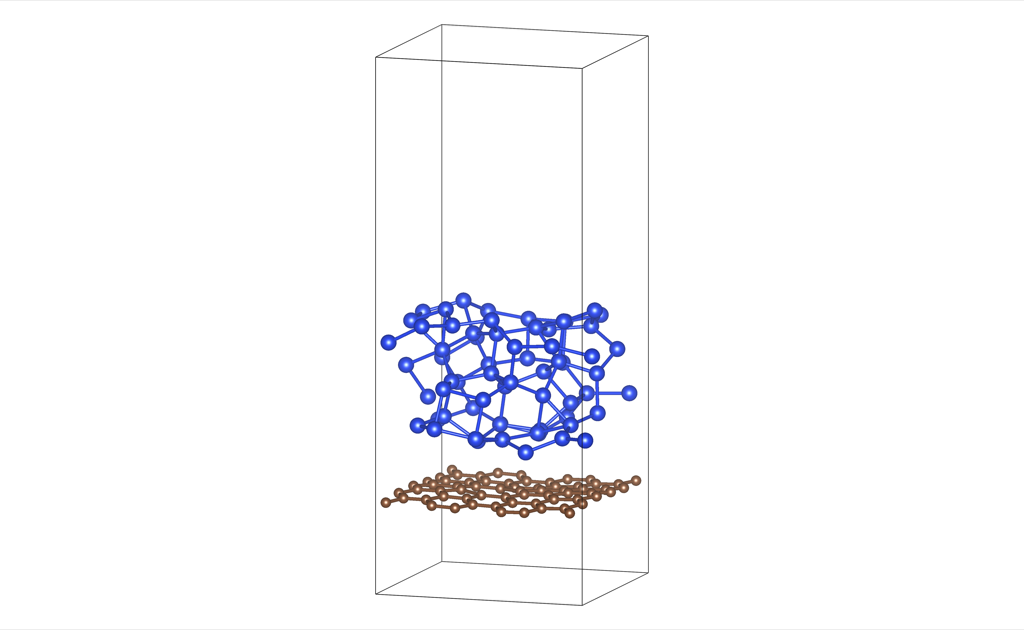}
        \caption{a-Si$_{64}$/Monolayer DV1}
        \label{fig:sic-b}
    \end{subfigure}%
    \hfill
    \begin{subfigure}{.33\textwidth}
        \centering
        \includegraphics[width=\linewidth]{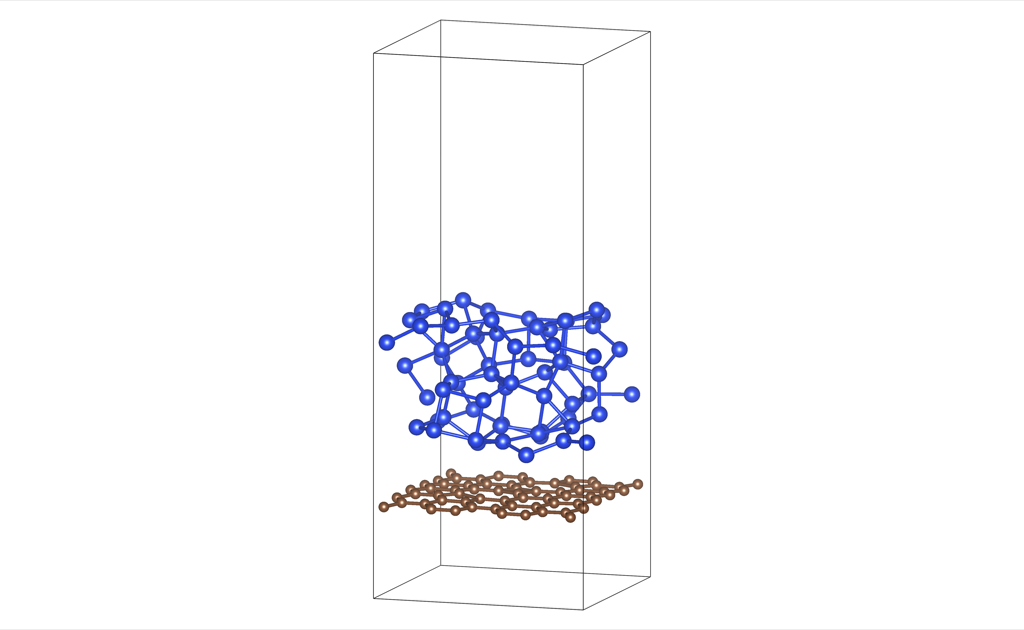}
        \caption{a-Si$_{64}$/Monolayer DV2}
        \label{fig:sic-c}
    \end{subfigure}%
    \hfill
    \begin{subfigure}{.33\textwidth}
        \centering
        \includegraphics[width=\linewidth]{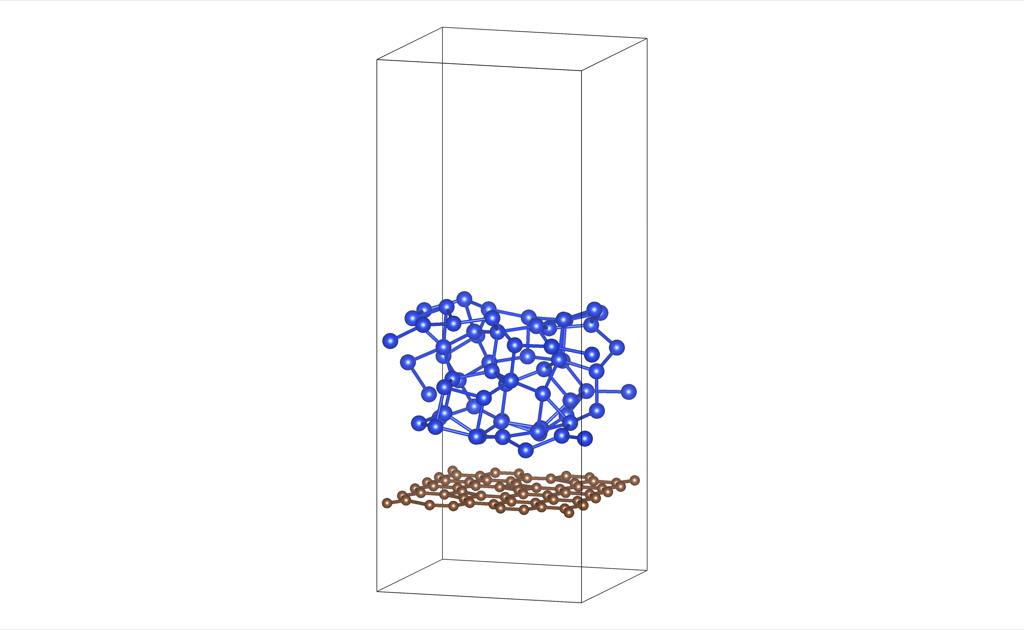}
        \caption{a-Si$_{64}$/Monolayer DV3}
        \label{fig:sic-d}
    \end{subfigure}%
    \hfill
    \begin{subfigure}{.33\textwidth}
        \centering
        \includegraphics[width=\linewidth]{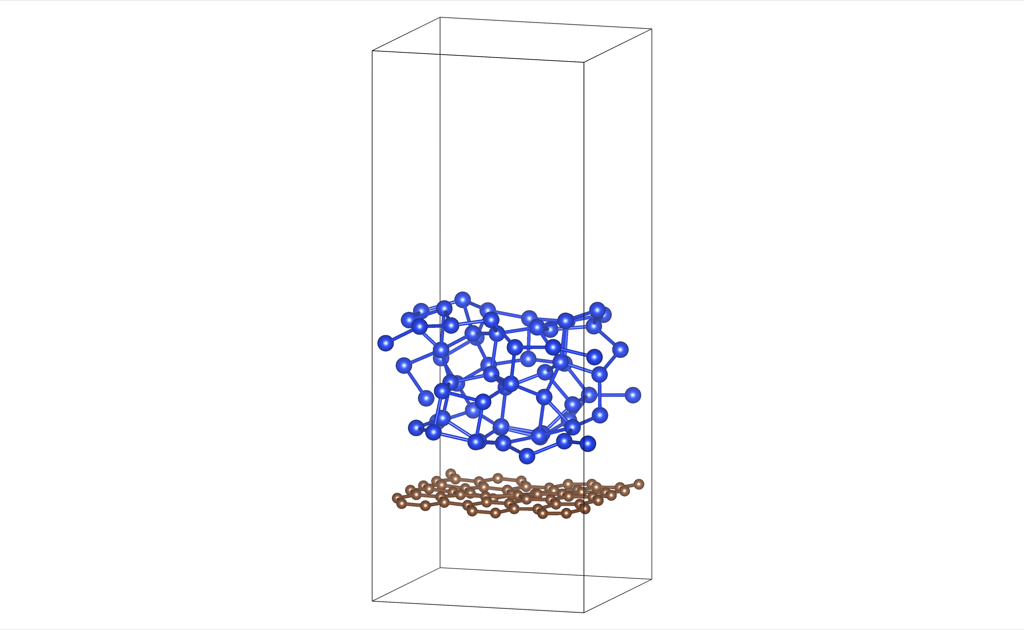}
        \caption{a-Si$_{64}$/Monolayer SV}
        \label{fig:sic-e}
    \end{subfigure}%
    \hfill
    \begin{subfigure}{.33\textwidth}
        \centering
        \includegraphics[width=\linewidth]{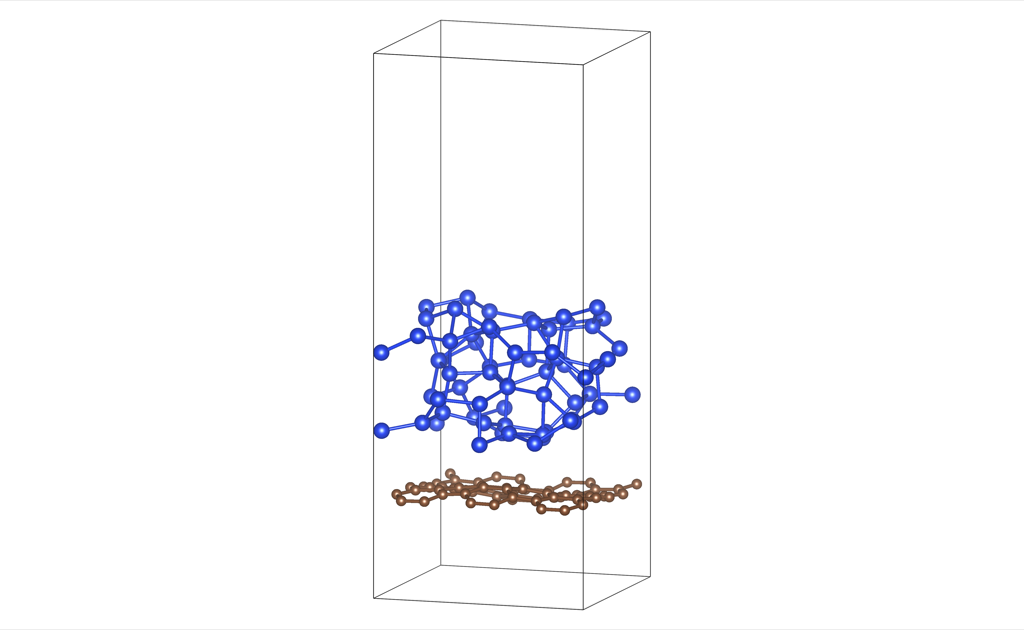}
        \caption{a-Si$_{64}$/Monolayer SW}
        \label{fig:sic-f}
    \end{subfigure}%
    \hfill
    \begin{subfigure}{.33\textwidth}
        \centering
        \includegraphics[width=\linewidth]{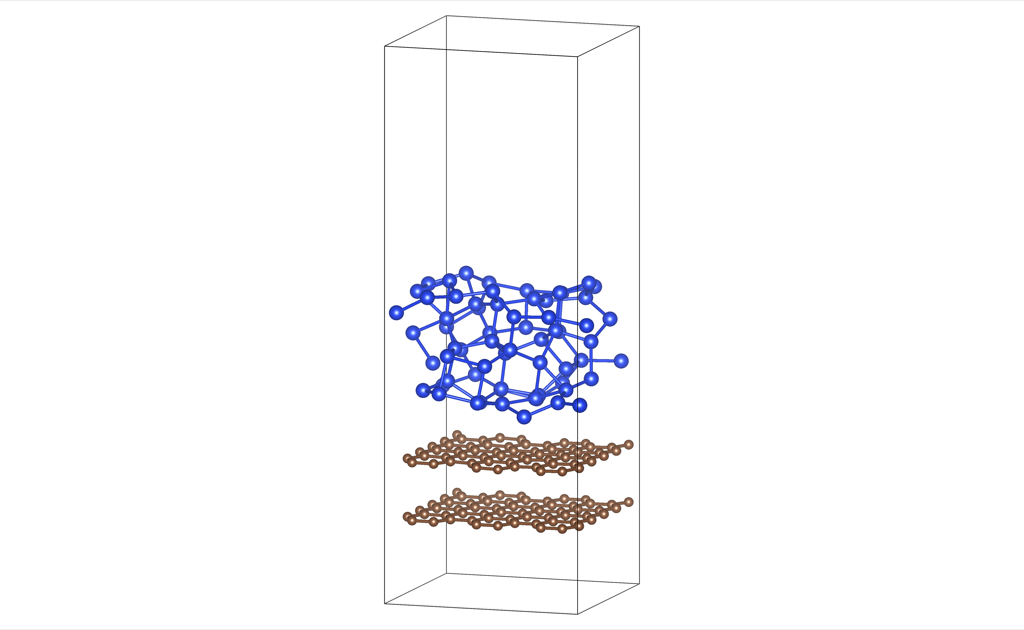}
        \caption{a-Si$_{64}$/Bilayer AA}
        \label{fig:sic-g}
    \end{subfigure}%
    \hfill
    \begin{subfigure}{.33\textwidth}
        \centering
        \includegraphics[width=\linewidth]{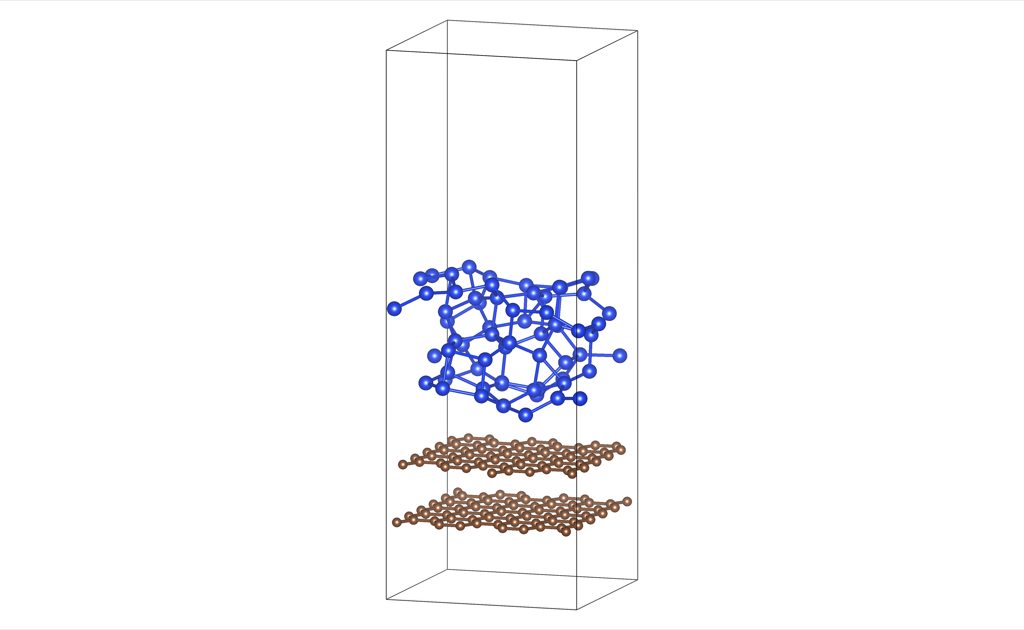}
        \caption{a-Si$_{64}$/Bilayer AB-X}
        \label{fig:sic-h}
    \end{subfigure}
    \hfill
    \begin{subfigure}{.33\textwidth}
        \centering
        \includegraphics[width=\linewidth]{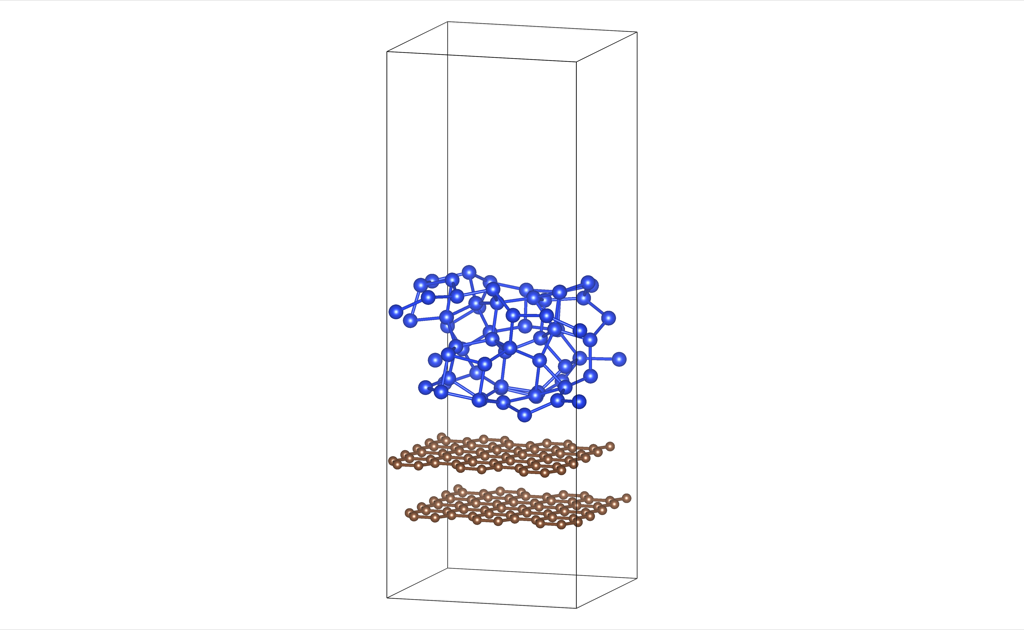}
        \caption{a-Si$_{64}$/Bilayer AB-Y}
        \label{fig:sic-i}
    \end{subfigure}%
    \caption{The nine DFT-optimized amorphous Si/graphene interface structures (brown, C; blue, Si) used to generate the dataset by AIMD.}
    \label{n2p2_sic}
\end{figure*}

The Si/graphene interfaces were constructed from the 64-atom amorphous-Si and the same nine graphene structures defined in Sec.~\ref{subsec:Graphene structures}. These systems comprised a-Si$_{64}$ interfaced with the six monolayers (pristine, DV1, DV2, DV3, SV, and SW) and the three bilayers (AA, AB-X, and AB-Y). An initial separation of 3.5~\AA{} was imposed between Si and graphene and between the two graphene sheets in bilayer systems. The Si and graphene constituents were optimized before assembly, after which each combined interface was optimized at fixed cell shape and volume. A 15~\AA{} vacuum region along the surface-normal direction separated neighboring periodic images of an interface slab. For isolated slabs, the corresponding vacuum thickness was 12~\AA{}. Nine amorphous silicon/graphene interface systems were built for dataset generation (Figs.~\ref{n2p2_graphene_SiC} and \ref{n2p2_sic}).

Additional crystalline-Si/graphene interfaces were constructed for the work-of-separation calculations. The mp-149-derived structures included Si$_{64}$ and Si$_{32}$ slabs with in-plane dimensions $10.88\times10.88$~\AA$^2$, while the mp-92-derived structures included Si$_{72}$ and Si$_{36}$ slabs with in-plane dimensions $14.22\times14.22$~\AA$^2$ (Table~\ref{tab:configs}). These crystalline slabs were combined with pristine or divacancy-containing monolayer graphene as specified for each interface. The amorphous-Si series additionally included the pristine, DV1, DV2, DV3, SV, and SW monolayers and the three bilayer stackings. Altogether, these combinations yielded sixteen heterostructures for the work-of-separation study (Figs. S5 and S6).

\subsection{DFT and AIMD calculations}
\label{subsec:dft_aimd}

All first-principles calculations were performed with the Vienna \emph{Ab Initio} Simulation Package (VASP)~\cite{PhysRevB.54.11169,kresse1996efficiency,harl2010assessing}. The valence states were expanded in a plane-wave basis and the core--valence interaction was described with the projector augmented-wave method \cite{blochl1994projector,kresse1999ultrasoft}. Exchange and correlation were treated with the Perdew--Burke--Ernzerhof (PBE) generalized-gradient approximation \cite{perdew1996generalized}. A plane-wave cutoff energy of 520~eV and Gaussian smearing with a width of 0.05~eV were used throughout. Geometry optimizations relaxed atomic positions at fixed cell shape and volume. The settings that differ among the three material domains are summarized below.

The graphene calculations were spin polarized and used a $3\times3\times1$ $\Gamma$-centered grid with a $k$-point spacing of 0.03~\AA$^{-1}$. The structural relaxations used electronic and force thresholds of $10^{-5}$~eV and 0.02~eV~\AA$^{-1}$, respectively. To avoid interactions between periodic images (neighboring slabs), a 15.5~\AA{} vacuum layer was applied normal to the graphene sheets (Figs.~\ref{n2p2_graphene_SiC}). Dispersion in the bilayer systems was described by the zero-damping DFT-D3 method \cite{grimme2010consistent}. AIMD calculations were performed on each DFT-optimized structure shown in Fig. S7 for approximately 2~ps with a 1~fs time step in the $NVT$ ensemble at 300, 900, and 1500~K. The AIMD electronic threshold was $10^{-4}$~eV, with all other settings retained from the corresponding DFT calculation. The same settings were used for the independent graphene DFT predictions described in Sec.~\ref{subsec:independent_validation}.

AIMD for pristine, interstitial, and single-vacancy bulk Si shown in Fig. S3 used non-spin-polarized calculations, a $1\times1\times1$ $\Gamma$-centered grid, and a $k$-point spacing of 0.030~\AA$^{-1}$. The electronic and force convergence parameters were $10^{-4}$~eV and $0.02$~eV~\AA$^{-1}$, respectively. Configurations were generated at 300, 600, 900, 1000, 1200, 1500, and 1600~K. The same settings were used for the independent bulk-Si DFT predictions described in Sec.~\ref{subsec:independent_validation}.

For construction of amorphous Si (Fig. S4), the melt--quench AIMD calculations used a $3\times3\times3$ $\Gamma$-centered $k$-point grid, corresponding to a $k$-point spacing of 0.03~\AA$^{-1}$, and a self-consistent-field convergence threshold of $10^{-5}$~eV. The fixed-cell relaxation used the same electronic-structure settings and a force threshold of 0.02~eV~\AA$^{-1}$.

All Si/graphene calculations were spin polarized. The optimized structures used to initiate AIMD were obtained with a $3\times3\times1$ $\Gamma$-centered $k$-point grid, a $k$-point spacing of 0.03~\AA$^{-1}$, an electronic convergence threshold of $10^{-5}$~eV, and a force threshold of 0.02~eV~\AA$^{-1}$. Dispersion interactions were treated with the nonlocal van der Waals density functional (vdW-DF) \cite{dion2004van,roman2009efficient,klimevs2011van}. AIMD was then performed on each DFT-optimized structure shown in Fig. \ref{n2p2_sic} in the $NVT$ ensemble using a Nos\'e--Hoover thermostat and a 1~fs time step. The monolayer interfaces were simulated for approximately 1.5~ps and the bilayer interfaces for approximately 0.8~ps at 300, 600, 900, 1200, and 1500~K. The AIMD electronic threshold was $10^{-4}$~eV; the remaining electronic-structure settings were unchanged from the preceding DFT calculations. The same settings were used for the independent Si/graphene DFT predictions described in Sec.~\ref{subsec:independent_validation}.

\subsection{Work of separation}
\label{subsec:wsep_method}

The work of separation was evaluated from single-point calculations on each optimized Si/graphene interface and on the two constituent slabs obtained from that interface (Figs. S5 and S6). The isolated slabs retained the interface in-plane dimensions. For an interface of area $A=ab$, the work of separation was calculated as
\begin{equation}
 W_{\mathrm{sep}}=
 \frac{E_{\mathrm{Gr}}+E_{\mathrm{Si}}-E_{\mathrm{Si/Gr}}}{A},
 \label{eq:wsep}
\end{equation}
where $E_{\mathrm{Gr}}$, $E_{\mathrm{Si}}$, and $E_{\mathrm{Si/Gr}}$ are the DFT total energies of the isolated graphene slab, isolated Si slab, and combined interface, respectively~\cite{sharma2021understanding,basu2018utilizing}. Energies and areas were converted consistently to report $W_{\mathrm{sep}}$ in J~m$^{-2}$. These calculations used the spin-polarized Si/graphene settings described in Sec.~\ref{subsec:dft_aimd}, including the nonlocal van der Waals functional, a $3\times3\times1$ $\Gamma$-centered grid, a $k$-point spacing of 0.03~\AA$^{-1}$, an electronic threshold of $10^{-5}$~eV, a force threshold of 0.02~eV~\AA$^{-1}$, and a 15~\AA{} vacuum region for the combined interface. The resulting DFT works of separation of the Si/graphene interfaces are given in Fig.~S6 and Table~S1 (Supplementary Note~2).

\subsection{Dataset generation and preprocessing}
\label{subsec:datasets}

\begin{figure*}[!htbp]
    \centering
    \begin{minipage}{0.32\textwidth}
        \centering
        \subcaption{}
        \includegraphics[width=\linewidth]{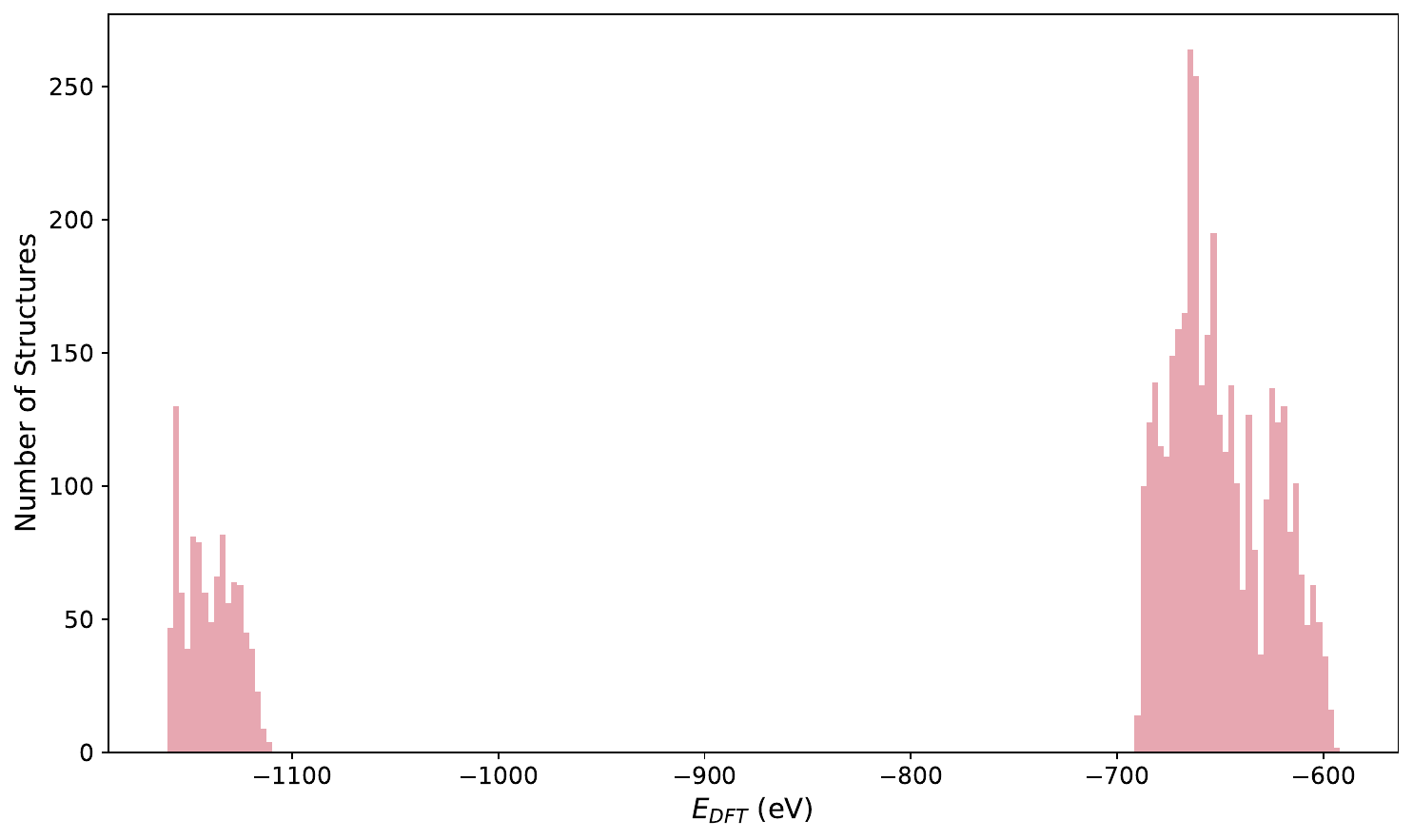}
    \end{minipage}
    \hfill
    \begin{minipage}{0.32\textwidth}
        \centering
        \subcaption{}
        \includegraphics[width=\linewidth]{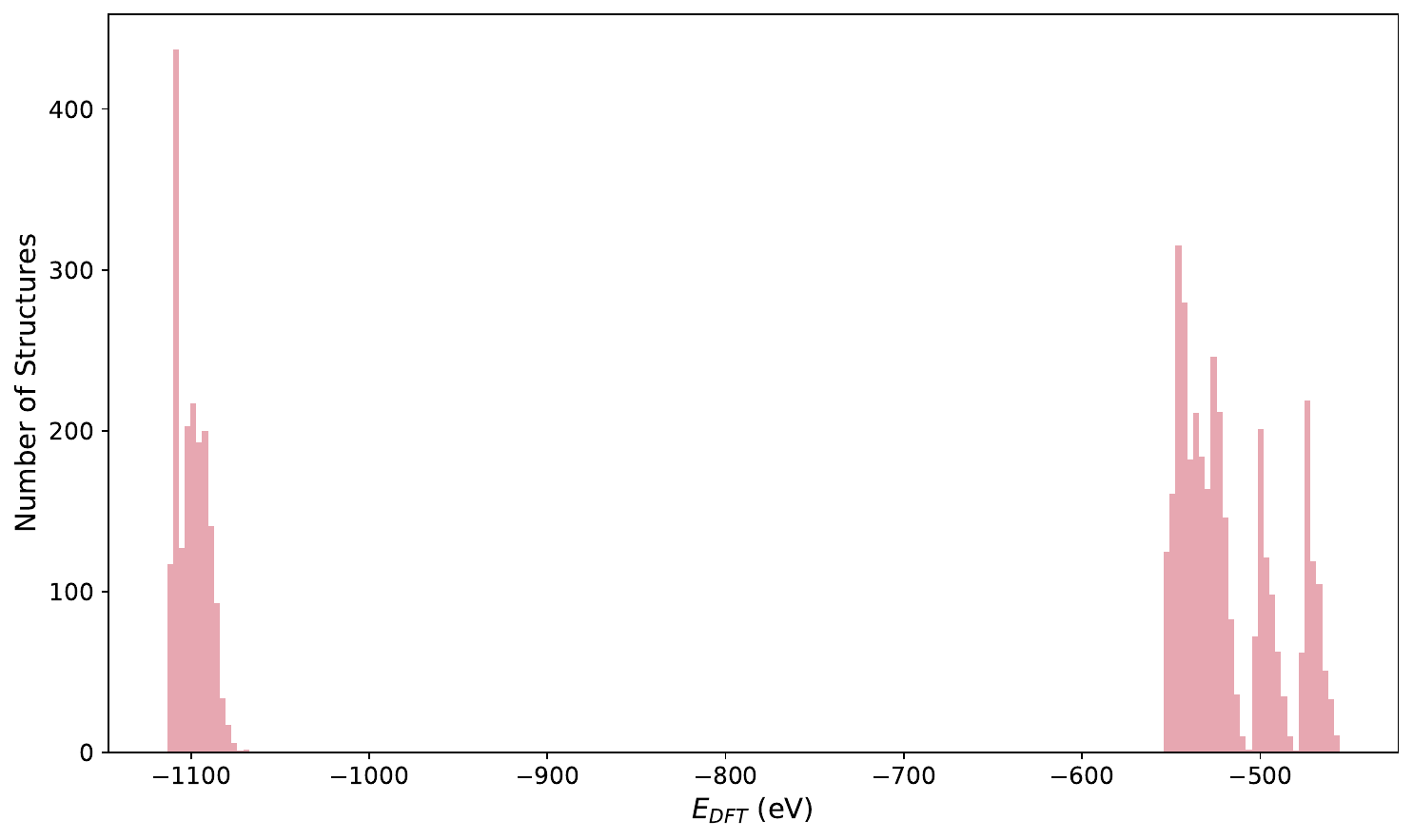}
    \end{minipage}
    \hfill
    \begin{minipage}{0.32\textwidth}
        \centering
        \subcaption{}
        \includegraphics[width=\linewidth]{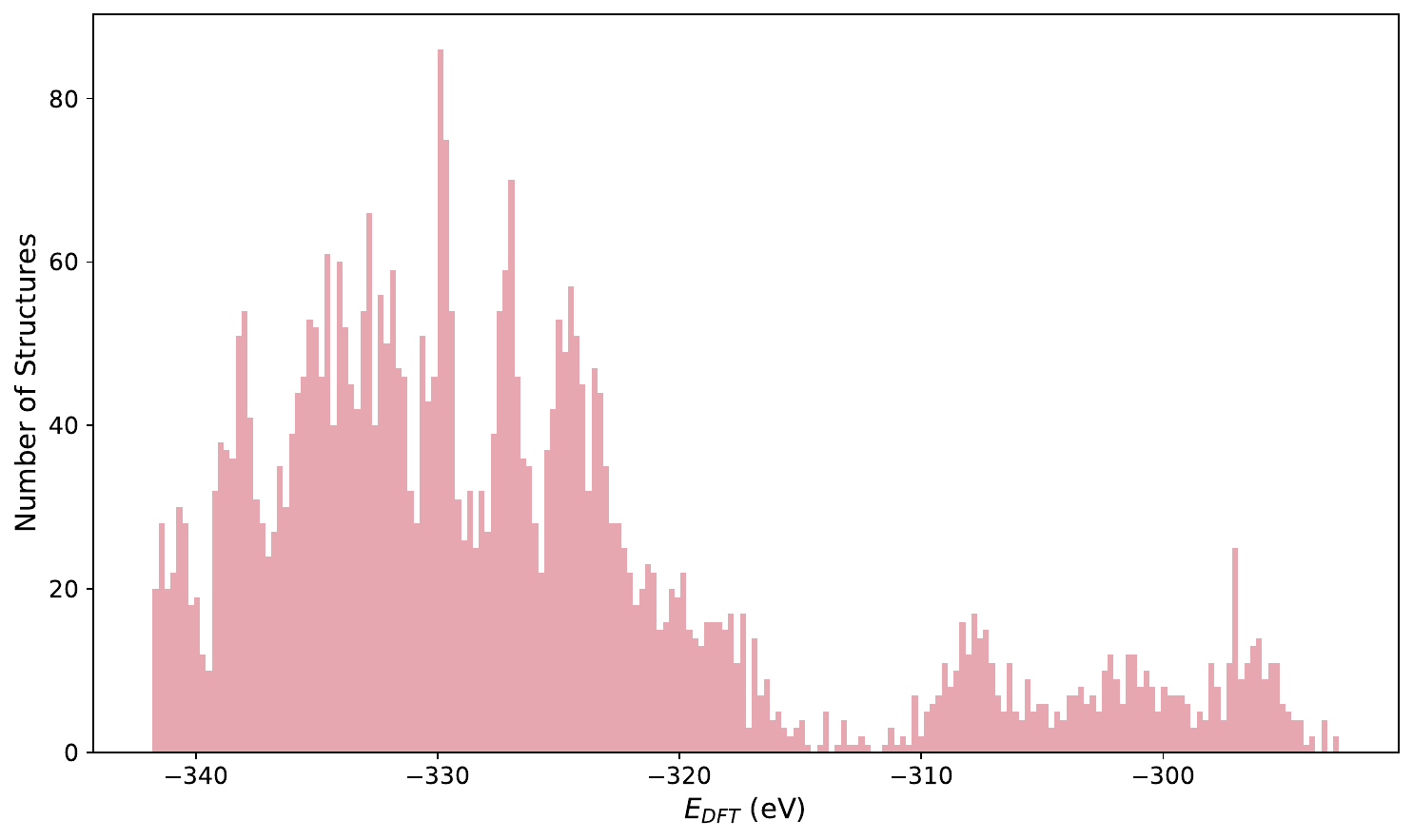}
    \end{minipage}
    \hfill
    \begin{minipage}{0.32\textwidth}
        \centering
        \subcaption{}
        \includegraphics[width=\linewidth]{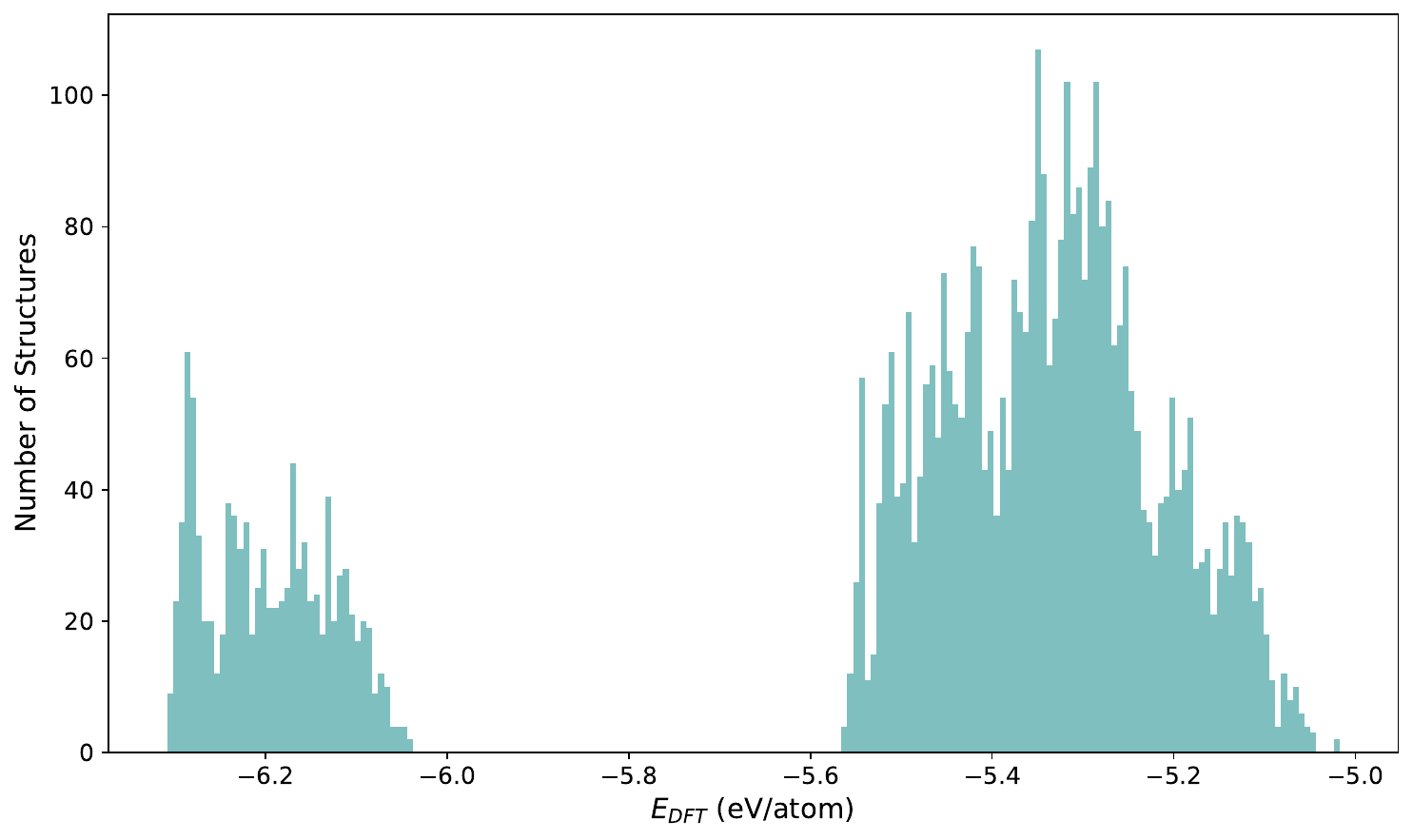}
    \end{minipage}
    \hfill
    \begin{minipage}{0.32\textwidth}
        \centering
        \subcaption{}
        \includegraphics[width=\linewidth]{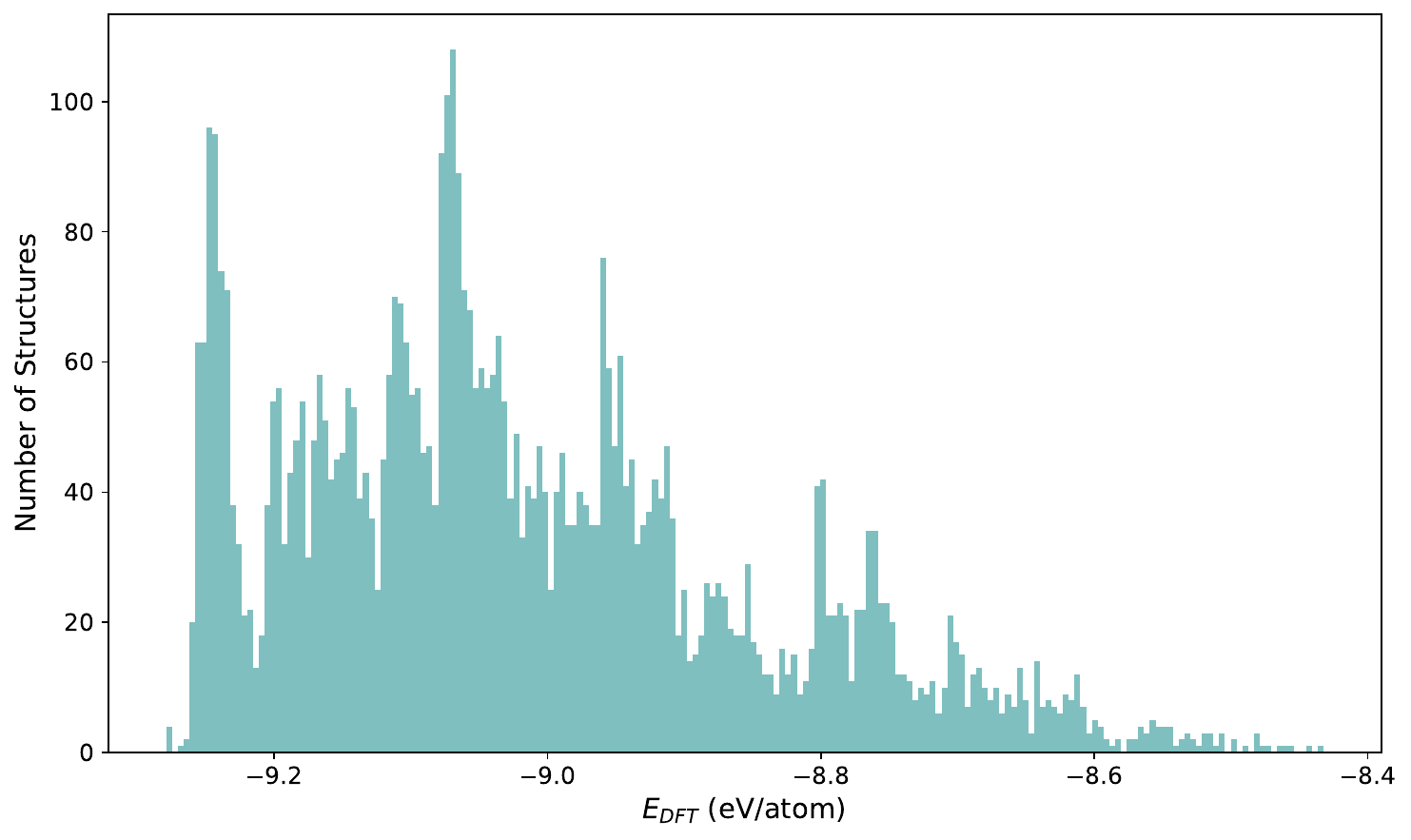}
    \end{minipage}
    \hfill
    \begin{minipage}{0.32\textwidth}
        \centering
        \subcaption{}
        \includegraphics[width=\linewidth]{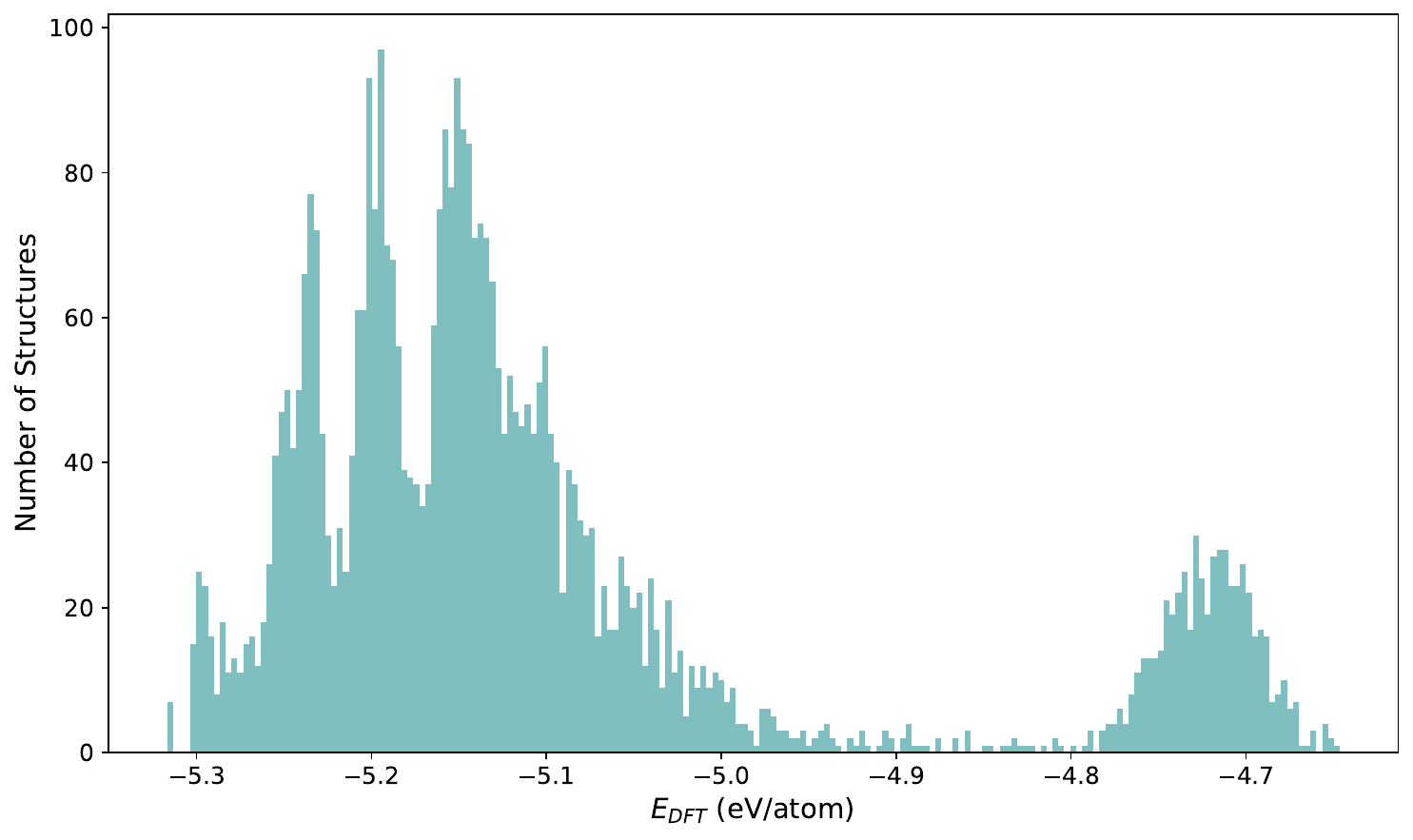}
    \end{minipage}
    \caption{DFT reference-energy distributions for Si/graphene interfaces, graphene, and bulk Si datasets. The three datasets contain 4811, 5346, and 4200 structures, respectively. The upper panels show the total configuration energies for (a)--(c), respectively, while the lower panels show the corresponding energies per atom for (d)--(f). The histograms illustrate the energetic ranges sampled by the configurations used for HDNNP development.}
    \label{fig:dataset}
\end{figure*}

\begin{figure*}[!htbp]
    \centering
    \begin{minipage}{0.32\textwidth}
        \centering
        \subcaption{}
        \includegraphics[width=\linewidth]{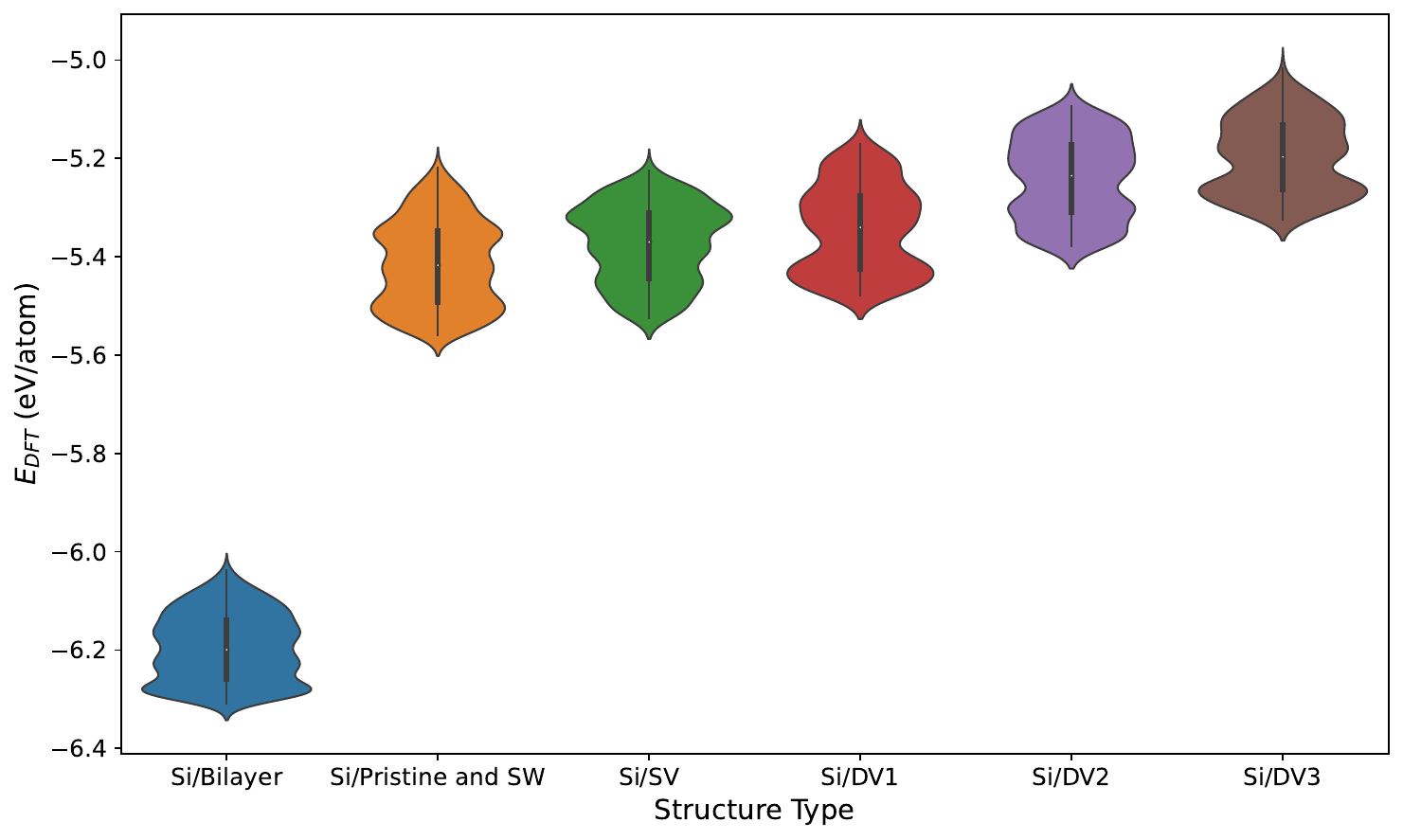}
    \end{minipage}
    \hfill
    \begin{minipage}{0.32\textwidth}
        \centering
        \subcaption{}
        \includegraphics[width=\linewidth]{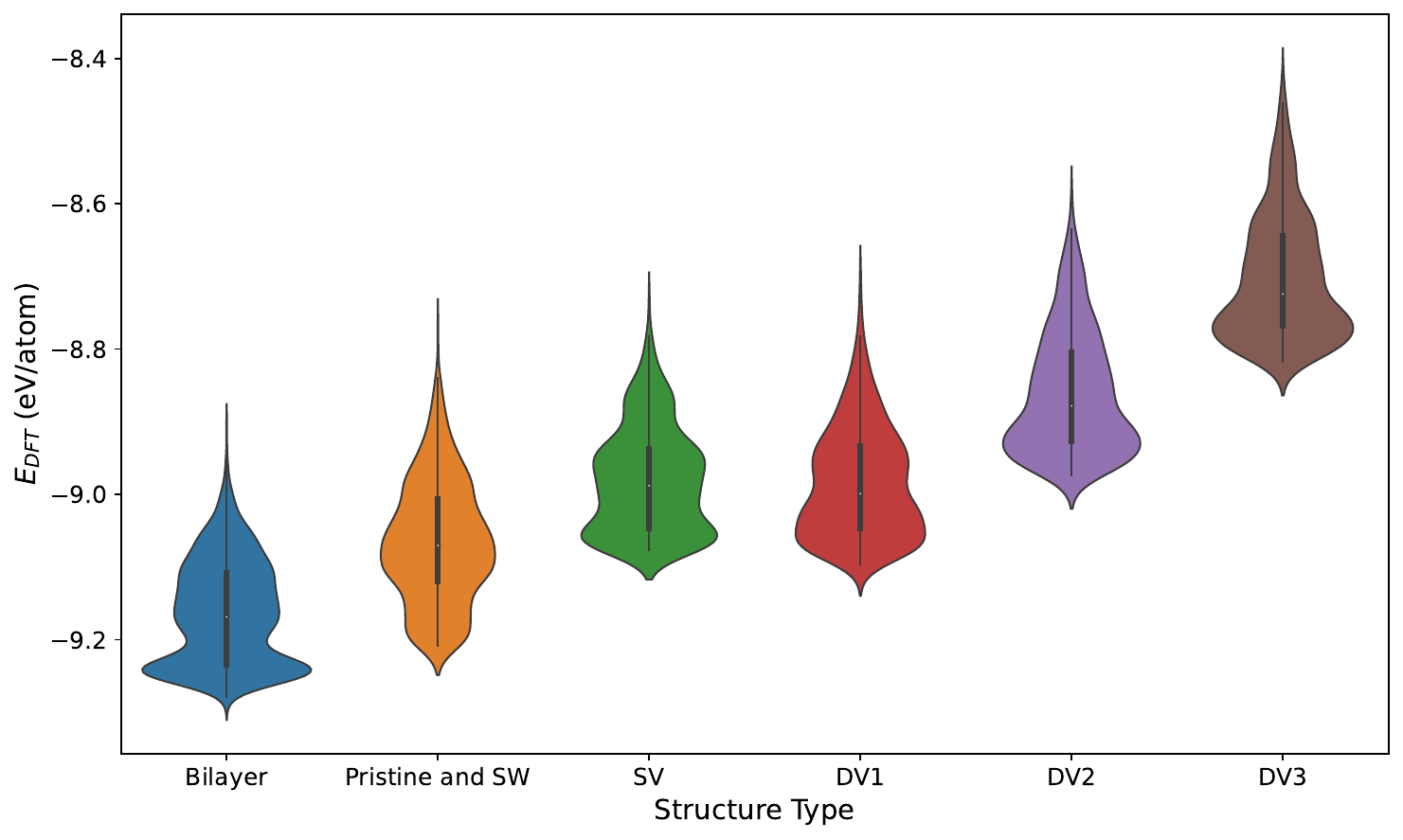}
    \end{minipage}
    \hfill
    \begin{minipage}{0.32\textwidth}
        \centering
        \subcaption{}
        \includegraphics[width=\linewidth]{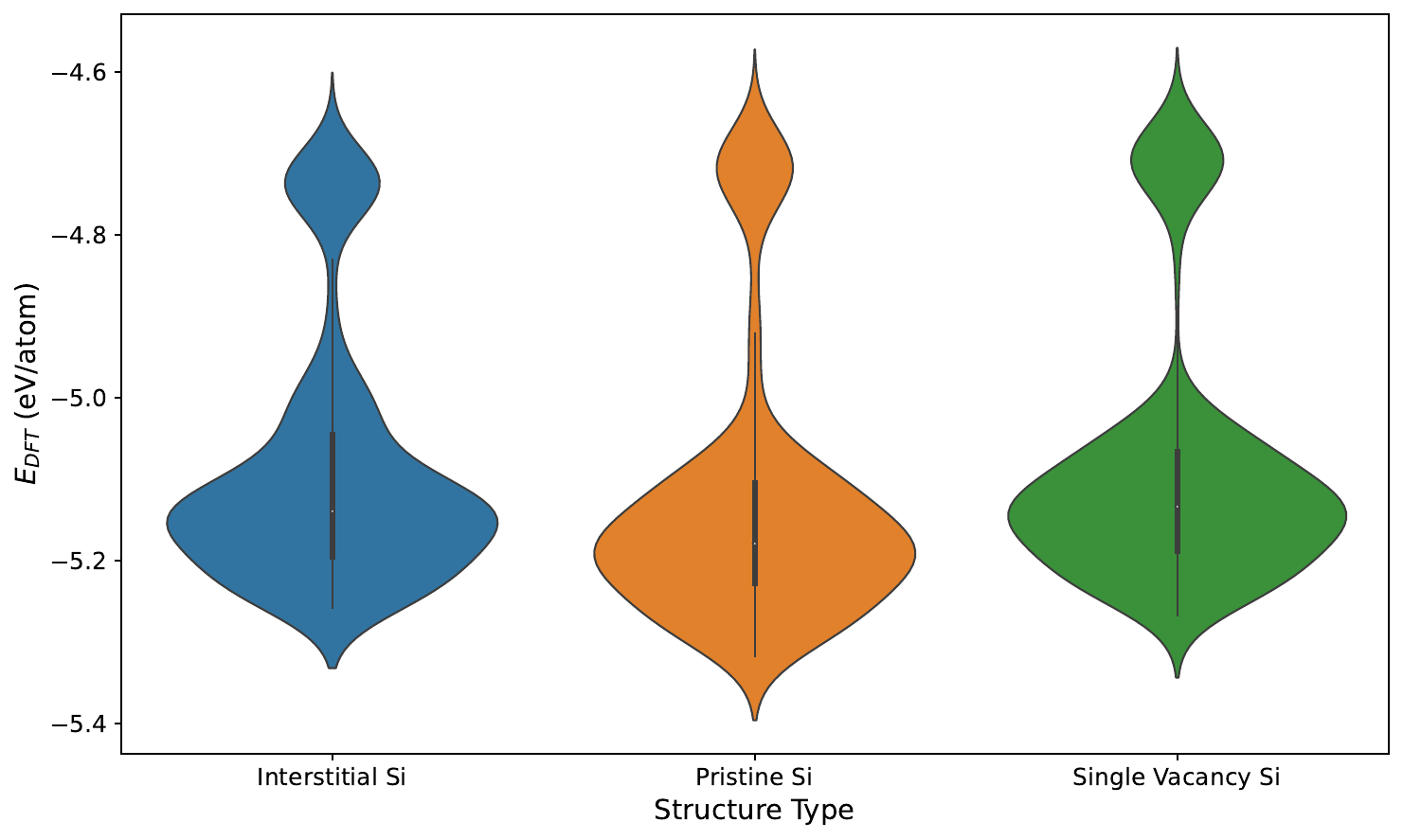}
    \end{minipage}
    \hfill
    \begin{minipage}{0.32\textwidth}
        \centering
        \subcaption{}
        \includegraphics[width=\linewidth]{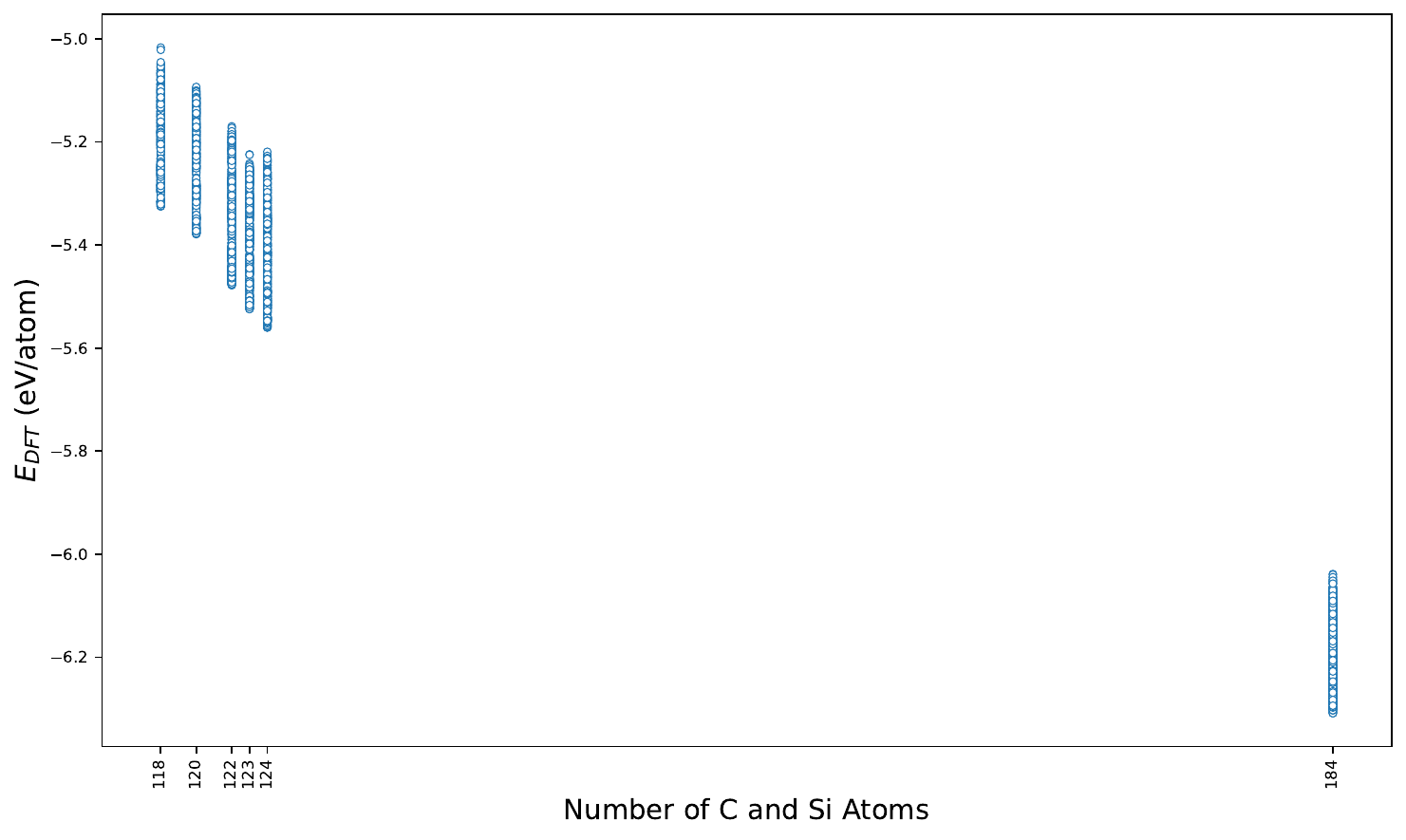}
    \end{minipage}
    \hfill
    \begin{minipage}{0.32\textwidth}
        \centering
        \subcaption{}
        \includegraphics[width=\linewidth]{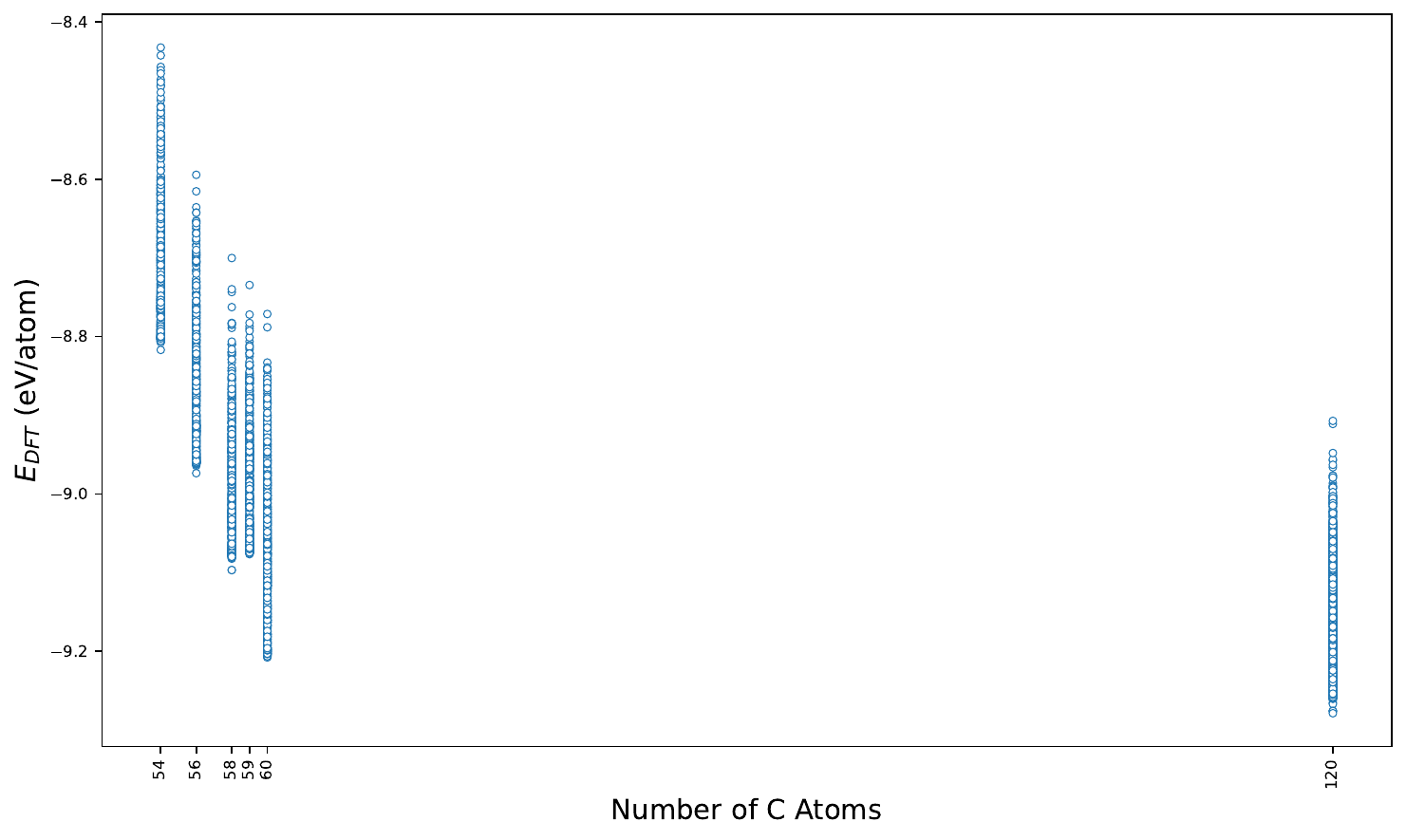}
    \end{minipage}
    \hfill
    \begin{minipage}{0.32\textwidth}
        \centering
        \subcaption{}
        \includegraphics[width=\linewidth]{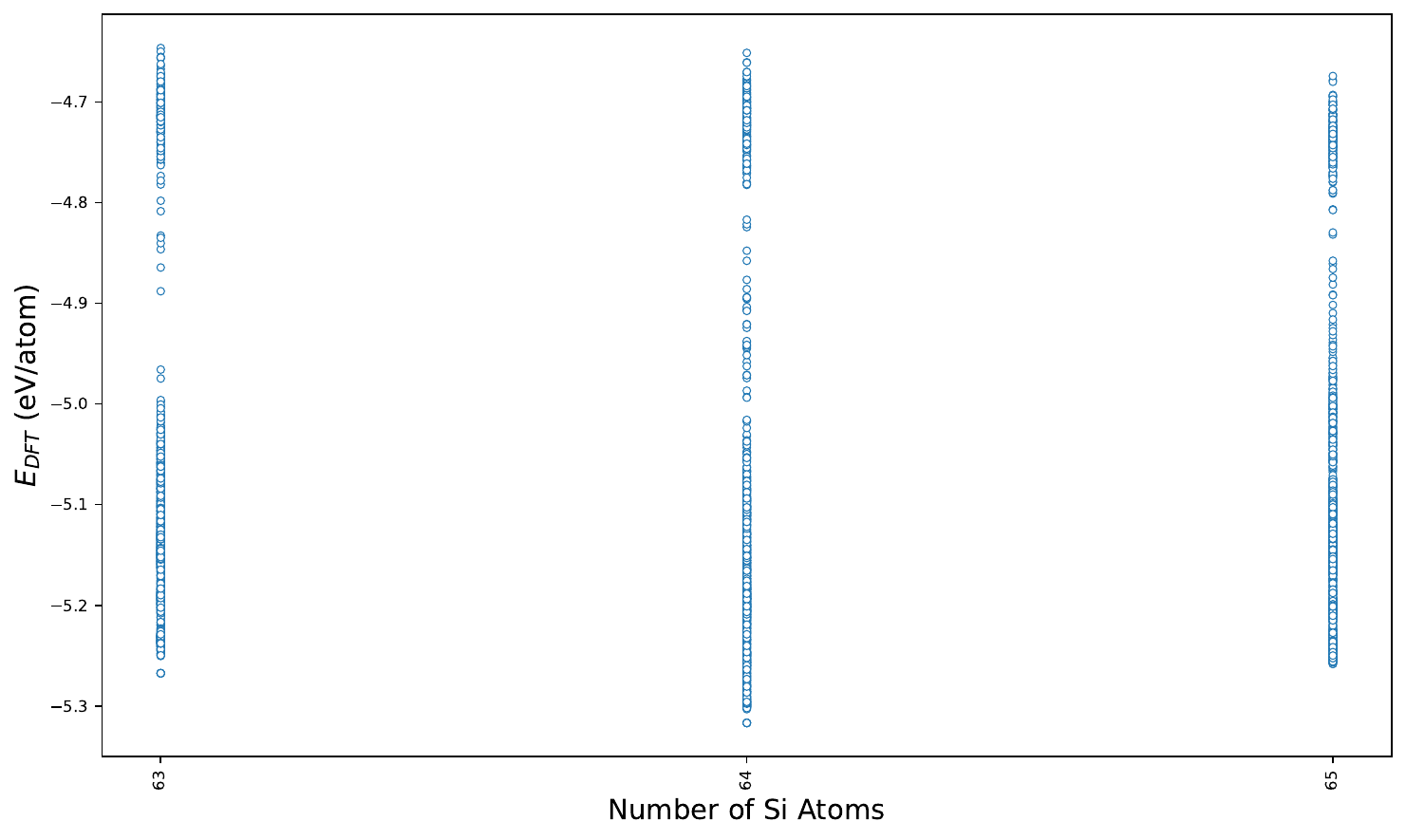}
    \end{minipage}
    \caption{Distributions of the DFT reference energy per atom, $E_{\mathrm{DFT}}$, for Si/graphene interfaces, graphene, and bulk Si datasets. Panels (a)--(c), respectively, show violin plots of the energy distributions grouped by structure type, while panels (d)--(f) show the corresponding reference energies as a function of system size. System size is represented by the total number of atoms in each structure. In each pair of panels, increasing atom number in the lower panel corresponds to the structure types ordered from right to left in the associated violin plot. The violin widths indicate the relative density of configurations within each energy range.}
    \label{fig:dataset_structurewise}
\end{figure*}

\begin{figure*}[!htbp]
    \centering
    \begin{minipage}{0.32\textwidth}
        \centering
        \subcaption{}
        \includegraphics[width=\linewidth]{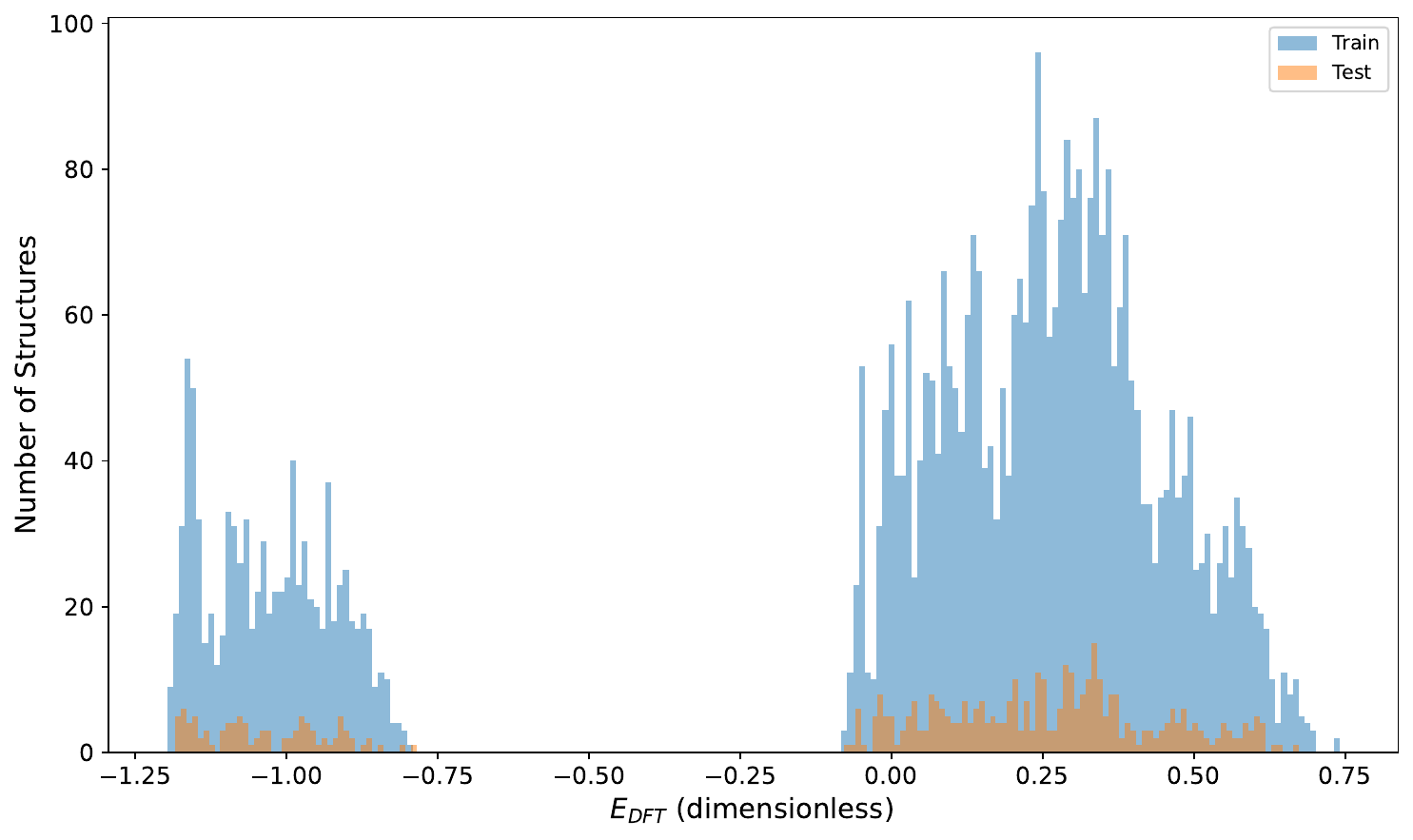}
    \end{minipage}
    \hfill
    \begin{minipage}{0.32\textwidth}
        \centering
        \subcaption{}
        \includegraphics[width=\linewidth]{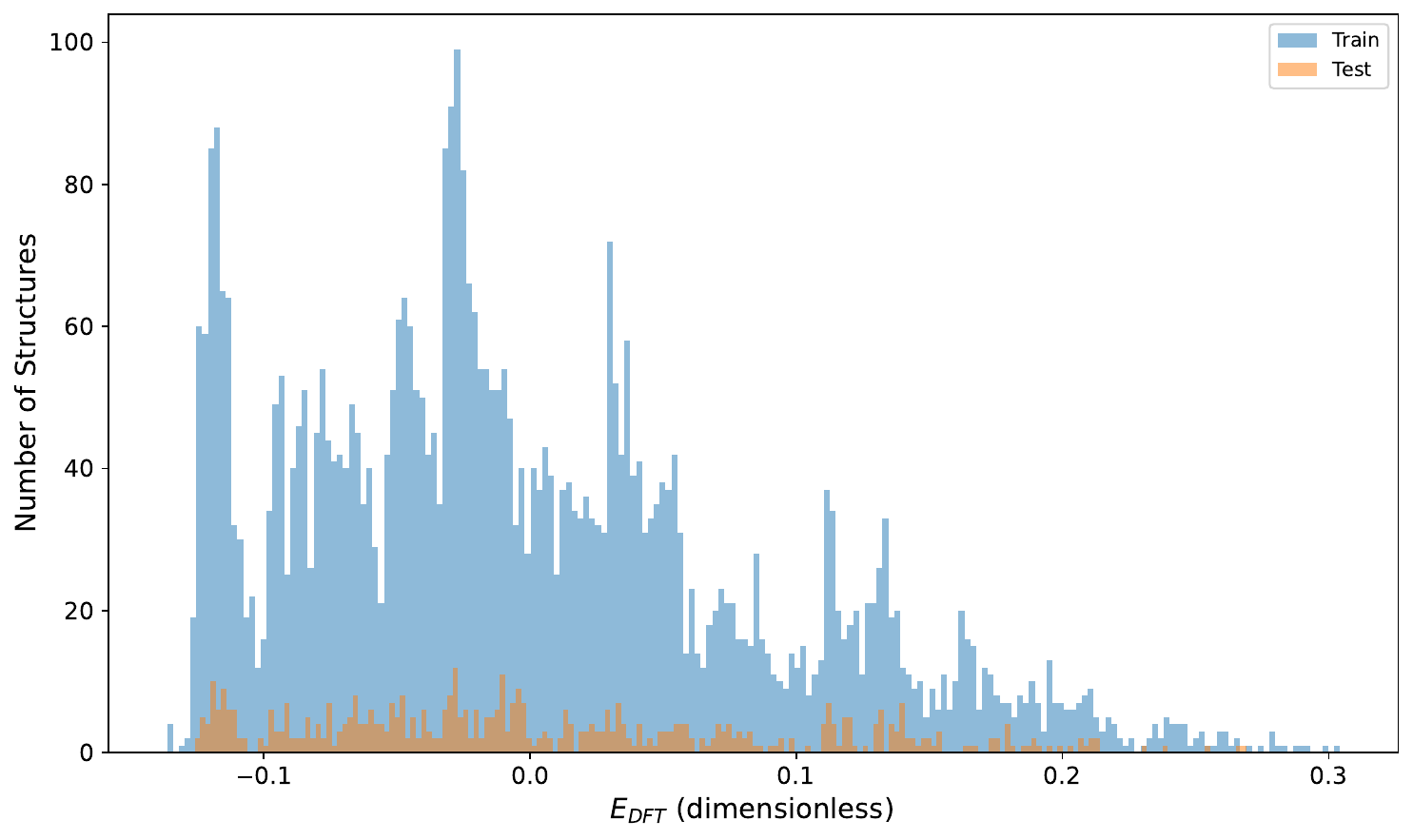}
    \end{minipage}
    \hfill
    \begin{minipage}{0.32\textwidth}
        \centering
        \subcaption{}
        \includegraphics[width=\linewidth]{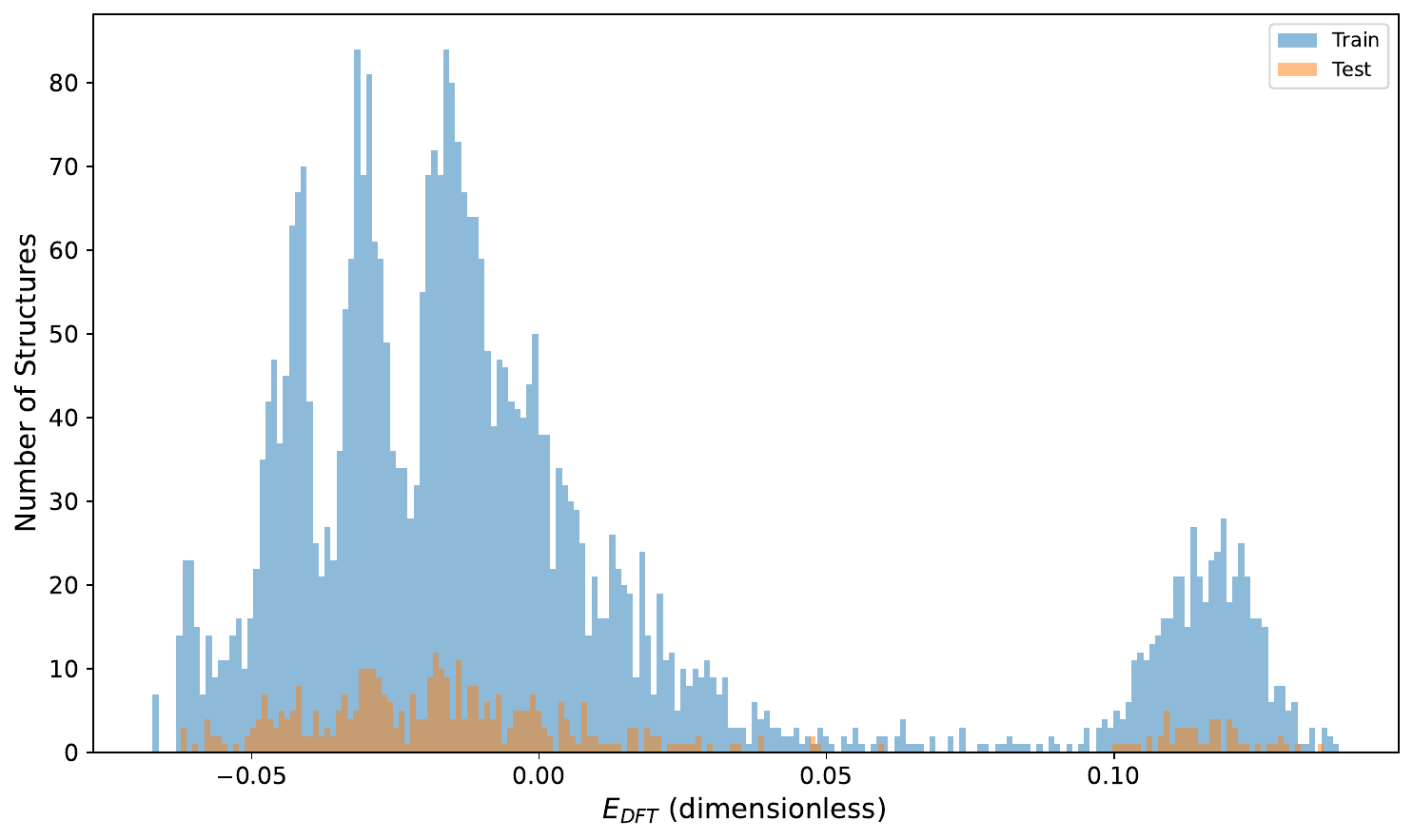}
    \end{minipage}
    \hfill
    \begin{minipage}{0.32\textwidth}
        \centering
        \subcaption{}
        \includegraphics[width=\linewidth]{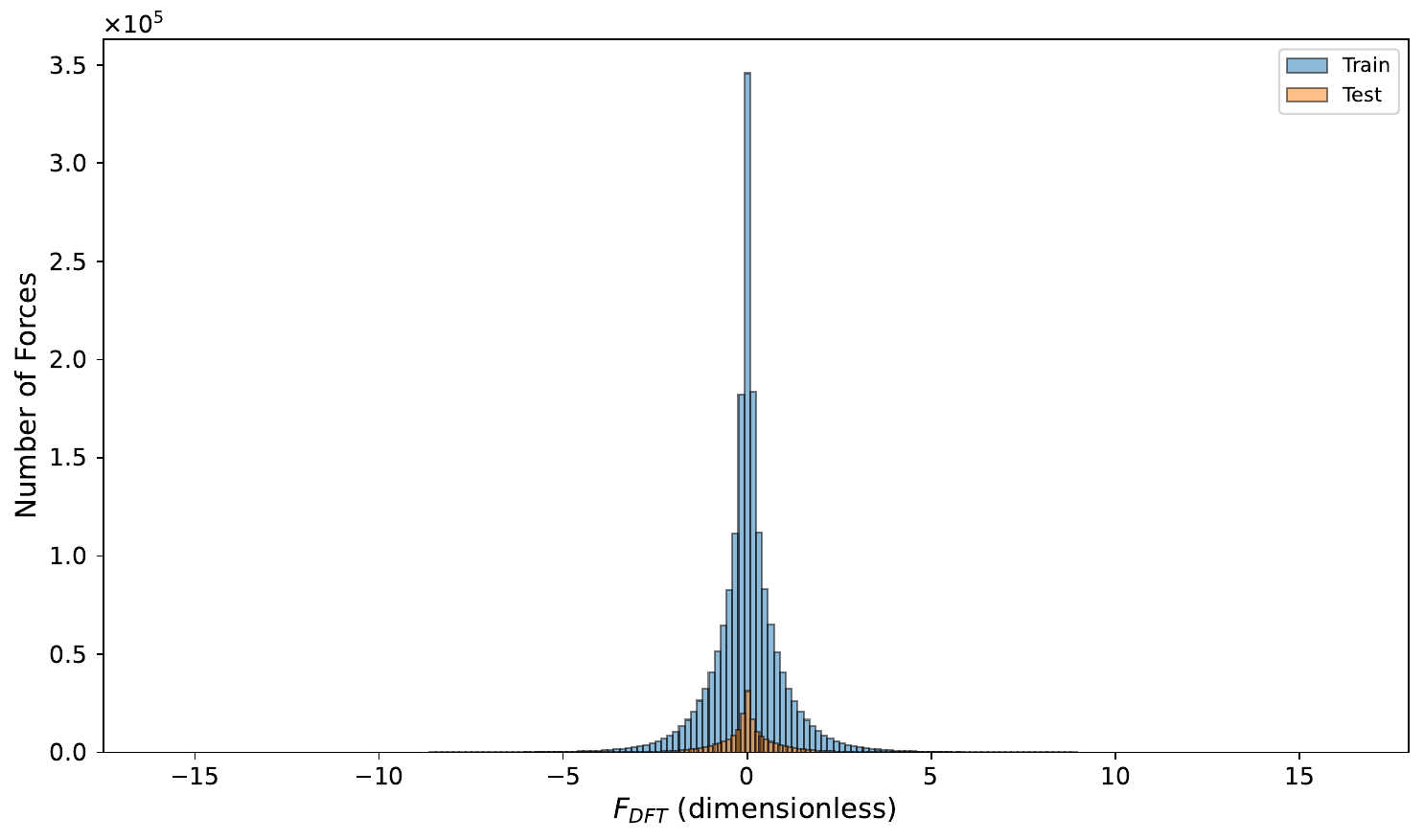}
    \end{minipage}
    \hfill
    \begin{minipage}{0.32\textwidth}
        \centering
        \subcaption{}
        \includegraphics[width=\linewidth]{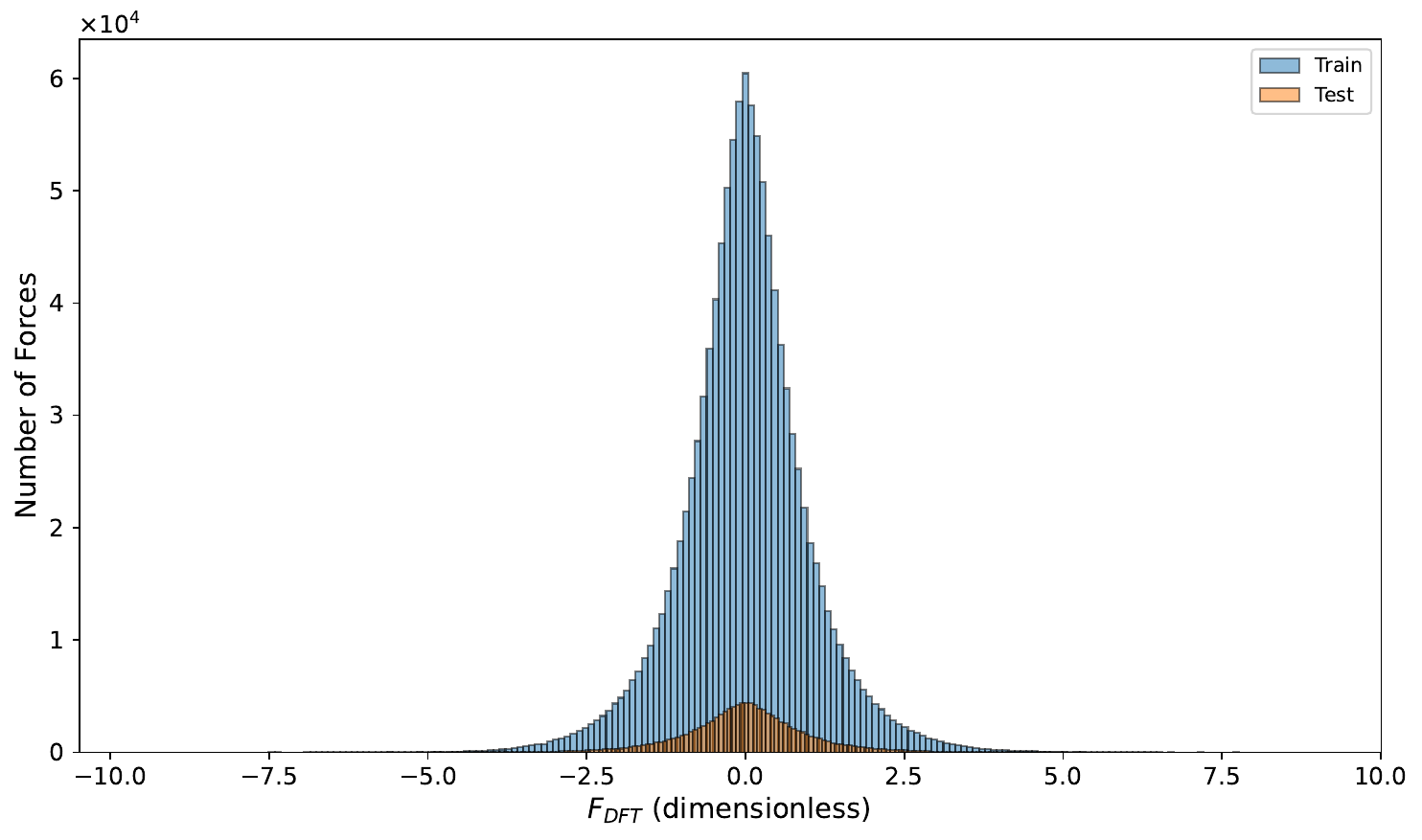}
    \end{minipage}
    \hfill
    \begin{minipage}{0.32\textwidth}
        \centering
        \subcaption{}
        \includegraphics[width=\linewidth]{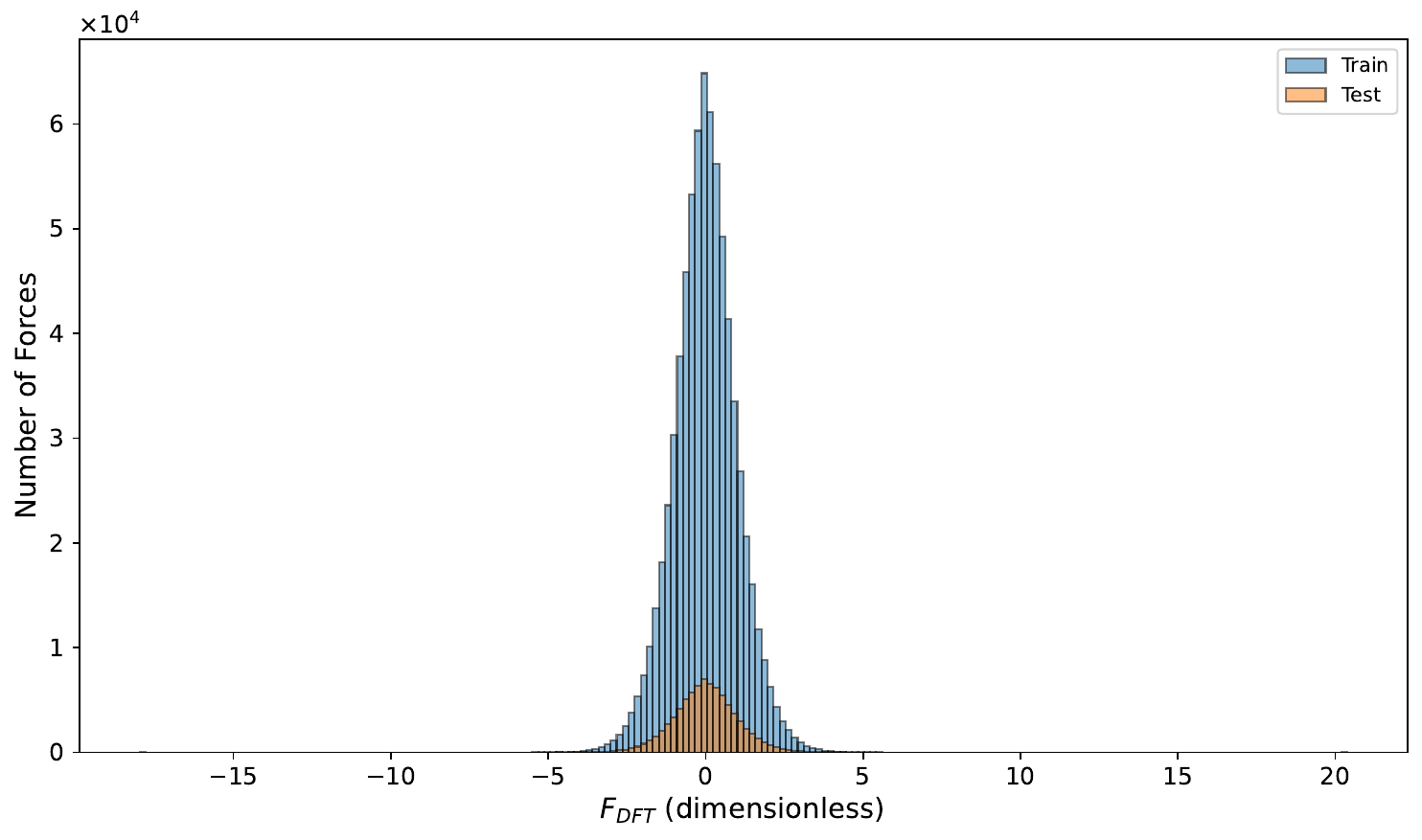}
    \end{minipage}
    \caption{Distributions of the DFT reference energies and forces in the training and test sets for Si/graphene interfaces, graphene, and bulk Si. Panels (a)--(c) show the distributions of the DFT reference energy per atom, $E_{\mathrm{DFT}}$, while panels (d)--(f) show the corresponding distributions of Cartesian DFT force components, $F_{\mathrm{DFT}}$, for the three datasets, respectively. All quantities are shown in the internal normalized (dimensionless) units of n2p2~\cite{singraber2019parallel}, obtained by subtracting the data-set mean energy per atom and dividing by the system-specific scaling factors (Sec.~\ref{subsec:training})~\cite{sheikhi2025development}. The close overlap between the training and test distributions indicates that the test sets sample energy and force ranges comparable to those represented in the training data.}
    \label{fig:dataset_train_test_split}
\end{figure*}


AIMD trajectories were run on each DFT-optimized structure and used as the source of reference data. For the nine amorphous silicon/graphene interfaces (Fig.~\ref{n2p2_sic}) trajectories of $\approx0.8$~ps (bilayer systems) and $\approx1.5$~ps (monolayer systems) were generated at 300, 600, 900, 1200, and 1500~K, giving 48\,106 configurations (first 200 frames of each AIMD trajectory were omitted) (Figs. S8 and S9). For the nine graphene systems (Fig. S7) trajectories of $\approx2$~ps were generated at 300, 900, and 1500~K, giving 53\,458 configurations (Figs. S12 and S13). For the three bulk silicon systems (Fig. S3) trajectories of $\approx20$~ps were generated at 300, 600, 900, 1000, 1200, 1500, and 1600~K, giving $4.2\times10^{5}$ configurations (Figs. S16 and S17).

For each AIMD frame, the lattice vectors, chemical identities, energies, Cartesian atomic forces, stress tensor, and atomic coordinates were extracted from \texttt{vasprun.xml} and written in extended XYZ format with ASE. A separate conversion script produced the n2p2 \texttt{input.data} representation. 

\begin{table}[!t]
\caption{Composition of the three reference datasets and their training/test splits. $N_{\mathrm{AIMD}}$ is the number of raw AIMD configurations, $n$ the sub-sampling stride of Eq.~(\ref{eq:frame_sampling}).}
\label{tab:datasets}
\begin{ruledtabular}
\begin{tabular}{lccc}
 & \textcolor{cyan!40}{\rule{1.5ex}{1.5ex}} Si/graphene & \textcolor{red!50}{\rule{1.5ex}{1.5ex}} Graphene & \textcolor{green!45}{\rule{1.5ex}{1.5ex}} Bulk Si \\
\colrule
$N_{\mathrm{AIMD}}$          & 48\,106   & 53\,458   & 420\,000 \\
Stride $n$                   & 10        & 10        & 100 \\
Configurations               & 4\,811    & 5\,346    & 4\,200 \\
Temperatures (K)             & 300--1500 & 300--1500 & 300--1600 \\
Number of temperatures       & 5         & 3         & 7 \\
Total atoms                  & 648\,141  & 420\,324  & 268\,800 \\
Total force components       & 1\,944\,423 & 1\,260\,972 & 806\,400 \\
\colrule
Energy: training patterns    & 4\,344    & 4\,834    & 3\,786 \\
Energy: test patterns        & 467       & 512       & 414 \\
Energy: test fraction        & 0.0971    & 0.0958    & 0.0986 \\
Force: training patterns     & 1\,755\,837 & 1\,142\,025 & 726\,867 \\
Force: test patterns         & 188\,586  & 118\,947  & 79\,533 \\
Force: test fraction         & 0.0970    & 0.0943    & 0.0986 \\
\end{tabular}
\end{ruledtabular}
\end{table}

Table~\ref{tab:datasets} summarizes the three datasets. Here, a force pattern denotes one Cartesian force component; thus, each atom contributes three force patterns. For the Si/graphene data, the first 200 frames of each AIMD trajectory were omitted before the trajectories were combined. The retained trajectories contained 48,106 configurations, from which frames $0,10,20,\ldots,48{,}100$ were selected, producing 4,811 structures (Figs.~\ref{fig:dataset}, \ref{fig:dataset_structurewise}, S10, and S11). These structures contain 648,141 atoms and 1,944,423 Cartesian force components. For graphene, all 53,458 AIMD configurations were considered and frames $0,10,20,\ldots,53{,}450$ were selected, producing 5,346 structures containing 420,324 atoms and 1,260,972 force components (Figs.~\ref{fig:dataset}, \ref{fig:dataset_structurewise}, S14, and S15). For bulk Si, every 100th frame was selected from 420,000 configurations, giving 4,200 structures containing 268,800 atoms and 806,400 force components (Figs.~\ref{fig:dataset}, \ref{fig:dataset_structurewise}, S18, and S19).

Successive AIMD frames are strongly correlated, so each trajectory was sub-sampled at a fixed stride $n$. For a trajectory containing $N$ retained frames and a sampling stride $n$, selection starting from frame zero gives
\begin{equation}
 N_{\mathrm{sampled}}=\left\lfloor\frac{N-1}{n}\right\rfloor+1,
 \qquad
 \mathrm{frame}_i=ni,
 \label{eq:frame_sampling}
\end{equation}
with $i=0,\ldots,N_{\mathrm{sampled}}-1$. Each dataset was randomly shuffled and split into approximately $90\%$ training and $10\%$ test patterns (Table~\ref{tab:datasets} and Fig.~\ref{fig:dataset_train_test_split}). A nominal test fraction of 0.1 was used by n2p2. Because structures contain different numbers of atoms, the structure and force-component fractions are not identical.

\subsection{ACSF representation and HDNNP formulation}
\label{subsec:hdnnp_formulation}

\begin{figure}[!htbp]
\centering
\includegraphics[width=\linewidth]{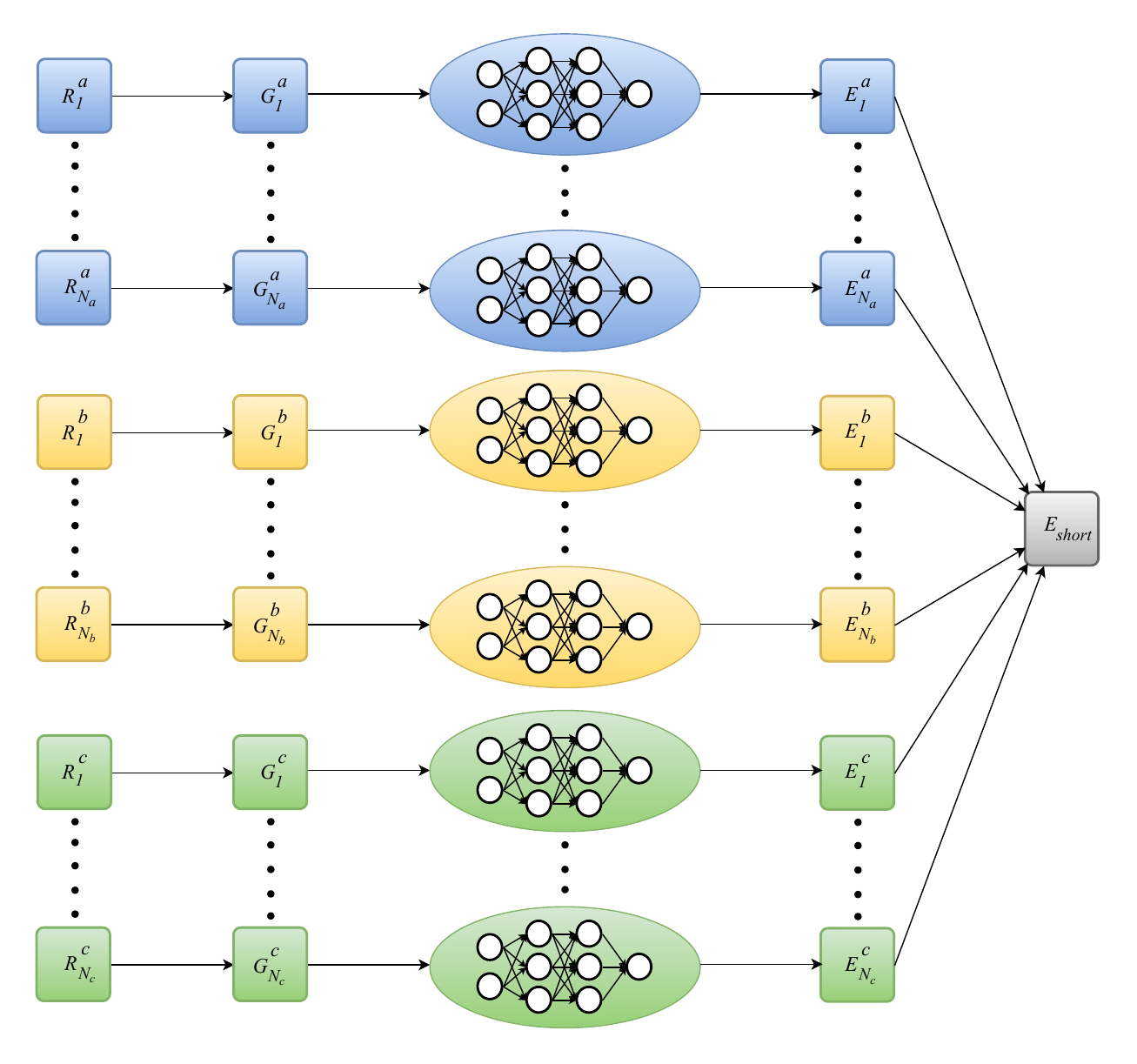}
\caption{\label{fig:hdnnp}Architecture of a second-generation HDNNP for a system containing three elements a, b, and c with $N_{a}$, $N_{b}$, and $N_{c}$ atoms. The Cartesian coordinates $\mathbf{R}^{i}_{j}$ of atom $j$ of element $i$ are transformed into a symmetry-function vector $\mathbf{G}^{i}_{j}$, which is the input of the atomic neural network of element $i$ yielding the atomic energy $E^{i}_{j}$. The sum of all atomic energies gives $E_{\mathrm{short}}$ [Eq.~(\ref{eq:eshort})].}
\end{figure}

\paragraph*{Energy decomposition.}
The second-generation HDNNP shown in Fig.~\ref{fig:hdnnp} expresses the short-range energy of a configuration as a sum of environment-dependent atomic contributions~\cite{behler2007generalized,behler2021four}, 
\begin{equation} 
E_{\mathrm{short}} = \sum_{i=1}^{N_{\mathrm{elem}}} \sum_{j=1}^{N^{i}_{\mathrm{atom}}} E^{i}_{j}, 
\label{eq:eshort} 
\end{equation}

where $N_{\mathrm{elem}}$ is the number of chemical elements, $N^{i}_{\mathrm{atom}}$ is the number of atoms of element $i$, and $E^{i}_{j}$ is the energy contribution of atom $j$ of element $i$. Each $E^{i}_{j}$ is the output of the atomic neural network of element $i$, evaluated for the vector $\mathbf{G}^{i}_{j}=\bigl(G^{i}_{j1},\dots,G^{i}_{jN^{i}_{\mathrm{sym}}}\bigr)$ of $N^{i}_{\mathrm{sym}}$ atom-centered symmetry functions (ACSFs)~\cite{behler2011atom}. These functions describe the neighbors of that atom within a cutoff radius $r_{c}$.

\paragraph*{Cutoff function.}
The local environment is truncated smoothly by a cutoff function $f_{c}(r)$, where $r$ is the distance between a central atom and a neighbor, which decays to zero at the cutoff radius $r_{c}$. Following the n2p2 implementation~\cite{behler2007generalized,behler2011atom,singraber2019library,singraber2019parallel}, the cutoff function is defined with respect to an inner cutoff $r_{ci} := \alpha\, r_{c}$, below which it is equal to one,

\begin{equation}
  f_{c}(r) =
  \begin{cases}
    1, & \text{for } 0 \le r < r_{ci},\\[2pt]
    f(x), & \text{for } r_{ci} \le r < r_{c},\\[2pt]
    0, & \text{for } r \ge r_{c}.
  \end{cases}
  \label{eq:fc}
\end{equation}
where $x := (r - r_{ci})/(r_{c} - r_{ci})$. For the base-model training, the cosine cutoff function was used,
\begin{equation}
  f(x) = \tfrac{1}{2}\left[\cos(\pi x) + 1\right],
  \label{eq:fcos}
\end{equation}

which is continuous in value and slope at $r_{c}$. No inner cutoff was applied ($\alpha = 0$, i.e., $r_{ci}=0$ and $x = r/r_{c}$). The final training runs used the system-specific polynomial cutoff functions and cutoff radii listed in Table~\ref{tab:final}.

\paragraph*{Symmetry functions.}
In Eqs.~(\ref{eq:G2})--(\ref{eq:G9}), $i$ denotes the central atom and $j$ and $k$ its neighbors; these indices are local to the symmetry-function definitions and are distinct from the element, atom, and symmetry-function indices of Eqs.~(\ref{eq:eshort}) and (\ref{eq:force}). Each symmetry function $G^{i}_{jk}$ in Eq.~(\ref{eq:eshort}) is one of the following terms, as implemented in n2p2~\cite{behler2011atom,singraber2019library,singraber2019parallel}, evaluated with a particular parameter set. Radial environments are described by the radial symmetry function,

\begin{equation}
  G^{2}_{i} = \sum_{j\neq i} \mathrm{e}^{-\eta\,(r_{ij}-r_{s})^{2}}\, f_{c}(r_{ij}),
  \label{eq:G2}
\end{equation}

where $r_{ij}$ is the distance between atoms $i$ and $j$, and $r_{s}$ and $\eta$ set the center and width of each radial shell. The width of the Gaussians is defined by the parameter $\eta$, and the center of the Gaussians can be shifted to a certain radial distance by the parameter $r_{s}$. Angular environments are described by the narrow and wide angular symmetry functions,

\begin{multline}
  G^{3}_{i} = 2^{1-\zeta}\sum_{\substack{j,k\neq i\\ j<k}}
    \left(1+\lambda\cos\theta_{ijk}\right)^{\zeta}\\
  \times\mathrm{e}^{-\eta\left[(r_{ij}-r_{s})^{2}+(r_{ik}-r_{s})^{2}+(r_{jk}-r_{s})^{2}\right]}\\
  \times f_{c}(r_{ij})\,f_{c}(r_{ik})\,f_{c}(r_{jk}),
  \label{eq:G3}
\end{multline}
\begin{multline}
  G^{9}_{i} = 2^{1-\zeta}\sum_{\substack{j,k\neq i\\ j<k}}
    \left(1+\lambda\cos\theta_{ijk}\right)^{\zeta}\\
  \times\mathrm{e}^{-\eta\left[(r_{ij}-r_{s})^{2}+(r_{ik}-r_{s})^{2}\right]}
  \, f_{c}(r_{ij})\,f_{c}(r_{ik}),
  \label{eq:G9}
\end{multline}

where $\theta_{ijk}$ is the angle centered on atom $i$, $\lambda=\pm1$ places the maximum at $\theta_{ijk}=0^{\circ}$ or $180^{\circ}$, and $\zeta$ controls the angular resolution. The narrow form $G^{3}_{i}$ additionally requires the neighbors $j$ and $k$ to lie within $r_{c}$ of each other, whereas the wide form $G^{9}_{i}$ omits this restriction. All symmetry functions are invariant to global translation and rotation and to permutation of atoms of the same element.

\paragraph*{Parameter generation.}
Following the systematic parameter-generation scheme of Ref.~\cite{imbalzano2018automatic}, the radial symmetry functions can be constructed using two complementary parameterizations. For symmetry functions centered on the reference atom, i.e., $r_s=0$, the Gaussian widths are generated according to Eq.~\ref{eq:eta_origin},

\begin{equation}
    \eta_m =
    \left(
        \frac{n^{m/n}}{r_c}
    \right)^2,
    \label{eq:eta_origin}
\end{equation}

where $r_c$ denotes the cutoff radius, $n$ is the number of intervals used to discretize the radial domain, and $m=0,1,\ldots,n$. In the present work, however, we employ the shifted-center construction to generate the radial pairs $(\eta, r_{s})$ using Eqs.~\ref{eq:Rs_shift} and \ref{eq:eta_shift}. The centers of the radial Gaussian functions are therefore distributed as

\begin{equation}
    r_{s,m} =
    \frac{r_c}{n^{m/n}},
    \label{eq:Rs_shift}
\end{equation}

and the associated Gaussian width parameters are determined from the spacing between neighboring centers according to
\begin{equation}
    \eta_{s,m} =
    \frac{1}{
        \left(
            r_{s,n-m}-r_{s,n-m-1}
        \right)^2
    }.
    \label{eq:eta_shift}
\end{equation}

This parameterization yields a nonuniform radial discretization in which the symmetry functions are more narrowly localized near the central atom and become progressively broader at larger radial distances. Consequently, the representation provides a finer resolution in the short-range region, where small variations in interatomic separations can have a comparatively stronger influence on the local atomic environment. 

The complete set of symmetry-function generation parameters employed for the Si/graphene interface, graphene, and bulk Si HDNNPs is summarized in Table~\ref{tab:sf_parameters}. The descriptor dimension $N_{\mathrm{sym}}^{i}$ follows directly from the combinatorics of this parameter grid. A radial function $G_{i}^{2}$ involves a single neighbor and therefore resolves one neighbor species, whereas the angular functions $G_{i}^{3}$ and $G_{i}^{9}$ are symmetric under exchange of $j$ and $k$ and are consequently enumerated over \emph{unordered} neighbor-species pairs, of which there are $N_{\mathrm{elem}}(N_{\mathrm{elem}}+1)/2$. Combining the $N_{\mathrm{pair}} = 8$ radial pairs $(\eta, r_{s})$ with both angular signs $\lambda = \pm 1$, with all $N_{\zeta}$ values of $\zeta$, and with both the narrow and the wide angular form gives the per-element descriptor count in Eq.~\ref{eq:nsym}

\begin{equation}
  N_{\mathrm{sym}}^{i}
  =
  \underbrace{N_{\mathrm{pair}} N_{\mathrm{elem}}}_{\text{radial}}
  \;+\;
  \underbrace{2\,N_{\mathrm{pair}} N_{\lambda} N_{\zeta}\,
  \frac{N_{\mathrm{elem}}\left(N_{\mathrm{elem}}+1\right)}{2}}
  _{\text{narrow}\,+\,\text{wide angular}} ,
  \label{eq:nsym}
\end{equation}

with $N_{\lambda} = 2$ throughout \cite{behler2021four}. The factor of two in the second term accounting for the simultaneous use of $G_{i}^{3}$ and $G_{i}^{9}$ on a common parameter grid. For the single-element graphene and bulk-Si models, $N_{\mathrm{elem}} = 1$ and $N_{\zeta} = 5$, so that a single unordered neighbor pair, C--C (respectively Si--Si), is available; this yields $8$ radial functions and $8 \times 2 \times 5 = 80$ functions of each angular type, i.e.\ $N_{\mathrm{sym}}^{i} = 8 + 80 + 80 = 168$. For the Si/graphene model, $N_{\mathrm{elem}} = 2$ and $N_{\zeta} = 3$, so that three unordered neighbor pairs (Si--Si, Si--C, C--C) contribute; this yields $2 \times 8 = 16$ radial functions and $3 \times 8 \times 2 \times 3 = 144$ functions of each angular type, i.e.\ $N_{\mathrm{sym}}^{\mathrm{C}} = N_{\mathrm{sym}}^{\mathrm{Si}} = 304$.

\begin{table*}[t]
\caption{Parameters used to generate the ACSFs.}
\label{tab:sf_parameters}
\begin{ruledtabular}
\begin{tabular}{lccc}
Parameter
& Si/graphene 
& Graphene
& Bulk Si
\\
\hline
$r_c$
& $9.0$
& $8.0$
& $9.0$
\\[2pt]

Rule
& \texttt{imbalzano2018}
& \texttt{imbalzano2018}
& \texttt{imbalzano2018}
\\[2pt]

Mode
& \texttt{shift}
& \texttt{shift}
& \texttt{shift}
\\[2pt]

$N_{\mathrm{pair}}$
& $8$
& $8$
& $8$
\\[2pt]

$r_s$ grid
&
$\begin{array}{c}
1.1250,\;1.4589,\;1.8920,\;2.4536,\\
3.1820,\;4.1265,\;5.3514,\;6.9399
\end{array}$
&
$\begin{array}{c}
1.0000,\;1.2968,\;1.6818,\;2.1810,\\
2.8284,\;3.6680,\;4.7568,\;6.1688
\end{array}$
&
$\begin{array}{c}
1.1250,\;1.4589,\;1.8920,\;2.4536,\\
3.1820,\;4.1265,\;5.3514,\;6.9399
\end{array}$
\\[7pt]

$\eta$ grid
&
$\begin{array}{c}
8.9671,\;5.3319,\;3.1703,\;1.8851,\\
1.1209,\;0.6665,\;0.3963,\;0.2356
\end{array}$
&
$\begin{array}{c}
11.3490,\;6.7481,\;4.0125,\;2.3858,\\
1.4186,\;0.8435,\;0.5016,\;0.2982
\end{array}$
&
$\begin{array}{c}
8.9671,\;5.3319,\;3.1703,\;1.8851,\\
1.1209,\;0.6665,\;0.3963,\;0.2356
\end{array}$
\\[7pt]

$\lambda$
& $\{-1,\,+1\}$
& $\{-1,\,+1\}$
& $\{-1,\,+1\}$
\\[2pt]

$\zeta$
& $\{1,\,6,\,8\}$
& $\{1,\,2,\,4,\,6,\,8\}$
& $\{1,\,2,\,4,\,6,\,8\}$
\\
\end{tabular}
\end{ruledtabular}
\end{table*}

\paragraph*{Scaling.}
Before training, each symmetry function was rescaled using its minimum $G_{\min}$ and maximum $G_{\max}$ over the training set. For the base-model training, min--max scaling was applied using Eq.~\ref{eq:scale},

\begin{equation}
  \tilde{G} = S_{\min} + \left(S_{\max}-S_{\min}\right)
  \frac{G-G_{\min}}{G_{\max}-G_{\min}},
  \label{eq:scale}
\end{equation}

with $S_{\min}=0$ and $S_{\max}=1$. The alternative scaling schemes examined during hyperparameter optimization are described in Sec.~\ref{subsec:Hyperparameter_screening_results}. Reference energies were shifted by the dataset-specific mean energy per atom and, along with lengths and forces, converted into internal units using the force-based normalization scheme of n2p2. All energies, forces, and errors reported here are converted back to physical units eV and \AA. 

\paragraph*{Atomic neural networks.}
Each atomic neural network in Eq.~\ref{eq:ann} has two hidden layers of 25 neurons with hyperbolic-tangent activation and a linear output neuron. For atom $j$ of element $i$,

\begin{multline}
  E^{i}_{j} = b^{(3)} + \sum_{q=1}^{25} w^{(23)}_{q}
  \tanh\!\Bigl[b^{(2)}_{q} + \sum_{p=1}^{25} w^{(12)}_{pq}\\
  \times\tanh\!\Bigl(b^{(1)}_{p} + \sum_{k=1}^{N^{i}_{\mathrm{sym}}}
  w^{(01)}_{kp}\,\tilde{G}^{i}_{jk}\Bigr)\Bigr],
  \label{eq:ann}
\end{multline}

where $\tilde{G}^{i}_{jk}$ are the scaled symmetry functions of Eq.~(\ref{eq:scale}), and the weights $w$ and biases $b$ belong to the network of element $i$. The resulting architectures are 304--25--25--1 for Si and for C in the Si/graphene model (8250 weights and 51 biases per element) and 168--25--25--1 for the graphene and bulk-Si models (4850 weights and 51 biases). 

\paragraph*{Forces.}
Atomic forces are obtained analytically from the energy gradient. Applying the chain rule to Eq.~(\ref{eq:eshort}), the force on atom $\mu$ in Cartesian direction $\alpha\in\{x,y,z\}$, where $R_{\mu\alpha}$ is the corresponding Cartesian coordinate of atom $\mu$, is~\cite{behler2021four}

\begin{equation}
\begin{split}
F^{\mathrm{short}}_{\mu\alpha}
&= -\frac{\partial E_{\mathrm{short}}}{\partial R_{\mu\alpha}}
 = -\sum_{i=1}^{N_{\mathrm{elem}}}\sum_{j=1}^{N^{i}_{\mathrm{atom}}}
   \frac{\partial E^{i}_{j}}{\partial R_{\mu\alpha}}\\
&= -\sum_{i=1}^{N_{\mathrm{elem}}}\sum_{j=1}^{N^{i}_{\mathrm{atom}}}
   \sum_{k=1}^{N^{i}_{\mathrm{sym}}}
   \frac{\partial E^{i}_{j}}{\partial G^{i}_{jk}}
   \frac{\partial G^{i}_{jk}}{\partial R_{\mu\alpha}}.
\end{split}
\label{eq:force}
\end{equation}

Here $\partial E^{i}_{j}/\partial G^{i}_{jk}$ is obtained by back-propagation through the atomic network, and $\partial G^{i}_{jk}/\partial R_{\mu\alpha}$ follows analytically from Eqs.~(\ref{eq:fc})--(\ref{eq:G9}). Because of the cutoff, only atom $\mu$ itself and atoms within $r_{c}$ of it contribute nonzero terms. Energies and forces are therefore mutually consistent by construction, and both are used as reference data during training. 

\paragraph*{Error metrics.}
Energy errors are evaluated per atom (Eq.~\ref{eq:rmseE}), and force errors over individual Cartesian components (Eq.~\ref{eq:rmseF}),

\begin{align}
  \mathrm{RMSE}_{E} &= \left[\frac{1}{N_{s}}\sum_{m=1}^{N_{s}}
    \left(\frac{E^{\mathrm{DFT}}_{m}-E^{\mathrm{NNP}}_{m}}{N_{\mathrm{atom},m}}\right)^{2}\right]^{1/2},
  \label{eq:rmseE}\\
  \mathrm{RMSE}_{F} &= \left[\frac{1}{3N_{a}}\sum_{\mu=1}^{N_{a}}\sum_{\alpha=1}^{3}
    \left(F^{\mathrm{DFT}}_{\mu\alpha}-F^{\mathrm{NNP}}_{\mu\alpha}\right)^{2}\right]^{1/2},
  \label{eq:rmseF}
\end{align}

where $N_{s}$ is the number of structures, $N_{\mathrm{atom},m}$ the number of atoms in structure $m$, and $N_{a}$ the total number of atoms in the set considered~\cite{behler2021four}.

\subsection{Hyperparameter optimization and final training}
\label{subsec:training}

\begin{table*}[t]
\caption{\label{tab:n2p2_setting}n2p2 training settings common to all three HDNNPs.}
\begin{ruledtabular}
\begin{tabular}{ll}
Setting & Value \\
\hline
Normalization & Force-based (\texttt{normalize\_data\_set force}) \\
Weight updater & Kalman filter, standard type (\texttt{updater\_type 1}, \texttt{kalman\_type 0}) \\
Kalman $\epsilon$, $\tau_q$, $\tau_\eta$ & 0.01, 2.302, 2.302 \\
Update strategy & Combined, one updater for all elements (0) \\
Parallel mode & Rank-0 update (0) \\
Jacobian mode & Summed per task (1) \\
Task batch size (energy / force) & 1 / 1 \\
Energy fraction per epoch & 1.0 \\
Force-to-energy update ratio & 3.0 \\
Force update weight & 1.0 \\
Candidate selection & Random above threshold (\texttt{selection\_mode 2}) \\
Error thresholds (energy / force) & $0.0 \times$ / $1.0 \times$ current RMSE \\
Threshold trials & 3 \\
Initial weights & Uniform in $[-1, 1]$, Glorot--Bengio rescaling~\cite{glorot2010understanding}; biases zero \\
Random seed & 1234567 \\
Test fraction & 0.1 \\
MPI tasks & 64 \\
\end{tabular}
\end{ruledtabular}
\end{table*}

\textit{Screening procedure.} The descriptor, neural network, and optimizer settings of each HDNNP were selected by a sequential, one-factor-at-a-time screening. Every screening run was trained for 50 epochs. The base model had two hidden layers of 25 neurons with hyperbolic-tangent activation, a linear output neuron, the cosine cutoff function of Eq.~\ref{eq:fcos} without inner cutoff, a cutoff radius of $r_c = 8$~\AA, min--max scaling of the symmetry functions [Eq.~\ref{eq:scale}], and the standard Kalman filter with the n2p2 default parameters ($q_0 = 0.01$, $q_{\min} = 10^{-6}$, $\eta = 0.01$, $\eta_{\max} = 1$). The screening was carried out in five stages, and the setting selected at each stage was kept fixed in all later stages: (i) the ACSF set, in which $N_{\mathrm{pair}} \in \{3, 4, 5, 8, 10\}$ radial parameter pairs generated with Eqs.~\ref{eq:Rs_shift} and \ref{eq:eta_shift} were combined with narrow ($G^3$), wide ($G^9$), or both angular function types and with several sets of $\zeta$ values; (ii) the symmetry-function scaling mode (min--max scaling, centering, scaling by the standard deviation, and combined scaling and centering) and the hidden-layer activation function (tanh, logistic, reverse logistic, softplus, ReLU, Gaussian, and cosine); (iii) the cutoff function (cosine, tanhu, tanh, exponential, and the polynomial functions poly1--poly4 of n2p2); (iv) the cutoff radius, varied from 5 to 10~\AA\ in steps of 1~\AA, with the radial parameter pairs regenerated for each $r_c$; and (v) the Kalman-filter parameters $q_0$, $q_{\min}$, $\eta$, and $\eta_{\max}$~\cite{singraber2019parallel,shao2021training}. The screened values and the errors obtained at each stage are reported in Sec.~\ref{subsec:Hyperparameter_screening_results} (Tables~\ref{tab:searchspace},\ref{tab:rc}, and \ref{tab:stages}).


All screening runs used the same data sets, training/test partition, random seed, data normalization, and update scheme as the final training runs, so that differences between runs reflect only the hyperparameter under study. 

\textit{Final training.} The three HDNNPs were trained with the settings of Table~\ref{tab:final} using n2p2 v2.3.0~\cite{singraber2019parallel} on 64 MPI tasks. The settings common to all three models are listed in Table~\ref{tab:n2p2_setting}. Weights were drawn uniformly from $[-1, 1]$ and rescaled according to the Glorot--Bengio scheme~\cite{glorot2010understanding}, and all biases were initialized to zero.

Before training, the data set was normalized with the force-based scheme of n2p2~\cite{singraber2019parallel}. The mean reference energy per atom $\langle E \rangle$ is subtracted, and energies, lengths, and forces are converted to internal units (Eq.~\ref{eq:normalization}),

\begin{equation}
E' = c_E \bigl(E - N_{\mathrm{atom}} \langle E \rangle\bigr), \quad
r' = c_L\, r, \quad
F' = \frac{c_E}{c_L}\, F,
\label{eq:normalization}
\end{equation}

where the conversion factors $c_E$ and $c_L$ are chosen such that the standard deviations of the reference forces and predicted forces are both unity. All energies, forces, and errors reported in this work are converted back to eV and \AA.

In each update, every MPI task contributed one energy or force candidate (task batch size of one), so that each Kalman update used 64 patterns. A single updater acted on the weights of all elements (combined update strategy), with the Jacobian summed per task and the update performed on rank~0. All energy patterns were used once per epoch, and the number of force updates per epoch was three times the number of energy updates, with a force update weight of 1.0. Update candidates were drawn at random from the patterns whose error exceeded a threshold relative to the current RMSE: a factor of 0.0 for energies, so that all energy patterns were eligible, and 1.0 for forces, so that only force components with errors above the current force RMSE were eligible, with up to three selection trials per candidate. The potentials reported in this work use the weights of the final epoch.


\subsection{Independent validation}
\label{subsec:independent_validation}

Independent validation used structures distinct from the randomly assigned training and test configurations. The graphene set comprised an AA bilayer with one SV in each layer (118~C atoms), a three-layer pristine graphene structure (180~C atoms), and a pristine monolayer doubled along the $x$ direction (120~C atoms). The bulk-Si set comprised a $2\times2\times1$ supercell derived from mp-149 (32~Si atoms), a Si$_{64}$ supercell derived from mp-149 containing a Frenkel defect (64~Si atoms), and a $2\times2\times2$ supercell derived from mp-92 (32~Si atoms). The Frenkel defect, a vacancy--interstitial pair, was created by displacing the 57th Si atom from its lattice site at fractional coordinates $(0.50, 0.50, 0.50)$ to an interstitial position at $(0.62, 0.75, 0.50)$, leaving the total number of atoms unchanged. Four interface structures were considered: a graphene/a-Si$_{64}$/graphene structure obtained by adding a second pristine monolayer to the a-Si$_{64}$/pristine-monolayer interface (120~C and 64~Si atoms); an a-Si$_{64}$/AA-bilayer interface with one SV in each graphene layer (118~C and 64~Si atoms); an a-Si$_{64}$/pristine-monolayer interface from which three Si atoms were removed (60~C and 61~Si atoms); and the defective-bilayer interface from which two Si atoms were removed (118~C and 62~Si atoms).  

The Si/graphene, graphene, and bulk-Si validation calculations used the same electronic-structure settings as the corresponding training-data calculations, including an electronic convergence threshold of $10^{-4}$~eV (Sec.~\ref{subsec:dft_aimd}). For each validation structure, the DFT total energy $E_{\mathrm{DFT}}$ was compared directly with the HDNNP total energy $E_{\mathrm{NNP}}$; these are total configuration energies in eV.

\section{Results and Discussion}
\label{sec:results}

\subsection{Hyperparameter screening results}
\label{subsec:Hyperparameter_screening_results}

The screening was carried out in five stages, and the setting selected at each stage was kept fixed in all later stages: (i) the ACSF set, (ii) the symmetry-function scaling mode and the activation function, (iii) the cutoff function, (iv) the cutoff radius, and (v) the Kalman-filter parameters. The screened values and the final selections are listed in Table~\ref{tab:searchspace}, and the 50-epoch errors obtained after each stage are summarized in Table~\ref{tab:stages}.

Selection was based jointly on the training and test RMSEs of the energy per atom [Eq.~\ref{eq:rmseE}] and of the force components [Eq.~\ref{eq:rmseF}]. 

\begin{table*}[t]
\caption{\label{tab:searchspace}Hyperparameters screened in the five sequential optimization stages and the values selected for each HDNNP. Each screening run was trained for 50 epochs.}
\begin{ruledtabular}
\begin{tabular}{llllll}
Stage & Hyperparameter & Values screened & Si/graphene & Graphene & Bulk Si \\
\hline
(i) ACSF set & $N_{\mathrm{pair}}$ $(\eta, r_{s})$ & 3, 4, 5, 8, 10 & 8 & 8 & 8 \\
 & Angular type & $G^3$, $G^9$, $G^3 + G^9$ & $G^3 + G^9$ & $G^3 + G^9$ & $G^3 + G^9$ \\
 & $\zeta$ set (grid) & $\{1,6\}$, $\{1,6,8\}$, $\{1,2,4\}$ & & & \\
 & $\zeta$ set (refinement) & $\{1\}$, $\{1,2\}$, $\{1,2,4\}$, $\{1,2,4,6\}$, & $\{1,6,8\}$ & $\{1,2,4,6,8\}$ & $\{1,2,4,6,8\}$ \\
 & & $\{1,2,4,6,8\}$, $\{1,6,8\}$ & & & \\
(ii) Scaling and & Scaling mode & Scale, center, sigma, & Scale and & Scale and & Scale \\
\quad activation & & scale and center & center & center & \\
 & Activation & tanh, logistic, reverse logistic, & tanh & tanh & tanh \\
 & \quad  & softplus, ReLU, Gaussian, cosine & & & \\
(iii) Cutoff function & $f_c$ & cos, tanhu, tanh, exp, & poly1 & poly3 & poly3 \\
\quad & & poly1, poly2, poly3, poly4 & & & \\
(iv) Cutoff radius & $r_c$ (\AA) & 5, 6, 7, 8, 9, 10 & 9\footnotemark[1] & 8 & 9 \\
(v) Kalman filter & $q_0$ & 0.01, 0.1 & 0.01\footnotemark[2] & 0.1 & 0.1 \\
 & $q_{\min}$ & $10^{-6}$, $10^{-4}$ & $10^{-6}$ & $10^{-6}$ & $10^{-6}$ \\
 & $\eta_{0}$ & 0.001, 0.01, 0.1 & 0.001 & 0.1 & 0.1 \\
 & $\eta_{\max}$ & 1, 2 & 1 & 2 & 2 \\
\end{tabular}
\end{ruledtabular}
\footnotetext[1]{The $r_c = 10$~\AA\ run for Si/graphene could not be completed because it exceeded the available memory.}
\footnotetext[2]{Only $q_0 = 0.01$ was screened for Si/graphene.}
\end{table*}

\begin{table}[t]
\caption{\label{tab:rc}Test RMSEs of the energy per atom ($E$, meV/atom) and force components ($F$, meV\,\AA$^{-1}$) as a function of the cutoff radius $r_c$ (50 epochs). Selected values are shown in bold.}
\footnotesize
\setlength{\tabcolsep}{2pt}
\begin{ruledtabular}
\begin{tabular}{ccccccc}
 & \multicolumn{2}{c}{Si/graphene} & \multicolumn{2}{c}{Graphene} & \multicolumn{2}{c}{Bulk Si} \\
$r_c$ (\AA) & $E_{\mathrm{test}}$ & $F_{\mathrm{test}}$ & $E_{\mathrm{test}}$ & $F_{\mathrm{test}}$ & $E_{\mathrm{test}}$ & $F_{\mathrm{test}}$ \\
\hline
5  & 1.779 & 233.7 & 5.813 & 109.2 & 4.497 & 145.0 \\
6  & 1.419 & 360.9 & 1.477 & 86.2  & 4.431 & 133.8 \\
7  & 1.263 & 164.2 & 0.811 & 75.2  & 4.440 & 130.3 \\
8  & 1.135 & 177.1 & \textbf{0.825} & \textbf{72.2} & 4.583 & 129.3 \\
9  & \textbf{1.107} & \textbf{153.6} & 0.831 & 76.1 & \textbf{4.354} & \textbf{127.6} \\
10 & \textemdash\footnotemark[1] & \textemdash\footnotemark[1] & 0.859 & 74.1 & 4.473 & 126.8 \\
\end{tabular}
\end{ruledtabular}
\footnotetext[1]{Not completed; the run exceeded the available memory.}
\end{table}

\begin{table}[b]
\caption{\label{tab:stages}Training and test RMSEs of the energy per atom
($E$, meV/atom) and force components ($F$, meV\,\AA$^{-1}$) after each
screening stage (50 epochs), using the setting selected at that stage
(Table~\ref{tab:searchspace}).}
\begin{ruledtabular}
\begin{tabular}{lcccc}
Stage & $E_{\mathrm{train}}$ & $E_{\mathrm{test}}$ & $F_{\mathrm{train}}$ & $F_{\mathrm{test}}$ \\
\hline
\multicolumn{5}{l}{\textit{Si/graphene}} \\
(i) ACSF set             & 0.876 & 1.224 & 151.489 & 161.811 \\
(ii) Scaling, activation & 0.844 & 1.153 & 153.503 & 166.159 \\
(iii) Cutoff function    & 0.839 & 1.160 & 151.261 & 159.324 \\
(iv) Cutoff radius       & 0.762 & 1.107 & 151.372 & 153.591 \\
(v) Kalman filter        & 0.758 & 1.070 & 150.705 & 150.909 \\
\hline
\multicolumn{5}{l}{\textit{Graphene}} \\
(i) ACSF set             & 0.787 & 0.830 & 72.847 & 72.212 \\
(ii) Scaling, activation & 0.771 & 0.798 & 72.584 & 73.206 \\
(iii) Cutoff function    & 0.767 & 0.798 & 70.861 & 72.116 \\
(iv) Cutoff radius       & 0.765 & 0.825 & 71.708 & 72.200 \\
(v) Kalman filter        & 0.748 & 0.797 & 72.540 & 71.436 \\
\hline
\multicolumn{5}{l}{\textit{Bulk Si}} \\
(i) ACSF set             & 3.857 & 4.473 & 127.763 & 127.610 \\
(ii) Scaling, activation & 3.857 & 4.473 & 127.763 & 127.610 \\
(iii) Cutoff function    & 3.283 & 4.376 & 128.367 & 128.670 \\
(iv) Cutoff radius       & 3.600 & 4.354 & 127.074 & 127.560 \\
(v) Kalman filter & 3.628 & 4.367 & 127.116 & 127.501 \\
\end{tabular}
\end{ruledtabular}
\end{table}

\begin{table*}[t]
\caption{\label{tab:final}Final system-specific HDNNP settings.}
\begin{ruledtabular}
\begin{tabular}{lccc}
 & Si/graphene & Graphene & Bulk Si \\
\hline
Elements                               & Si, C & C & Si \\
Architecture                           & 304--25--25--1 & 168--25--25--1 & 168--25--25--1 \\
Activation (hidden / output)           & tanh / linear & tanh / linear & tanh / linear \\
Weights + biases per atomic network    & 8250 + 51 & 4850 + 51 & 4850 + 51 \\
Total fit parameters                   & 16\,602 & 4901 & 4901 \\
$N_{\mathrm{pair}}$       & 8 & 8 & 8 \\
Angular functions (narrow + wide)      & $G^3 + G^9$ & $G^3 + G^9$ & $G^3 + G^9$ \\
$\zeta$                                & $\{1, 6, 8\}$ & $\{1, 2, 4, 6, 8\}$ & $\{1, 2, 4, 6, 8\}$ \\
Symmetry functions per element         & 304 & 168 & 168 \\
Scaling                                & Scale and center & Scale and center & Scale \\
Cutoff function (n2p2 type)            & poly1  & poly3  & poly3  \\
Cutoff radius $r_c$ (\AA)              & 9 & 8 & 9 \\
Kalman $q_0$                           & 0.01 & 0.1 & 0.1 \\
Kalman $q_{\min}$                      & $10^{-6}$ & $10^{-6}$ & $10^{-6}$ \\
Kalman $\eta_{0}$            & 0.001 & 0.1 & 0.1 \\
Kalman $\eta_{\max}$     & 1 & 2 & 2 \\
Epochs                                 & 250 & 500 & 250 \\
\end{tabular}
\end{ruledtabular}
\end{table*}

\textit{Stage (i): ACSF set.} In the first grid, $N_{\mathrm{pair}} \in \{3, 4, 5, 8, 10\}$ was combined with narrow ($G^3$), wide ($G^9$), or both angular types and with the
$\zeta$ sets $\{1,6\}$, $\{1,6,8\}$, and $\{1,2,4\}$, giving 45 descriptor sets per system with 15--130 functions per element for the single-element models and 42--380 for the Si/graphene model [Eq.~\ref{eq:nsym}] (Figs. S20--S28). For all three systems, $N_{\mathrm{pair}} = 8$ with both angular types ($G^3 + G^9$) gave the best combination of energy and force errors. With these two settings fixed, the $\zeta$ set was refined over the six sets listed in Table~\ref{tab:searchspace} (Figs. S29 and S30). The set $\{1,6,8\}$ gave the lowest energy RMSE for Si/graphene with a competitive force RMSE. For graphene, $\{1,2,4,6,8\}$ gave the lowest energy RMSE and a force RMSE. For bulk Si, $\{1,2,4,6\}$ gave a marginally lower energy RMSE, but $\{1,2,4,6,8\}$ gave the lowest force RMSE and was selected. The resulting descriptors contain 304 symmetry functions per element for Si/graphene model and 168 for graphene and bulk Si models. 

\textit{Stage (ii): scaling and activation.} Four scaling modes implemented in n2p2 were compared: min--max scaling [Eq.~\ref{eq:scale}], centering ($\tilde{G} = G - \langle G \rangle$), scaling by the standard deviation [$\tilde{G} = S_{\min} + (S_{\max} - S_{\min})(G - \langle G \rangle)/\sigma_G$], and combined scaling and centering,

\begin{equation}
\tilde{G} = S_{\min} + (S_{\max} - S_{\min})
\frac{G - \langle G \rangle}{G_{\max} - G_{\min}},
\label{eq:scalecenter}
\end{equation}

where $\langle G \rangle$ and $\sigma_G$ are the mean and standard deviation of the symmetry function over the training set and $S_{\min} = 0$, $S_{\max} = 1$ (Figs. S31 and S32). Scaling by the standard deviation produced the lowest energy RMSE but a severe loss of force accuracy. Combined scaling and centering [Eq.~(\ref{eq:scalecenter})] lowered the energy RMSE of the Si/graphene and graphene models relative to min--max scaling at a small cost in force accuracy and was selected for these two models. For bulk Si, min--max scaling gave the lowest training and test force RMSEs and was retained. Seven activation functions were then compared in the hidden layers: tanh, logistic, reverse logistic, softplus, ReLU, Gaussian, and cosine (Figs. S33 and S34). Some alternatives reduced the energy RMSE of individual models, but always at the cost of higher force RMSE; tanh gave the most consistent combination of energy and force accuracy for all three systems and was selected~\cite{behler2007generalized,behler2011atom,behler2021four}.

\textit{Stage (iii): cutoff function.} Eight cutoff functions available in n2p2 were compared: cosine [Eq.~\ref{eq:fcos}], tanhu, tanh, exponential, and the polynomial functions poly1--poly4 (Figs. S35 and S36). The polynomial functions selected for the final models are,

\begin{align}
f_{\mathrm{poly1}}(x) &= (2x - 3)\,x^2 + 1, \label{eq:poly1}\\
f_{\mathrm{poly3}}(x) &= \bigl(x\,[x\,(20x - 70) + 84] - 35\bigr)\,x^4 + 1,
\label{eq:poly3}
\end{align}

For Si/graphene, the poly1~\ref{eq:poly1} cutoff gave the best energy accuracy among the settings with acceptable force errors and was selected, consistent with the energy priority for this model. For graphene and bulk Si, poly3~\ref{eq:poly3} gave the best combined energy and force accuracy.

\textit{Stage (iv): cutoff radius.} The cutoff radius was varied from 5 to 10~\AA\ in steps of 1~\AA (Figs. S37 and S38). For each value, the radial parameter pairs were regenerated with Eqs.~\ref{eq:Rs_shift} and \ref{eq:eta_shift}, so that the radial grid always spans the full cutoff sphere. The test errors are listed in Table~\ref{tab:rc}. For Si/graphene, the energy errors decreased monotonically up to 9~\AA, where both the energy and force RMSEs were the lowest of the completed runs. The 10~\AA\ run could not be completed because its memory requirement exceeded the available resources; 9~\AA\ was therefore selected. For graphene, the test energy RMSE was lowest at 7~\AA\ (0.81~meV/atom) and nearly unchanged at 8~\AA\ (0.83~meV/atom), whereas the test force RMSE was lowest at 8~\AA, which was selected. For bulk Si, 9~\AA\ gave the lowest test energy RMSE; 10~\AA\ reduced the test force RMSE by less than 1~meV\,\AA$^{-1}$ while increasing the energy RMSE, so 9~\AA\ was selected.

\begin{table*}[!htbp]
\caption{\label{tab:final_rmse}%
Training and test RMSEs of the energy per atom ($E$, meV/atom) and of the Cartesian force components ($F$, meV\,\AA$^{-1}$) of the three HDNNPs after the 50-epoch screening run with the final settings [stage (v), Table~\ref{tab:stages}] and after extended training. $\Delta$ is the relative change from 50 epochs to the extended run. The last two columns give the ratio of the test to the training RMSE.}
\begin{ruledtabular}
\begin{tabular}{llcccccc}
System & Training & $E_{\mathrm{train}}$ & $E_{\mathrm{test}}$ & $F_{\mathrm{train}}$ & $F_{\mathrm{test}}$ & $E_{\mathrm{test}}/E_{\mathrm{train}}$ & $F_{\mathrm{test}}/F_{\mathrm{train}}$ \\
\hline
Si/graphene & 50 epochs  & 0.758 & 1.070 & 150.7 & 150.9 & 1.41 & 1.00 \\
            & 250 epochs & 0.695 & 0.989 & 143.0 & 155.0 & 1.42 & 1.08 \\
            & $\Delta$   & $-8.3\%$ & $-7.6\%$ & $-5.1\%$ & $+2.7\%$ & & \\[3pt]
Graphene    & 50 epochs  & 0.748 & 0.797 & 72.5  & 71.4  & 1.07 & 0.98 \\
            & 500 epochs & 0.663 & 0.724 & 65.6  & 66.2  & 1.09 & 1.01 \\
            & $\Delta$   & $-11.4\%$ & $-9.2\%$ & $-9.6\%$ & $-7.3\%$ & & \\[3pt]
Bulk Si     & 50 epochs  & 3.628 & 4.367 & 127.1 & 127.5 & 1.20 & 1.00 \\
            & 250 epochs & 3.491 & 4.268 & 126.4 & 128.2 & 1.22 & 1.01 \\
            & $\Delta$   & $-3.8\%$ & $-2.3\%$ & $-0.6\%$ & $+0.5\%$ & & \\
\end{tabular}
\end{ruledtabular}
\end{table*}

\textit{Stage (v): Kalman-filter parameters.} The weights were optimized with the standard Kalman filter of n2p2~\cite{singraber2019parallel}. In this scheme, the learning rate $\eta$ enters as the inverse of the measurement noise, and a process noise $q$ is added to the diagonal of the error covariance matrix $\mathbf{P}$. Following Singraber et al.~\cite{singraber2019parallel}, both quantities are varied exponentially during training,

\begin{align}
q(t) &= \max\!\left(q_0\, e^{-t/(u\,\tau_q^{\mathrm{epoch}})},\; q_{\min}\right),
\label{eq:qschedule}\\
\eta(t) &= \min\!\left(\eta_{0}\,
e^{\,t/(u\,\tau_\eta^{\mathrm{epoch}})},\; \eta_{\max}\right),
\label{eq:etaschedule}
\end{align}

where $t$ counts the weight updates and $u$ is the number of updates per epoch. Four parameters control these schedules and were screened in this stage: the initial process noise $q_0$, the minimum process noise $q_{\min}$, the initial learning rate $\eta_{0}$, and the maximum learning rate $\eta_{\max}$ (Figs. S39--S42). The process noise thus decreases from $q_0$ to $q_{\min}$, while the learning rate increases from $\eta_{0}$ to $\eta_{\max}$. The decay and growth time constants, in units of epochs, were fixed at $\tau_q^{\mathrm{epoch}} = \tau_\eta^{\mathrm{epoch}} = 1/\ln 10 \approx 0.4343$, which corresponds to the n2p2 input values \texttt{kalman\_qtau} $=$ \texttt{kalman\_etatau} $= 1/\tau_q^{\mathrm{epoch}} = 1/\tau_\eta^{\mathrm{epoch}} = \ln 10 \approx 2.302$. With these values, both quantities change by one order of magnitude per epoch until they reach their limits. The error covariance matrix was initialized as $\mathbf{P}_0 = \epsilon^{-1}\mathbf{I}$ with the error covariance initialization parameter $\epsilon = 0.01$, the value used for networks with sigmoidal (here tanh) hidden-layer activation functions.

The minimum process noise had the largest effect on accuracy: $q_{\min} = 10^{-4}$ was consistently worse than $q_{\min} = 10^{-6}$. For Si/graphene, the test energy RMSE was 1.47--1.94~meV/atom with $q_{\min} = 10^{-4}$ and 1.07--1.17~meV/atom with $q_{\min} = 10^{-6}$. For Si/graphene, $q_0 = 0.01$, $q_{\min} = 10^{-6}$, $\eta_{0} = 0.001$, and $\eta_{\max} = 1$ gave the lowest training and test RMSEs for both energies and forces. For graphene, the combination $q_0 = 0.1$, $q_{\min} = 10^{-6}$, $\eta_{0} = 0.1$, and $\eta_{\max} = 2$ gave the best combined test accuracy and were selected. The same parameters were adopted for bulk Si. The weak influence of $q_0$ agrees with the parameter study of Singraber et al.~\cite{singraber2019parallel}. Between stages (i) and (v), the 50-epoch test RMSEs decreased from 1.224 to 1.070~meV/atom and from 161.8 to 150.9~meV\,\AA$^{-1}$ for Si/graphene, from 0.830 to 0.797~meV/atom and from 72.2 to 71.4~meV\,\AA$^{-1}$ for graphene, and from 4.473 to 4.367~meV/atom and from 127.6 to 127.5~meV\,\AA$^{-1}$ for bulk Si (Table~\ref{tab:stages}). For bulk Si, the later stages therefore changed the errors only marginally.

\subsection{Accuracy of the final HDNNPs}
\label{sec:final_accuracy}

\begin{table}[!htbp]
\caption{\label{tab:eref_stats}%
Statistics of the DFT reference energy per atom, $\Edft$ (eV/atom), of the three data sets, grouped by structure type: number of atoms per configuration $N$, mean, minimum, maximum, and range (maximum $-$ minimum). Configurations are grouped by $N$; pristine and Stone--Wales (SW) structures have the same $N$ and are therefore combined. The rows labeled ``All'' give the extrema and range of the complete data set.}
\begin{ruledtabular}
\begin{tabular}{lcrrrr}
Structure type & $N$ & Mean & Min & Max & Range \\
\hline
\multicolumn{6}{l}{\textit{Si/graphene}} \\
a-Si/bilayer          & 184 & $-6.196$ & $-6.308$ & $-6.038$ & 0.270 \\
a-Si/pristine and SW  & 124 & $-5.415$ & $-5.560$ & $-5.219$ & 0.341 \\
a-Si/SV               & 123 & $-5.373$ & $-5.524$ & $-5.224$ & 0.300 \\
a-Si/DV1              & 122 & $-5.344$ & $-5.478$ & $-5.170$ & 0.308 \\
a-Si/DV2              & 120 & $-5.242$ & $-5.379$ & $-5.094$ & 0.286 \\
a-Si/DV3              & 118 & $-5.198$ & $-5.325$ & $-5.017$ & 0.308 \\
All                   &     &          & $-6.308$ & $-5.017$ & 1.291 \\[3pt]
\multicolumn{6}{l}{\textit{Graphene}} \\
Bilayer               & 120 & $-9.163$ & $-9.279$ & $-8.907$ & 0.372 \\
Pristine and SW       &  60 & $-9.066$ & $-9.208$ & $-8.771$ & 0.437 \\
SV                    &  59 & $-8.980$ & $-9.077$ & $-8.734$ & 0.342 \\
DV1                   &  58 & $-8.985$ & $-9.097$ & $-8.700$ & 0.397 \\
DV2                   &  56 & $-8.861$ & $-8.974$ & $-8.594$ & 0.379 \\
DV3                   &  54 & $-8.704$ & $-8.817$ & $-8.432$ & 0.384 \\
All                   &     &          & $-9.279$ & $-8.432$ & 0.847 \\[3pt]
\multicolumn{6}{l}{\textit{Bulk Si}} \\
Interstitial          &  65 & $-5.086$ & $-5.258$ & $-4.674$ & 0.584 \\
Pristine              &  64 & $-5.126$ & $-5.317$ & $-4.651$ & 0.666 \\
Single vacancy        &  63 & $-5.083$ & $-5.268$ & $-4.646$ & 0.621 \\
All                   &     &          & $-5.317$ & $-4.646$ & 0.671 \\
\end{tabular}
\end{ruledtabular}
\end{table}

\begin{table}
\caption{\label{tab:pearson}%
Pearson correlation coefficients $r$ between the HDNNP predictions and the DFT reference for the energy per atom ($r_E$) and the Cartesian force components ($r_F$), evaluated with the weights of the final epoch.}
\begin{ruledtabular}
\begin{tabular}{lcccc}
System & $r_E^{\mathrm{train}}$ & $r_E^{\mathrm{test}}$ & $r_F^{\mathrm{train}}$ & $r_F^{\mathrm{test}}$ \\
\hline
Si/graphene & 0.999998 & 0.999996 & 0.9739 & 0.9689 \\
Graphene    & 0.999992 & 0.999991 & 0.9993 & 0.9992 \\
Bulk Si     & 0.999777 & 0.999655 & 0.9914 & 0.9911 \\
\end{tabular}
\end{ruledtabular}
\end{table}

\begin{figure*}[!htbp]
    \centering
    \begin{minipage}{0.32\textwidth}
        \centering
        \subcaption{}
        \includegraphics[width=\linewidth]{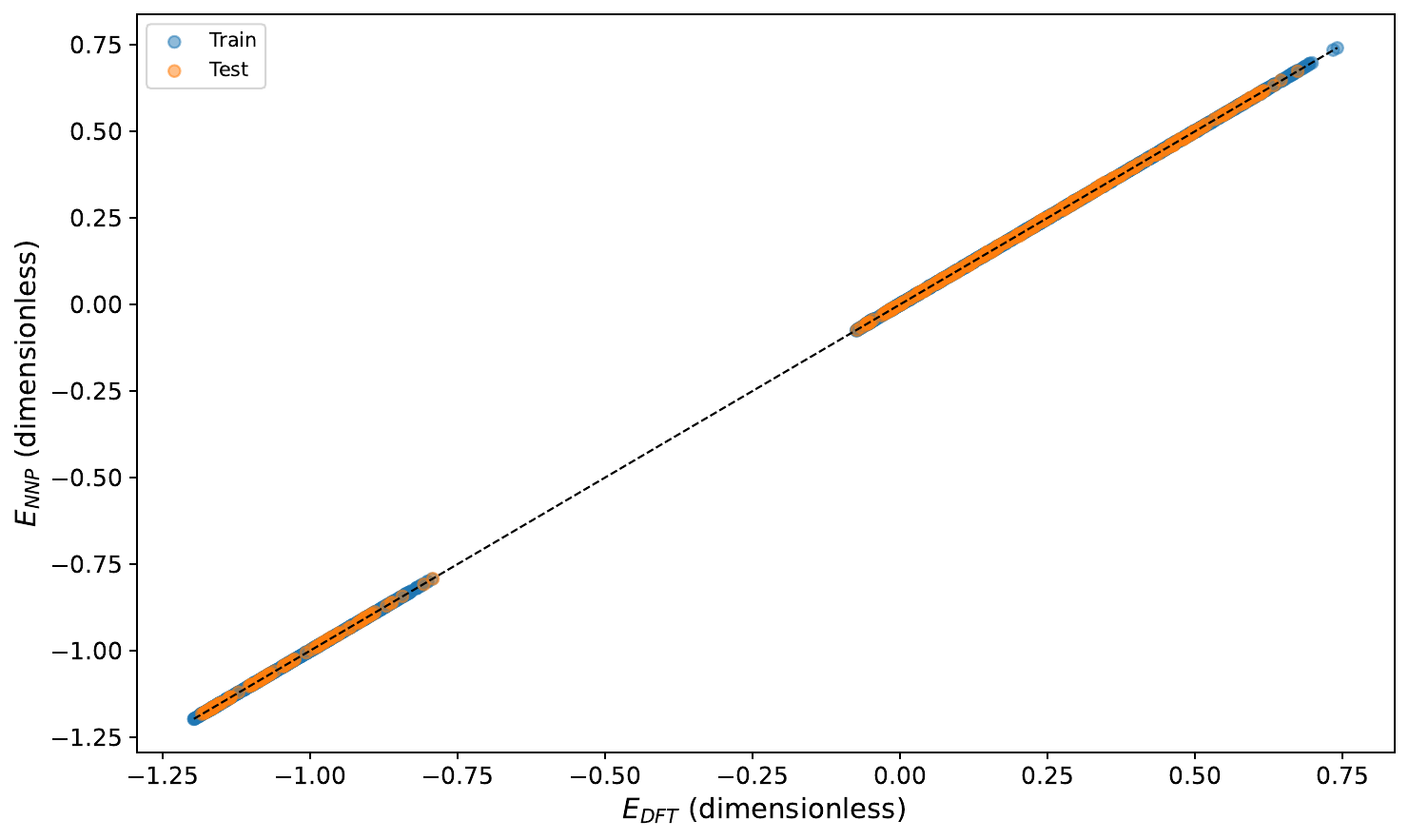}
    \end{minipage}
    \hfill
    \begin{minipage}{0.32\textwidth}
        \centering
        \subcaption{}
        \includegraphics[width=\linewidth]{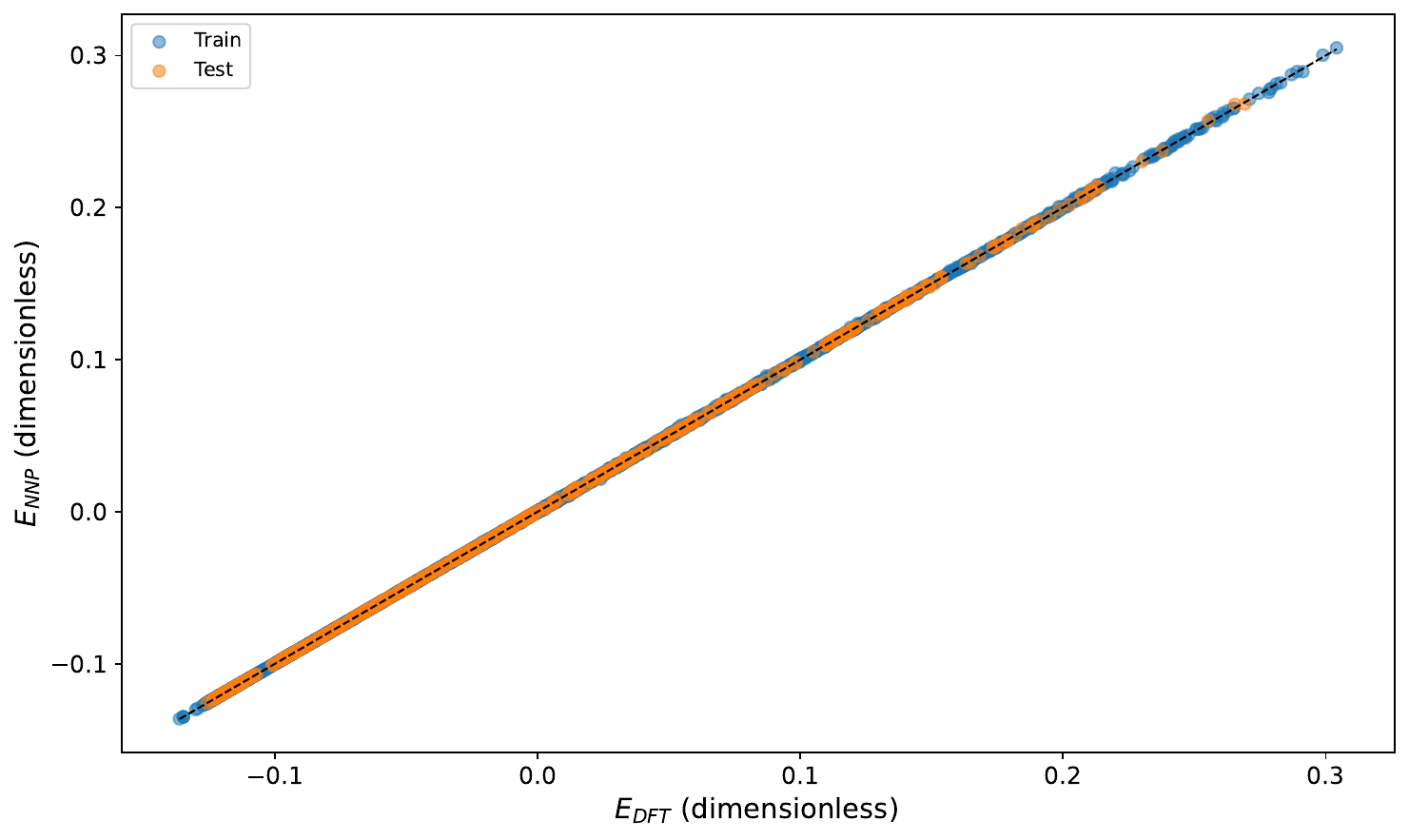}
    \end{minipage}
    \hfill
    \begin{minipage}{0.32\textwidth}
        \centering
        \subcaption{}
        \includegraphics[width=\linewidth]{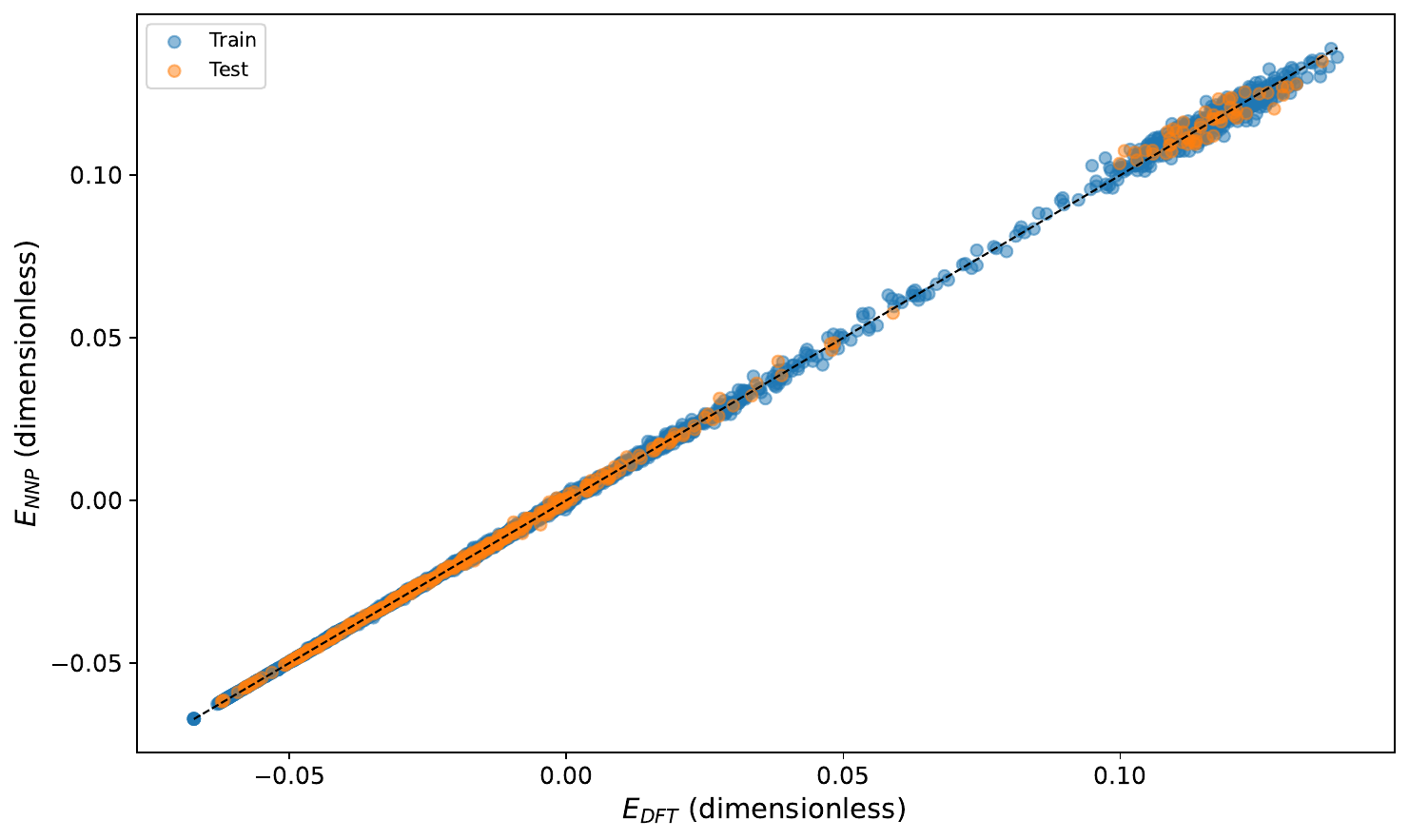}
    \end{minipage}
    \hfill
    \begin{minipage}{0.32\textwidth}
        \centering
        \subcaption{}
        \includegraphics[width=\linewidth]{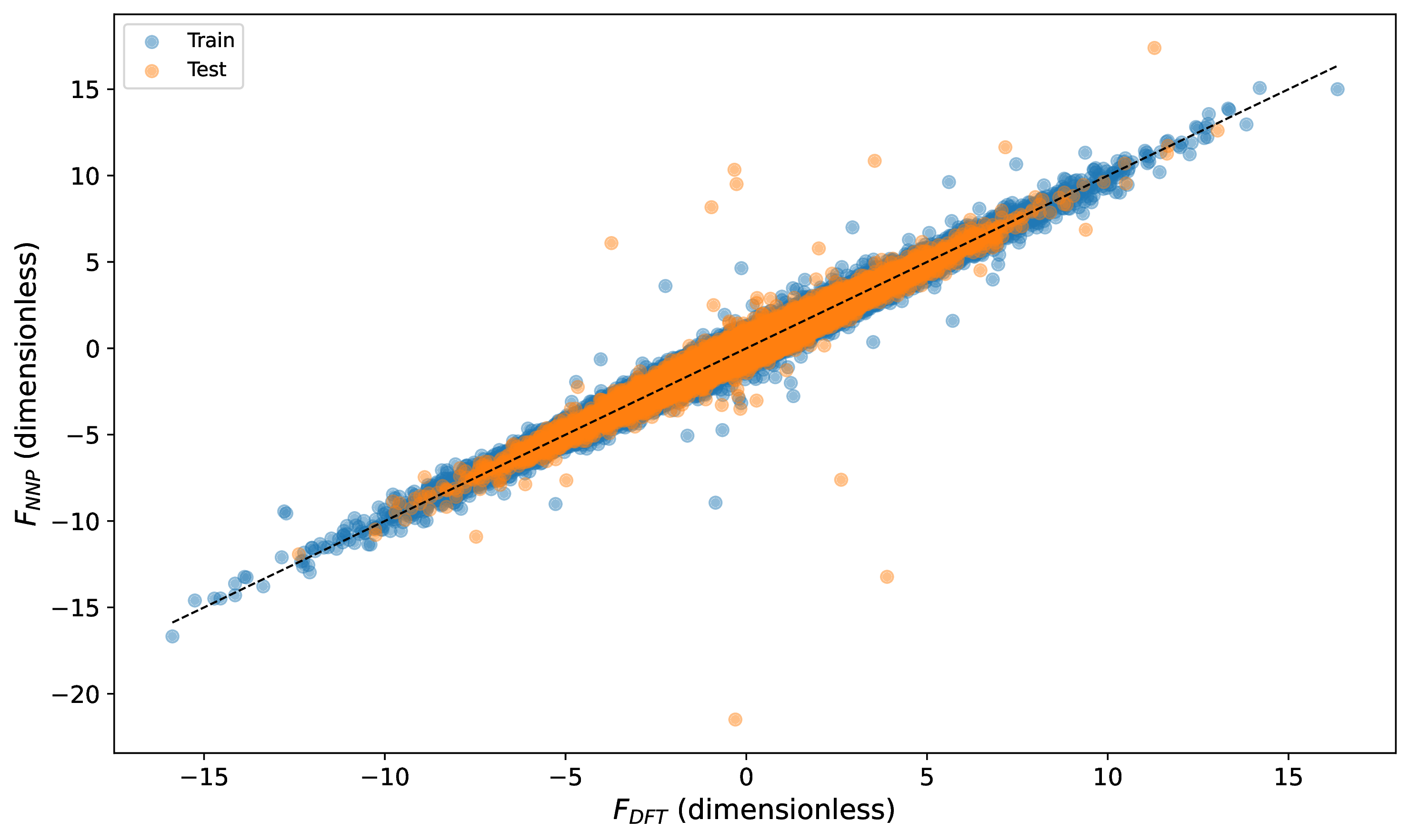}
    \end{minipage}
    \hfill
    \begin{minipage}{0.32\textwidth}
        \centering
        \subcaption{}
        \includegraphics[width=\linewidth]{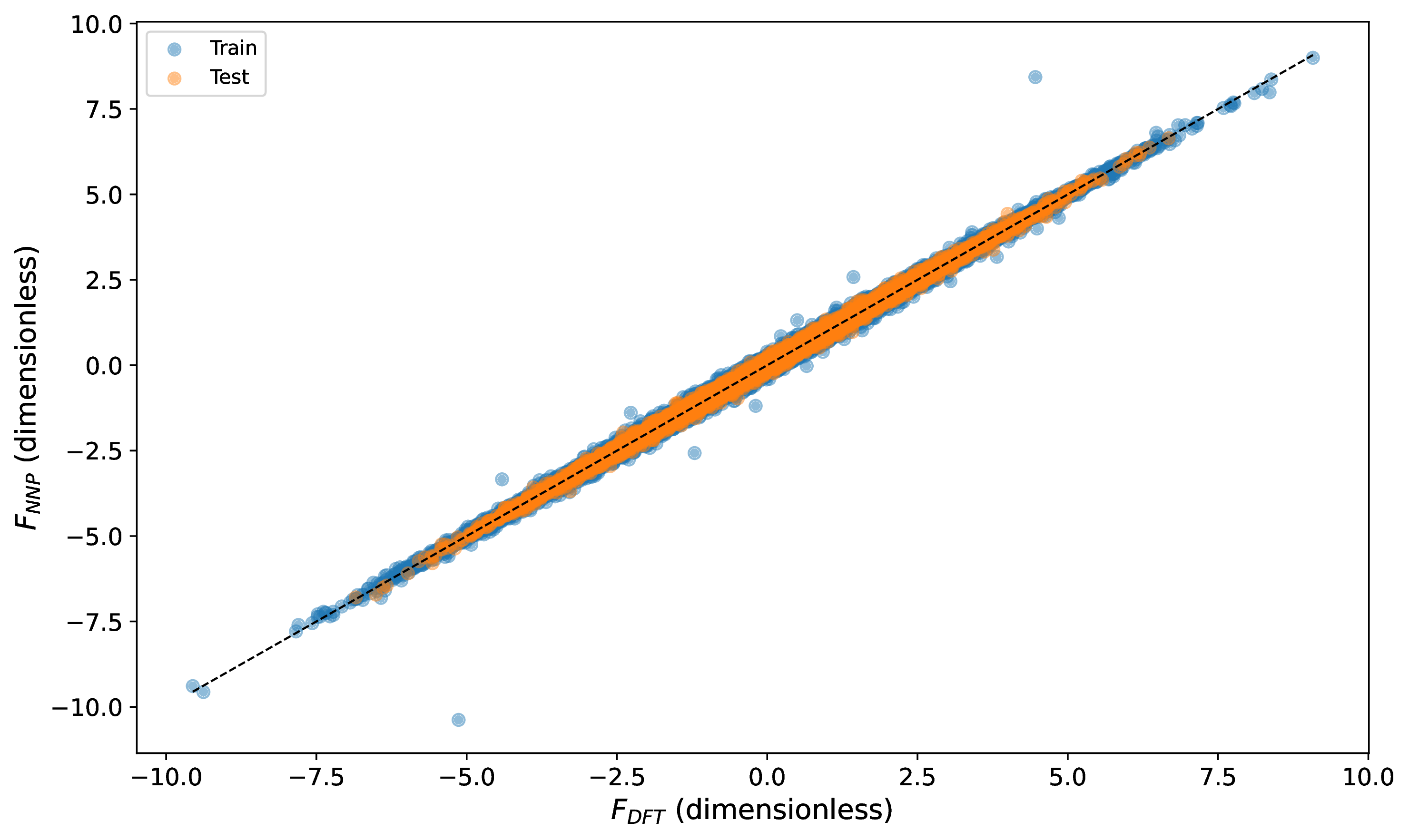}
    \end{minipage}
    \hfill
    \begin{minipage}{0.32\textwidth}
        \centering
        \subcaption{}
        \includegraphics[width=\linewidth]{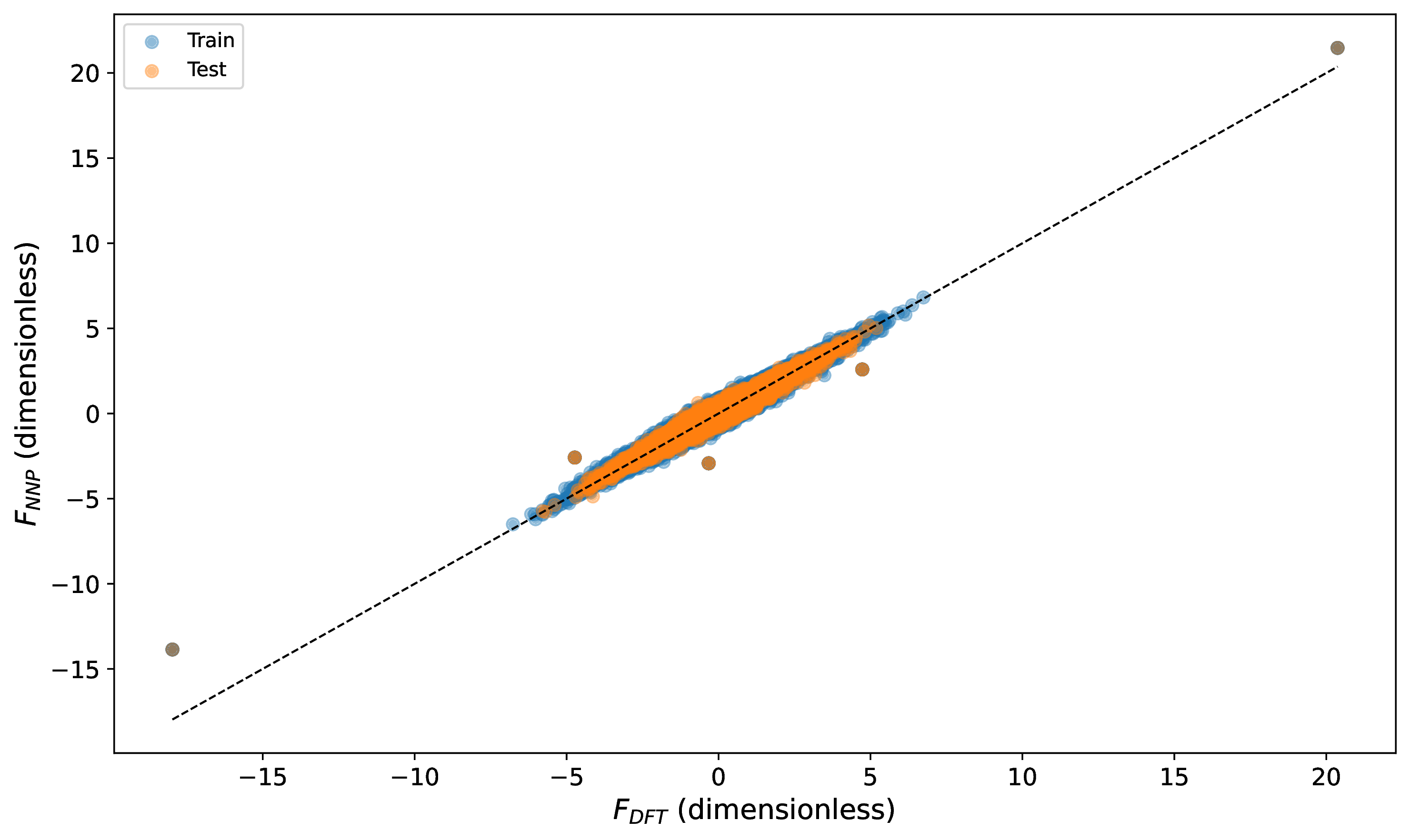}
    \end{minipage}
    \caption{Parity plots of the HDNNP predictions against the DFT reference for the training and test sets. (a)--(c) Energy per atom, $\Ennp$ versus $\Edft$, for the Si/graphene, graphene, and bulk-Si potentials. (d)--(f) Cartesian force components, $\Fnnp$ versus $\Fdft$. All quantities are shown in the internal normalized (dimensionless) units of n2p2~\cite{singraber2019parallel}, obtained by subtracting the data-set mean energy per atom and dividing by the system-specific scaling factors (Sec.~\ref{subsec:training})~\cite{sheikhi2025development}. The dashed line is the identity.}
    \label{fig:parity}
\end{figure*}

The three production HDNNPs~\cite{behler2007generalized,behler2021four} were trained with the system-specific settings of Table~\ref{tab:final} using n2p2~\cite{singraber2019parallel}. Training was extended beyond the 50 epochs used in the screening stages to 250 epochs for the Si/graphene and bulk-Si models and to 500 epochs for the graphene model, with the random seed, training/test partition, and weight initialization unchanged from the screening runs. The resulting energy and force RMSEs are compared in Table~\ref{tab:final_rmse} with the 50-epoch errors of the final screening stage [stage (v), Table~\ref{tab:stages}]. The weights of the final epoch (250, 500, and 250, respectively) were retained for each potential.

Extended training lowered the energy RMSEs of all three potentials. The test energy RMSE decreased from 1.070 to 0.989~meV/atom ($-7.6\%$) for Si/graphene, from 0.797 to 0.724~meV/atom ($-9.2\%$) for graphene, and from 4.367 to 4.268~meV/atom ($-2.3\%$) for bulk Si. The ratio of test to training energy RMSE remained essentially constant (1.41$\to$1.42, 1.07$\to$1.09, and 1.20$\to$1.22, respectively), indicating that the additional epochs improved the energy fit without widening the generalization gap. The force errors responded differently. For graphene, the training and test force RMSEs decreased by 9.6\% and 7.3\% to 65.6 and 66.2~meV\,\AA$^{-1}$, respectively. For bulk Si, the force RMSEs changed by less than 1\% ($-0.6\%$ for the training set and $+0.5\%$ for the test set). For Si/graphene, the training force RMSE decreased from 150.7 to 143.0~meV\,\AA$^{-1}$, whereas the test force RMSE increased from 150.9 to 155.0~meV\,\AA$^{-1}$ ($+2.7\%$), so that the test-to-training force ratio grew from 1.00 to 1.08. For bulk Si, the marginal changes after 50 epochs mirror the small effect of the hyperparameter stages on this model (Sec.~\ref{subsec:Hyperparameter_screening_results}) and indicate that its accuracy is limited by the reference data and the descriptor rather than by the optimization.

\begin{figure*}[!htbp]
    \centering
    \begin{minipage}{0.24\textwidth}
        \centering
        \subcaption{}
        \includegraphics[width=\linewidth]{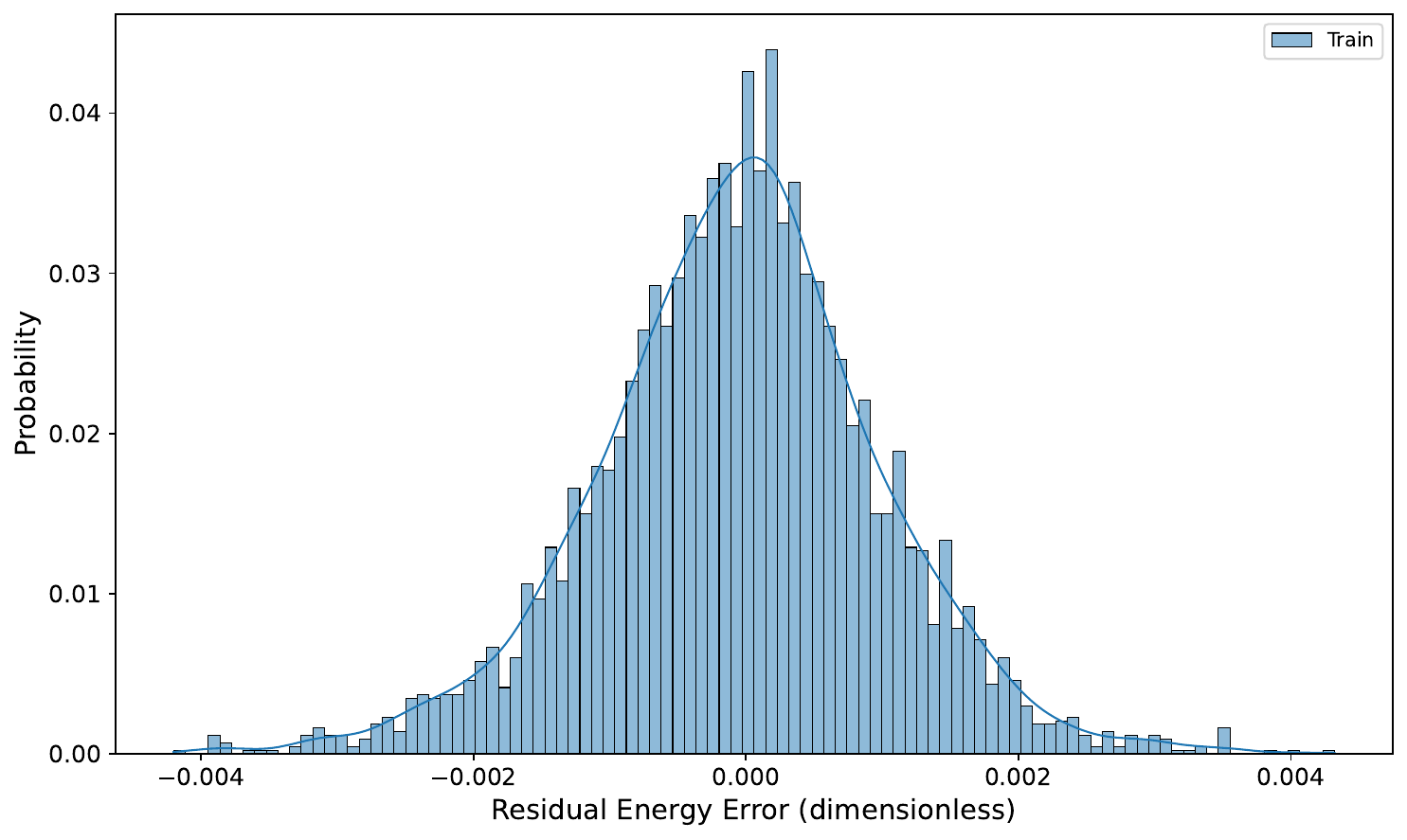}
    \end{minipage}
    \hfill
    \begin{minipage}{0.24\textwidth}
        \centering
        \subcaption{}
        \includegraphics[width=\linewidth]{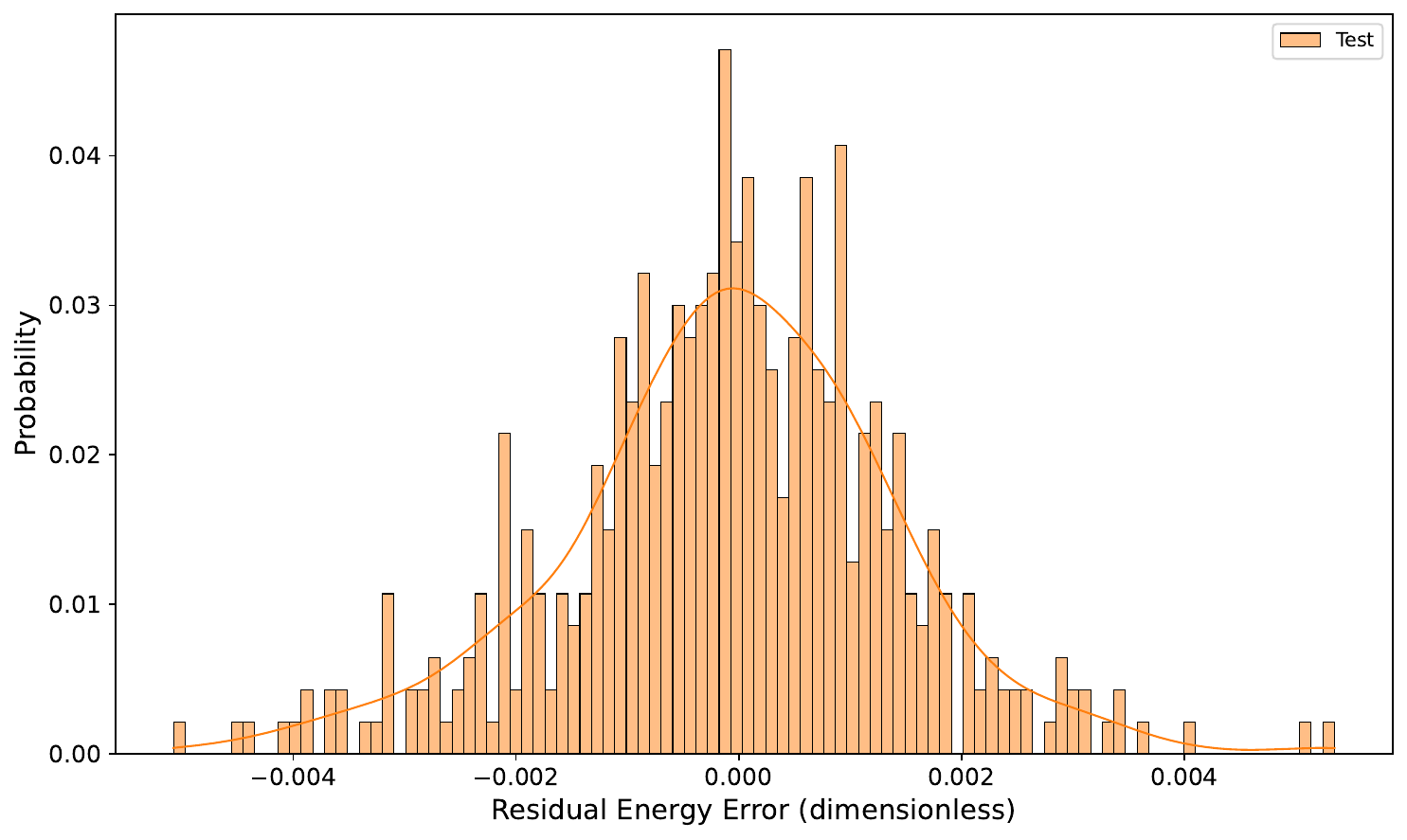}
    \end{minipage}
    \hfill
    \begin{minipage}{0.24\textwidth}
        \centering
        \subcaption{}
        \includegraphics[width=\linewidth]{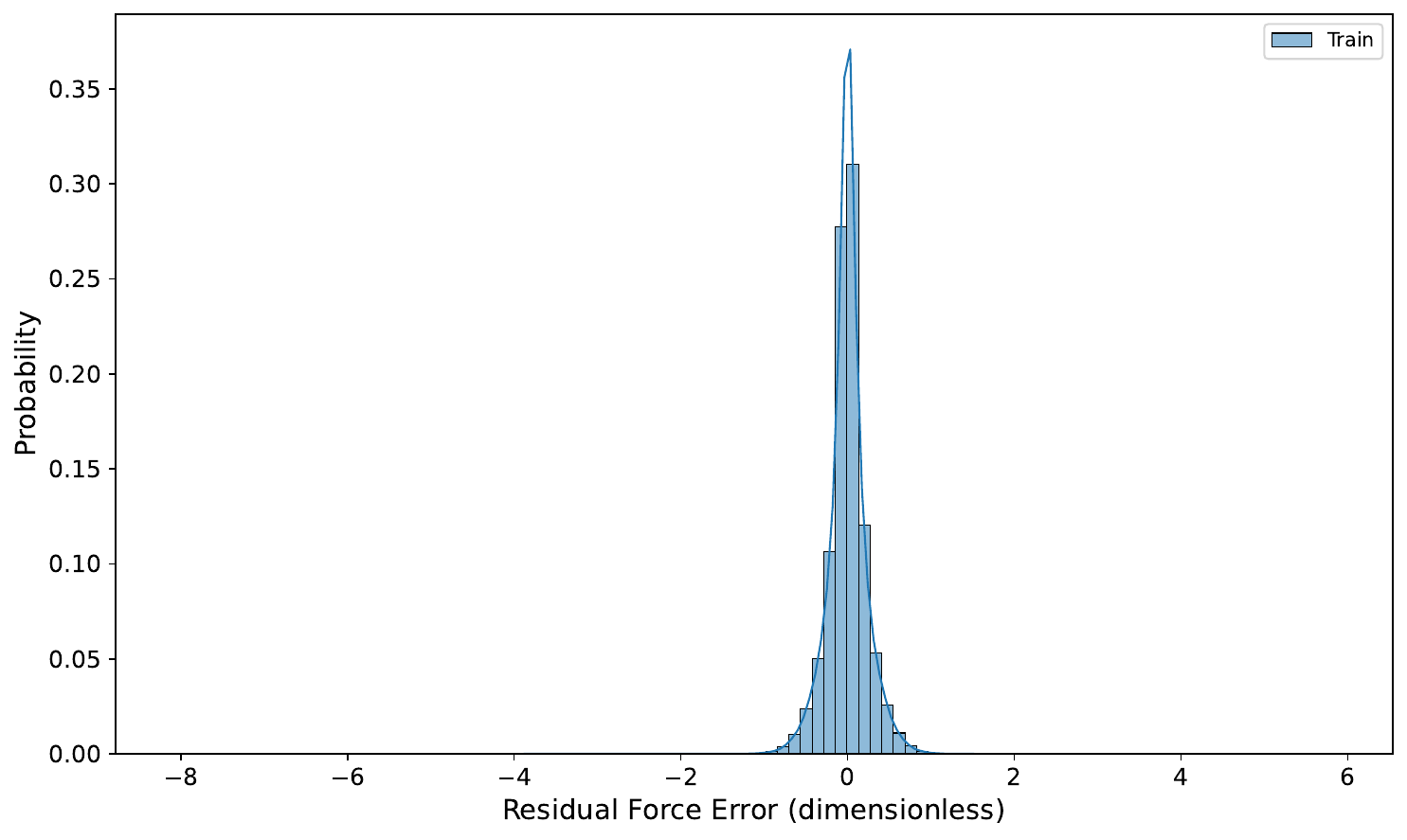}
    \end{minipage}
    \hfill
    \begin{minipage}{0.24\textwidth}
        \centering
        \subcaption{}
        \includegraphics[width=\linewidth]{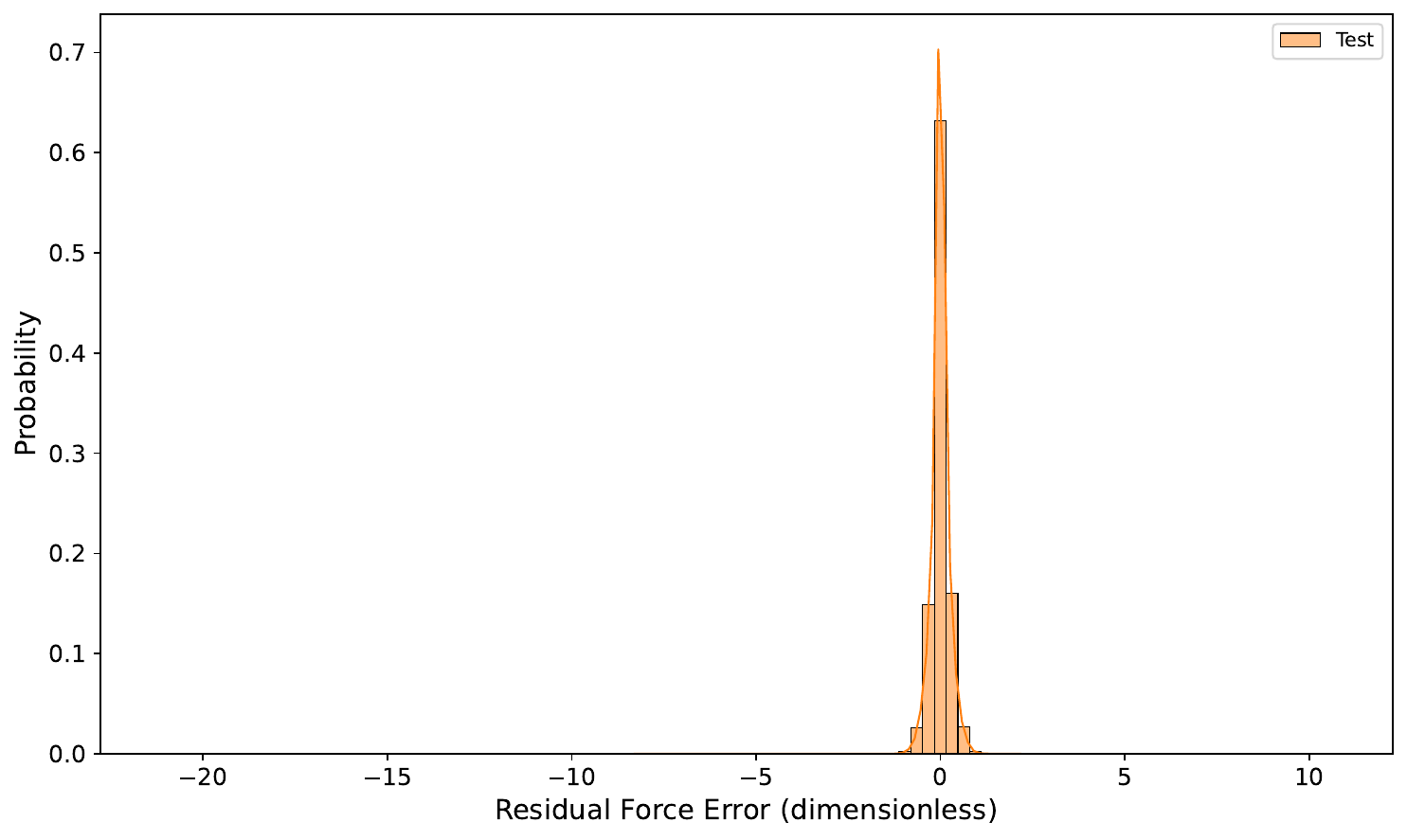}
    \end{minipage}
    \hfill
    \begin{minipage}{0.24\textwidth}
        \centering
        \subcaption{}
        \includegraphics[width=\linewidth]{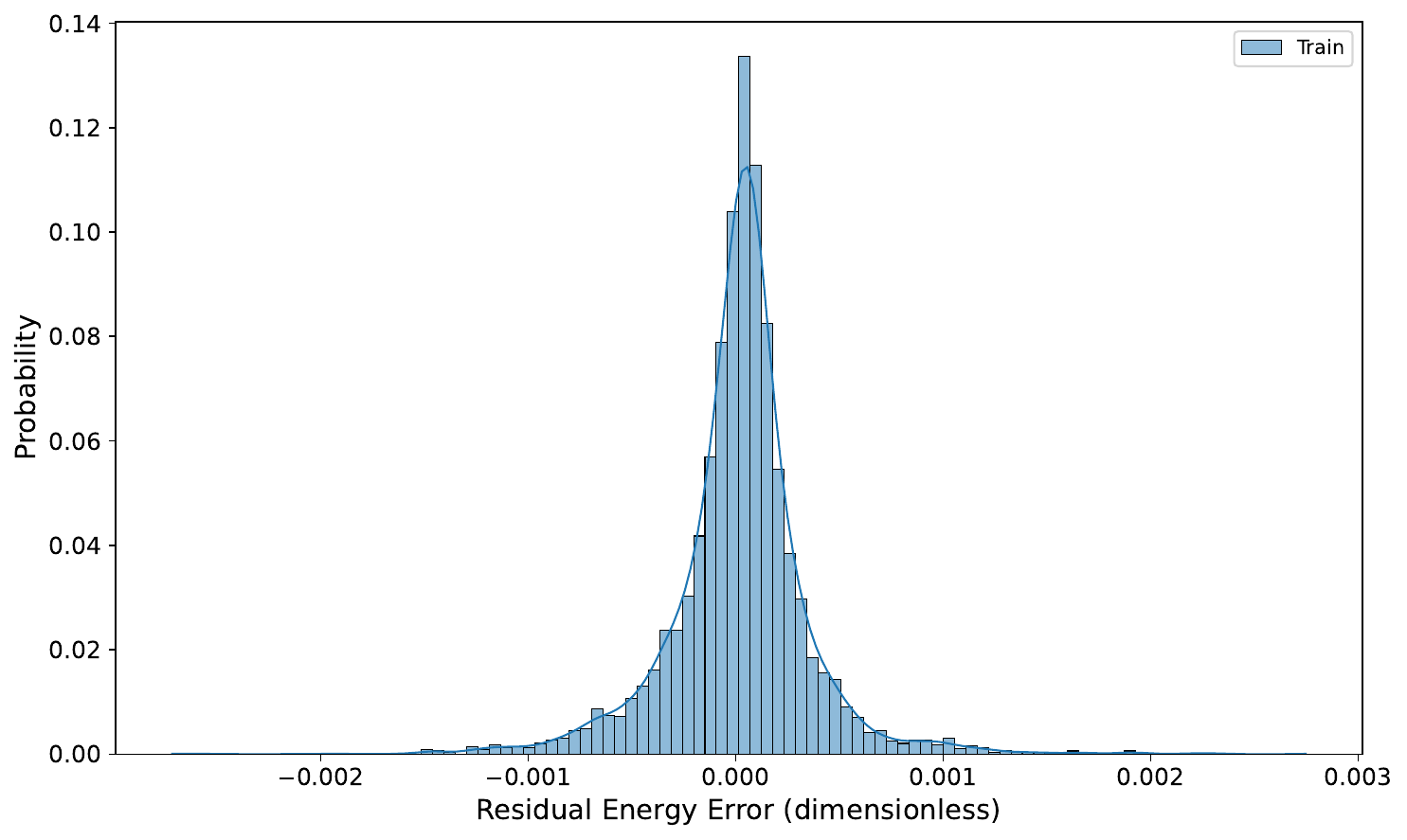}
    \end{minipage}
    \hfill
    \begin{minipage}{0.24\textwidth}
        \centering
        \subcaption{}
        \includegraphics[width=\linewidth]{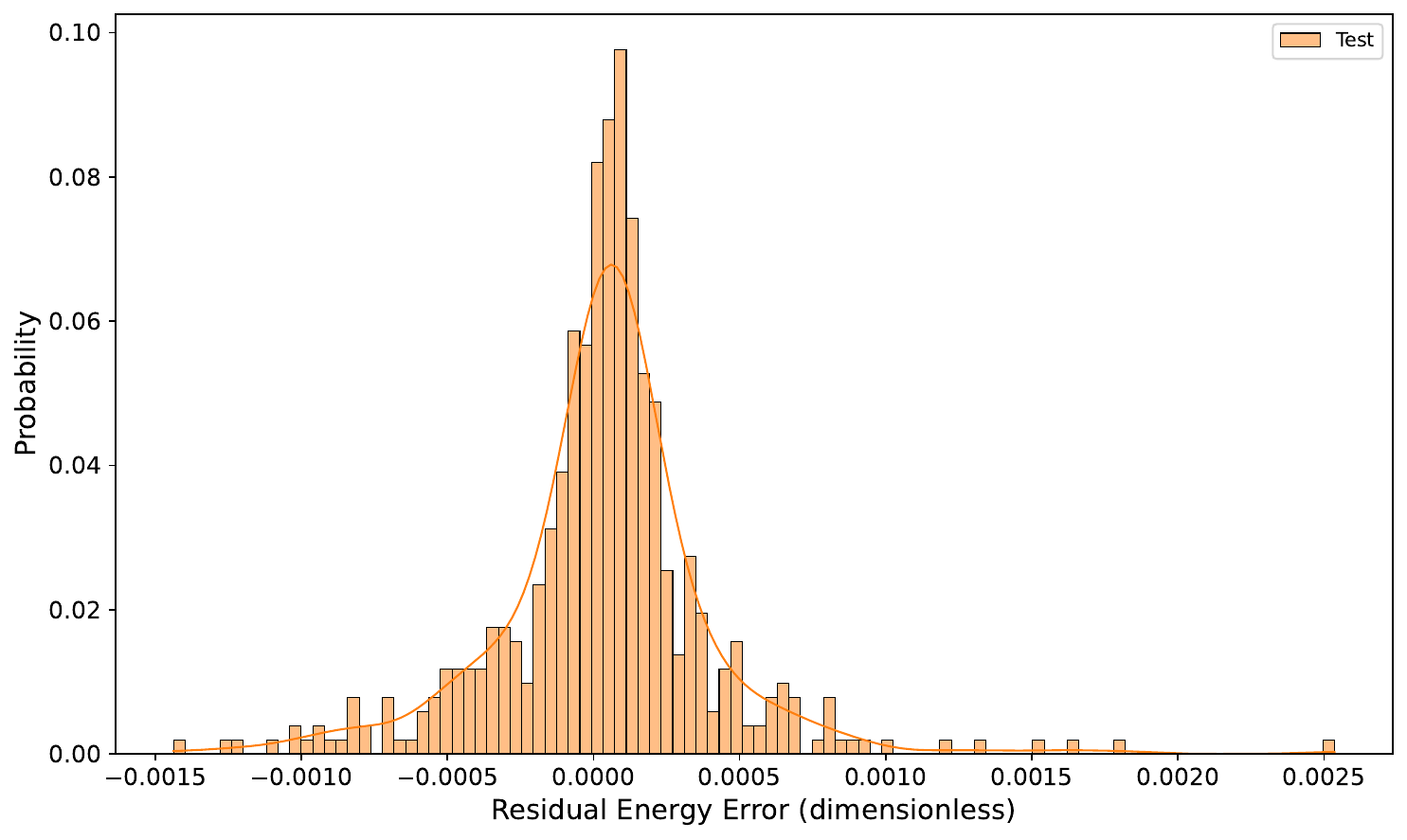}
    \end{minipage}
    \hfill
    \begin{minipage}{0.24\textwidth}
        \centering
        \subcaption{}
        \includegraphics[width=\linewidth]{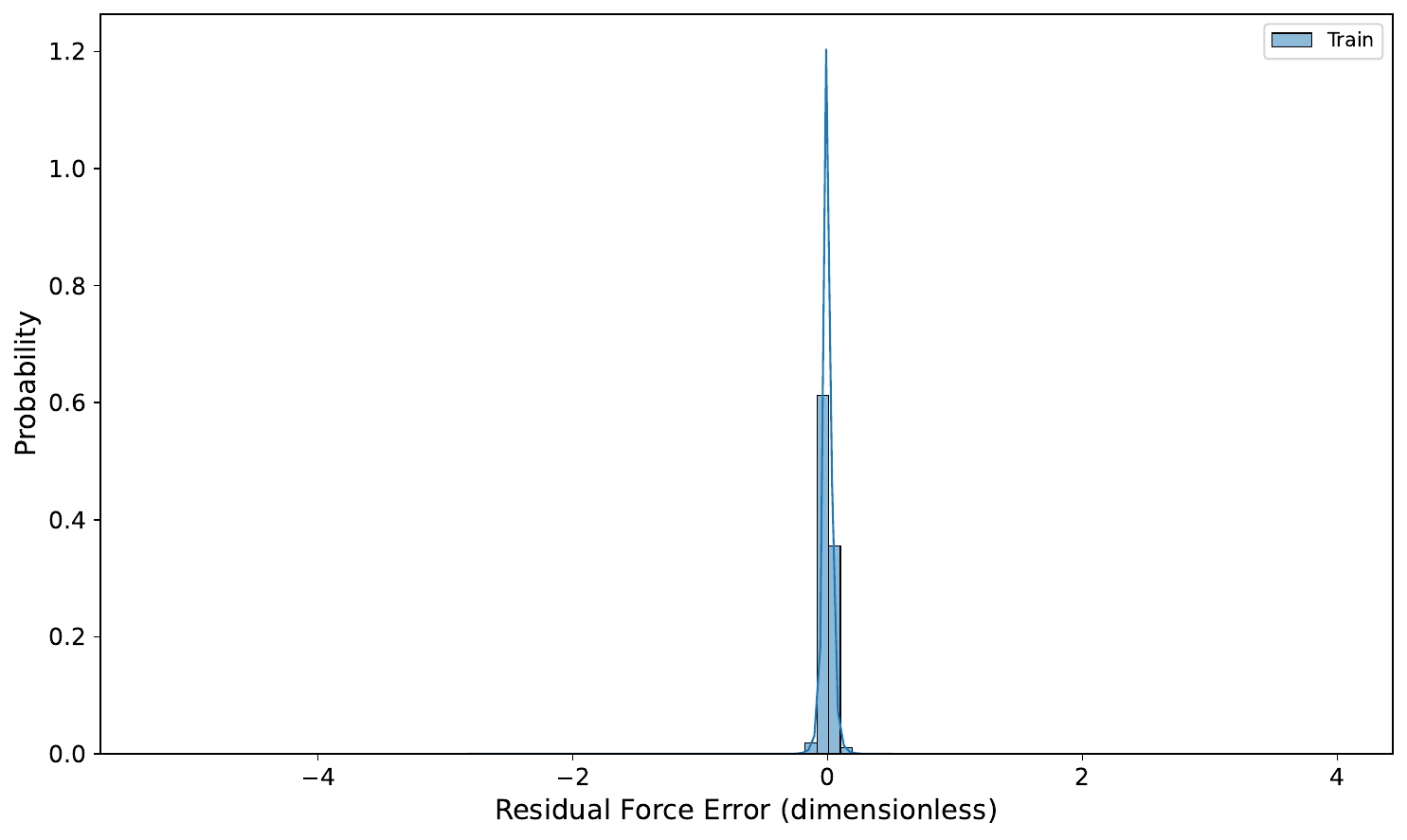}
    \end{minipage}
    \hfill
    \begin{minipage}{0.24\textwidth}
        \centering
        \subcaption{}
        \includegraphics[width=\linewidth]{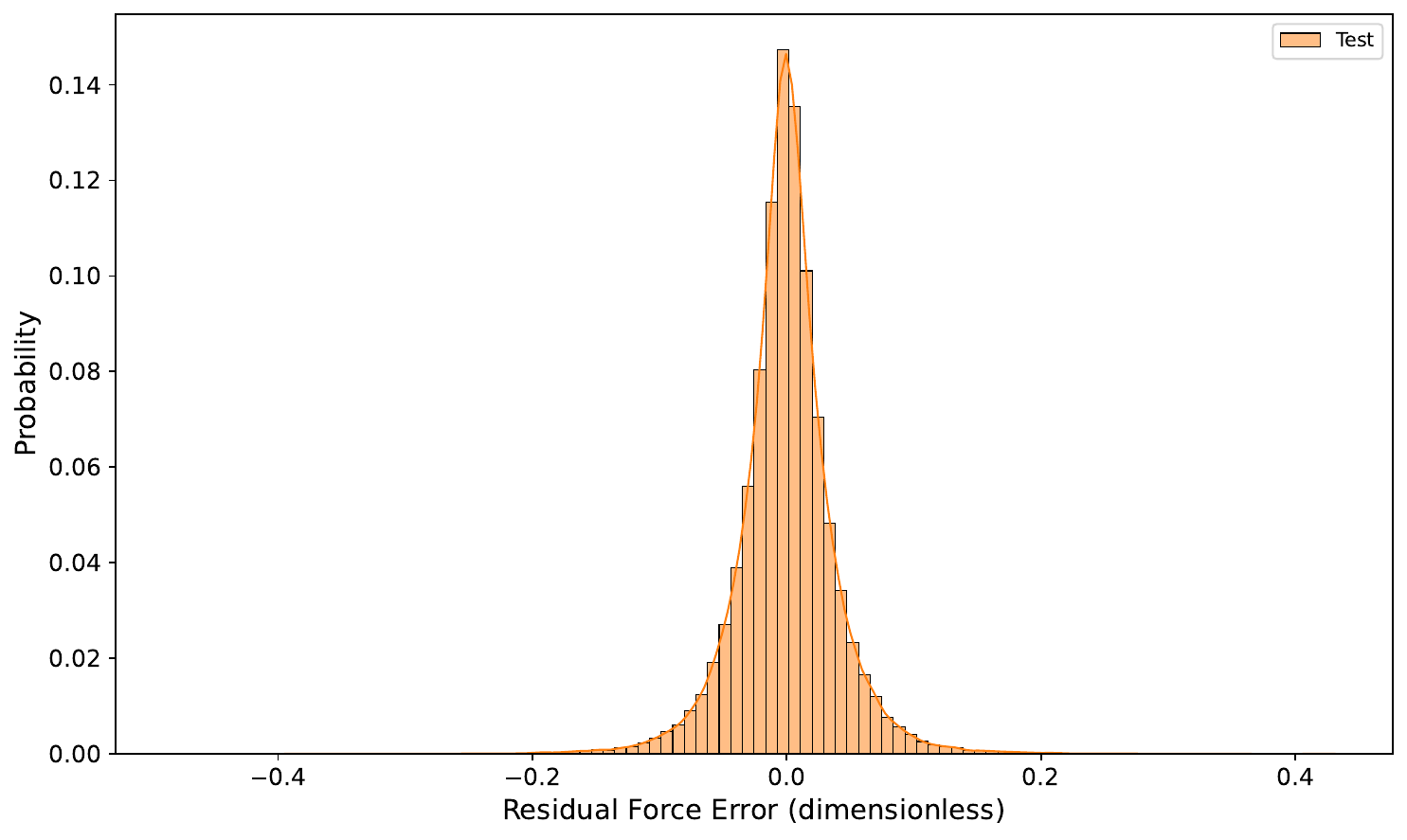}
    \end{minipage}
    \hfill
    \begin{minipage}{0.24\textwidth}
        \centering
        \subcaption{}
        \includegraphics[width=\linewidth]{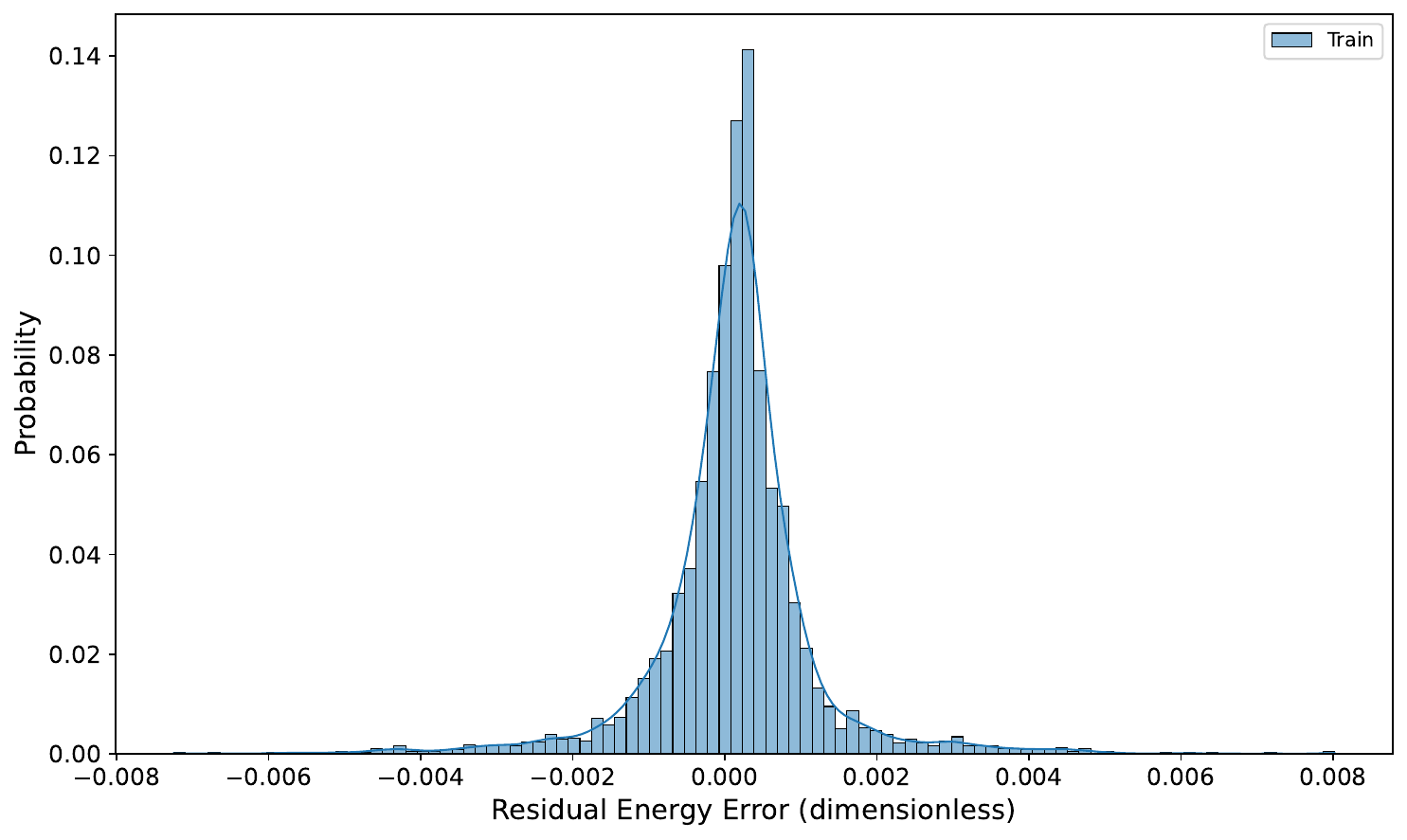}
    \end{minipage}
    \hfill
    \begin{minipage}{0.24\textwidth}
        \centering
        \subcaption{}
        \includegraphics[width=\linewidth]{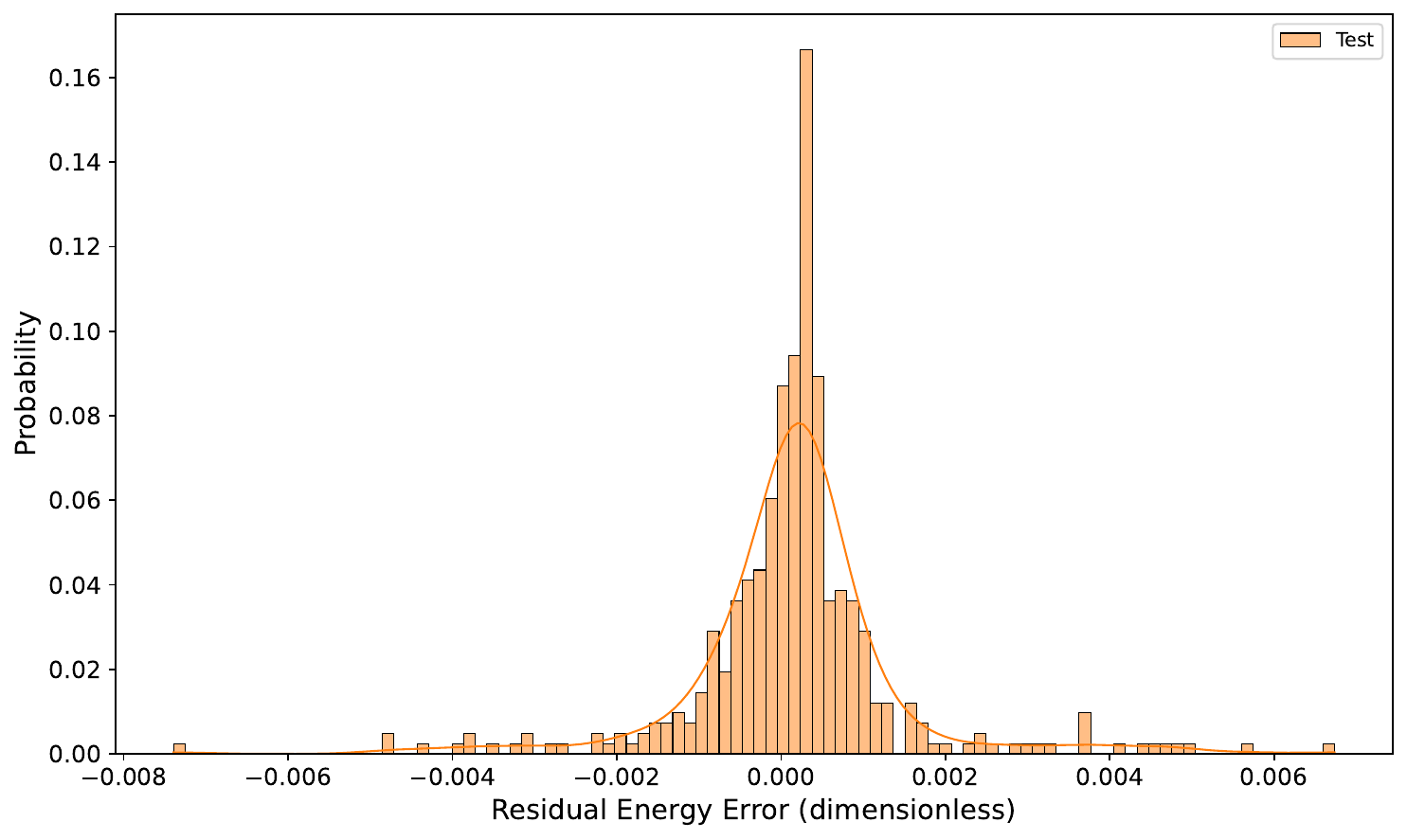}
    \end{minipage}
    \hfill
    \begin{minipage}{0.24\textwidth}
        \centering
        \subcaption{}
        \includegraphics[width=\linewidth]{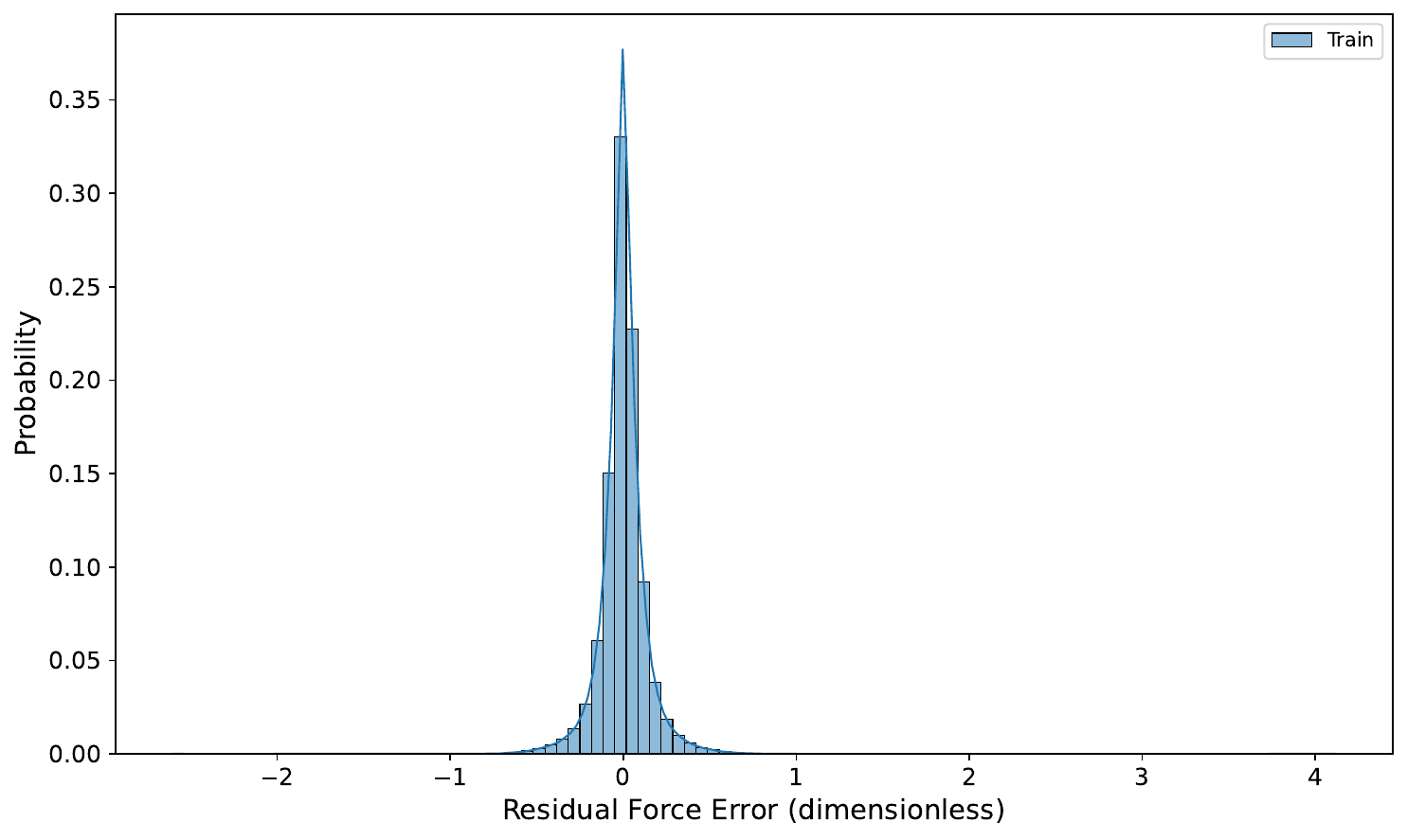}
    \end{minipage}
    \hfill
    \begin{minipage}{0.24\textwidth}
        \centering
        \subcaption{}
        \includegraphics[width=\linewidth]{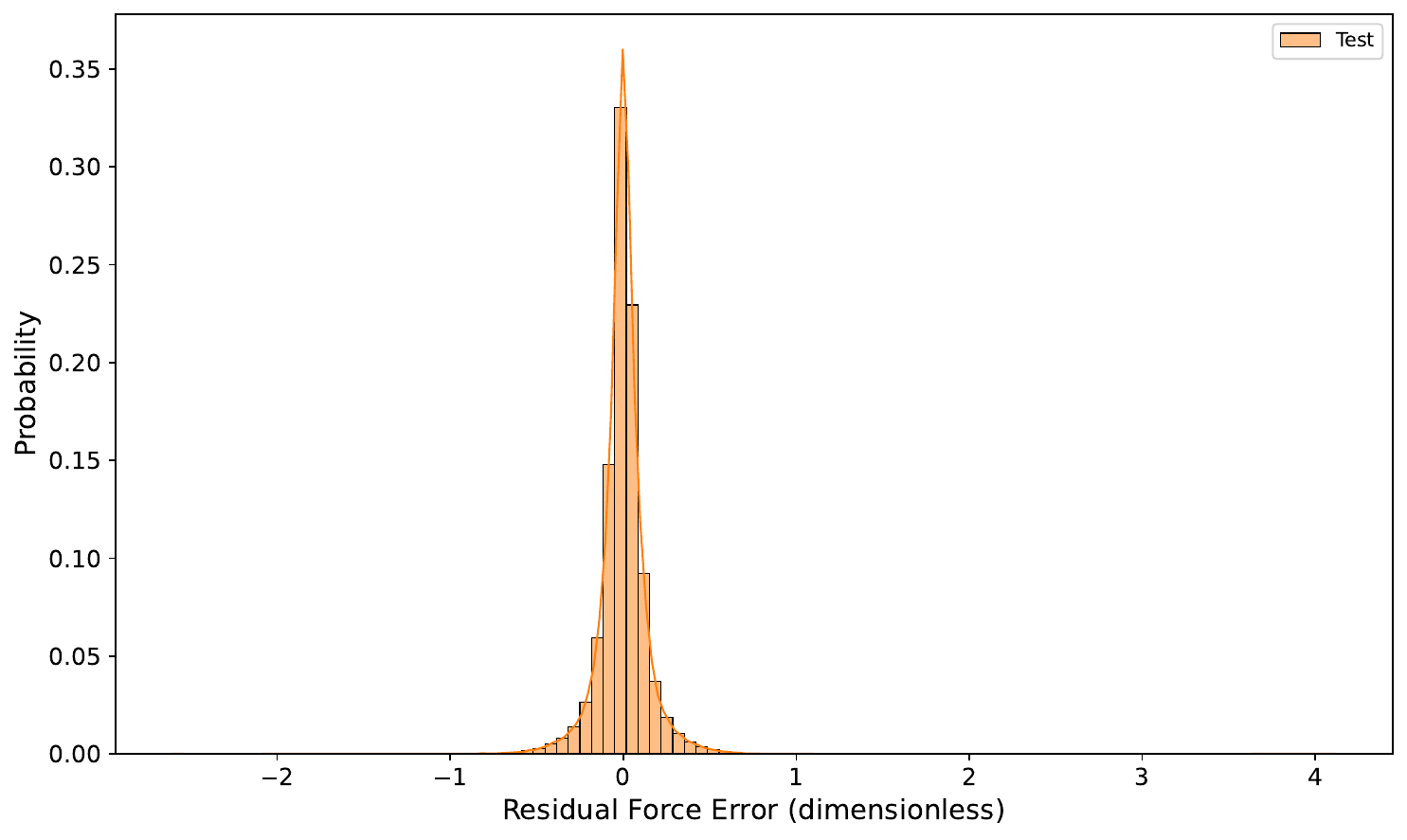}
    \end{minipage}
    \caption{Normalized distributions of the residuals $\Ennp-\Edft$ of the energy per atom (first and second columns) and $\Fnnp-\Fdft$ of the force components (third and fourth columns) for the training and test sets of the (a)--(d) Si/graphene, (e)--(h) graphene, and (i)--(l) bulk-Si potentials. Solid lines are kernel density estimates. Residuals are given in the internal normalized (dimensionless) units of n2p2. The horizontal extent of the force panels is set by the few largest residuals; the bulk of each force distribution lies within approximately $\pm 1$.}
    \label{fig:residuals}
\end{figure*}

\begin{figure*}[!htbp]
    \centering
    \captionsetup[subfigure]{font=footnotesize,skip=2pt}

    \begin{subfigure}{.24\textwidth}
        \centering
        \includegraphics[width=\linewidth]{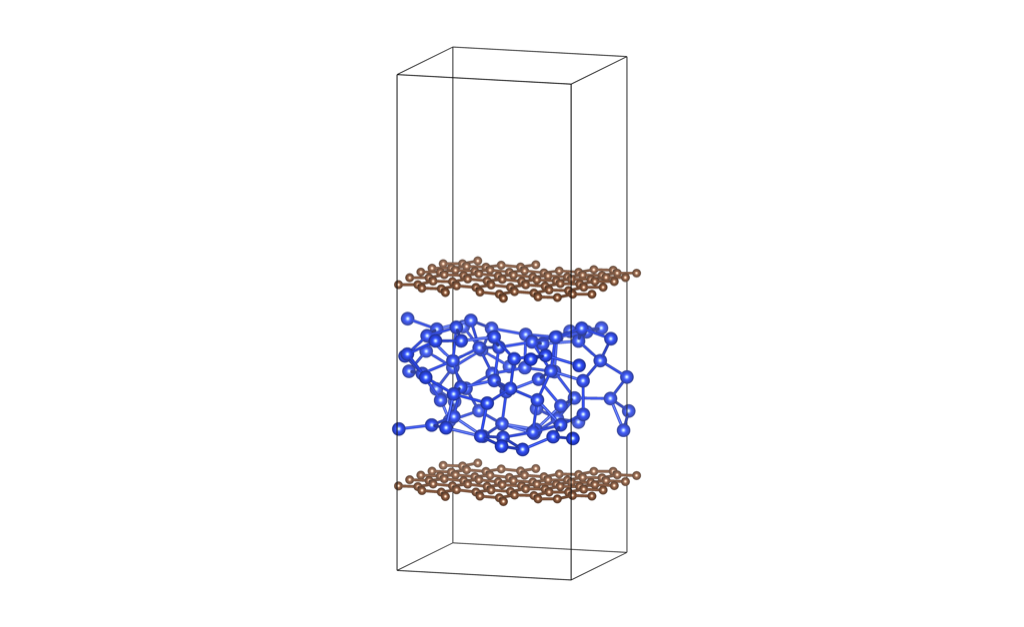}
        \caption{Interface-1}
    \end{subfigure}\hfill
    \begin{subfigure}{.24\textwidth}
        \centering
        \includegraphics[width=\linewidth]{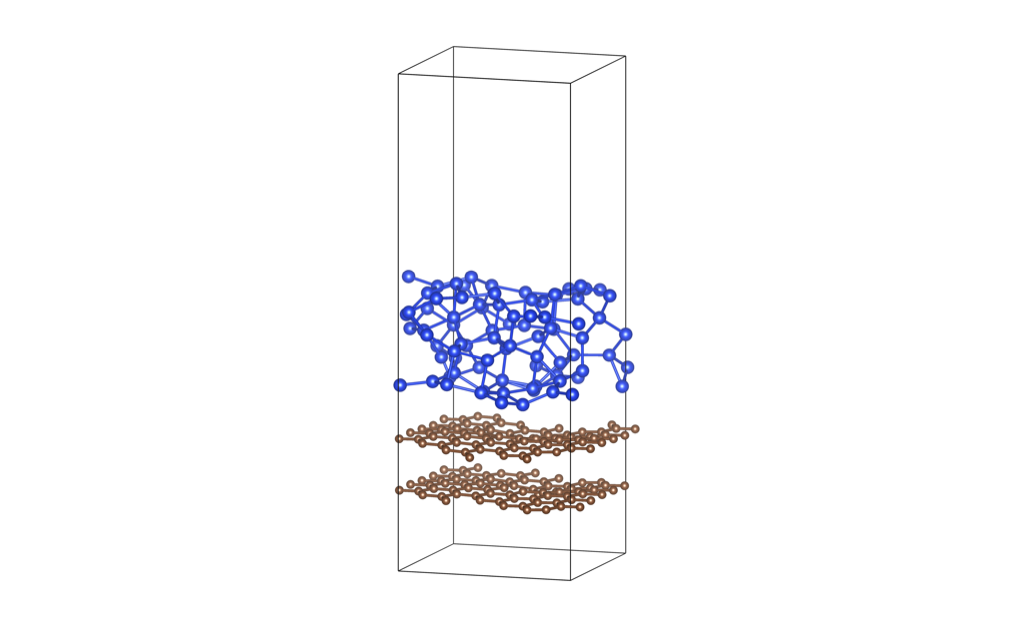}
        \caption{Interface-2}
    \end{subfigure}\hfill
    \begin{subfigure}{.24\textwidth}
        \centering
        \includegraphics[width=\linewidth]{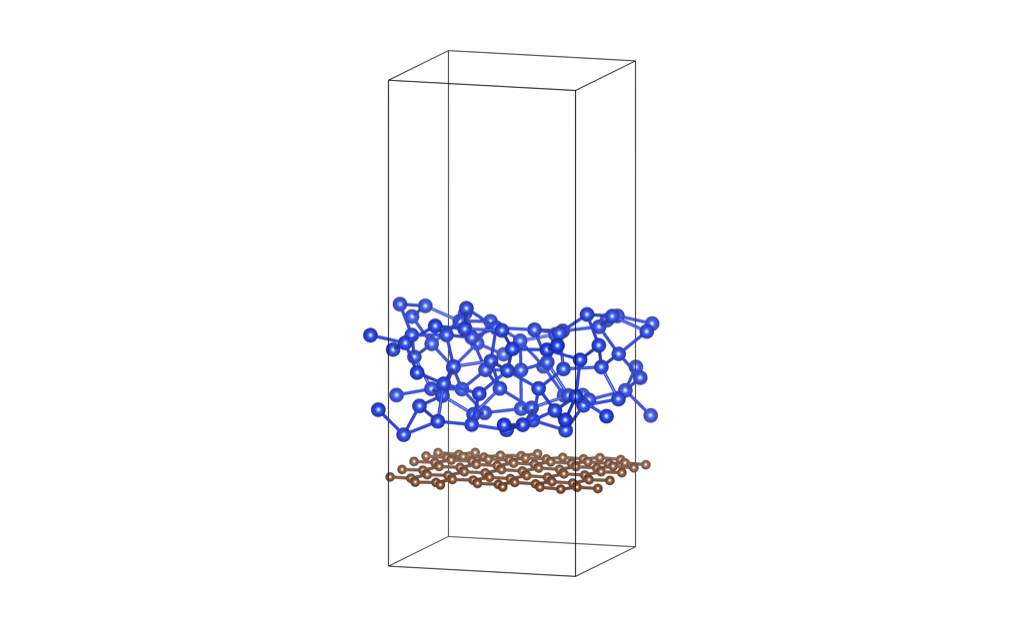}
        \caption{Interface-3}
    \end{subfigure}\hfill
    \begin{subfigure}{.24\textwidth}
        \centering
        \includegraphics[width=\linewidth]{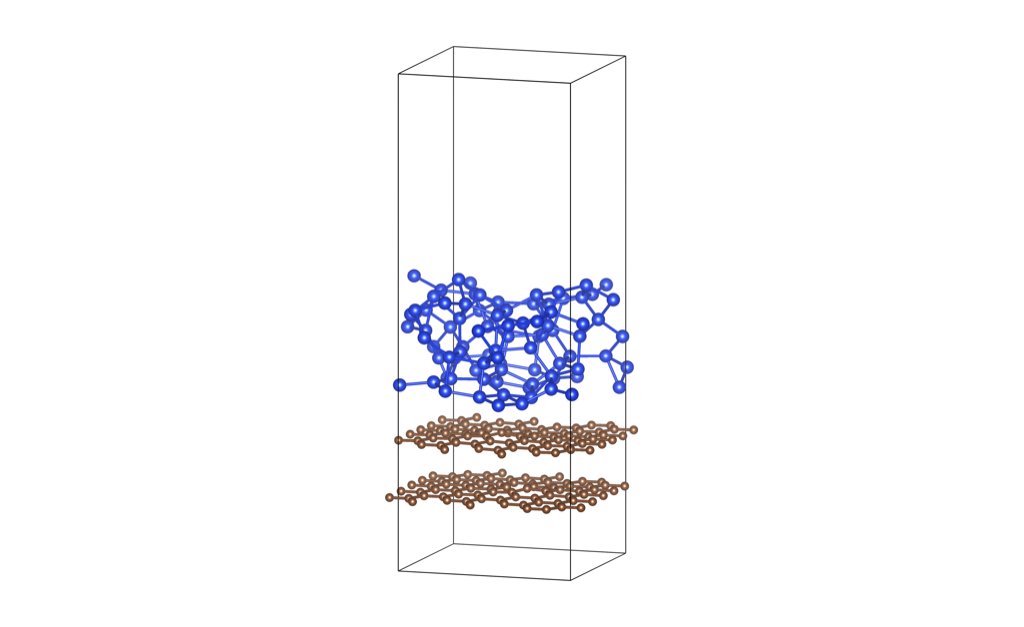}
        \caption{Interface-4}
    \end{subfigure}

    \vspace{2mm}

    \begin{subfigure}{.33\textwidth}
        \centering
        \includegraphics[width=\linewidth]{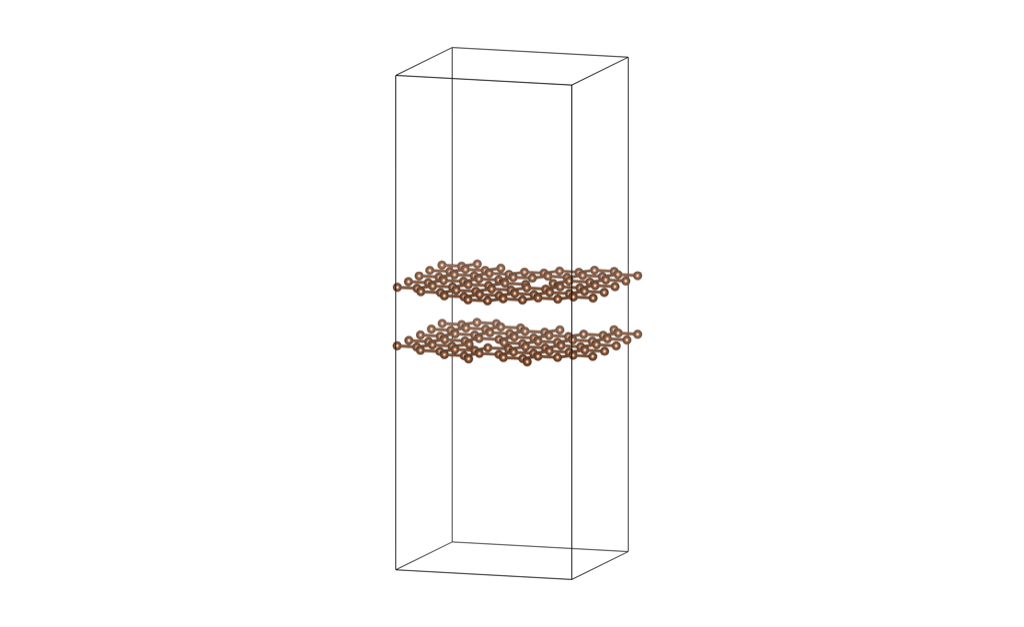}
        \caption{Graphene-1}
    \end{subfigure}\hfill
    \begin{subfigure}{.33\textwidth}
        \centering
        \includegraphics[width=\linewidth]{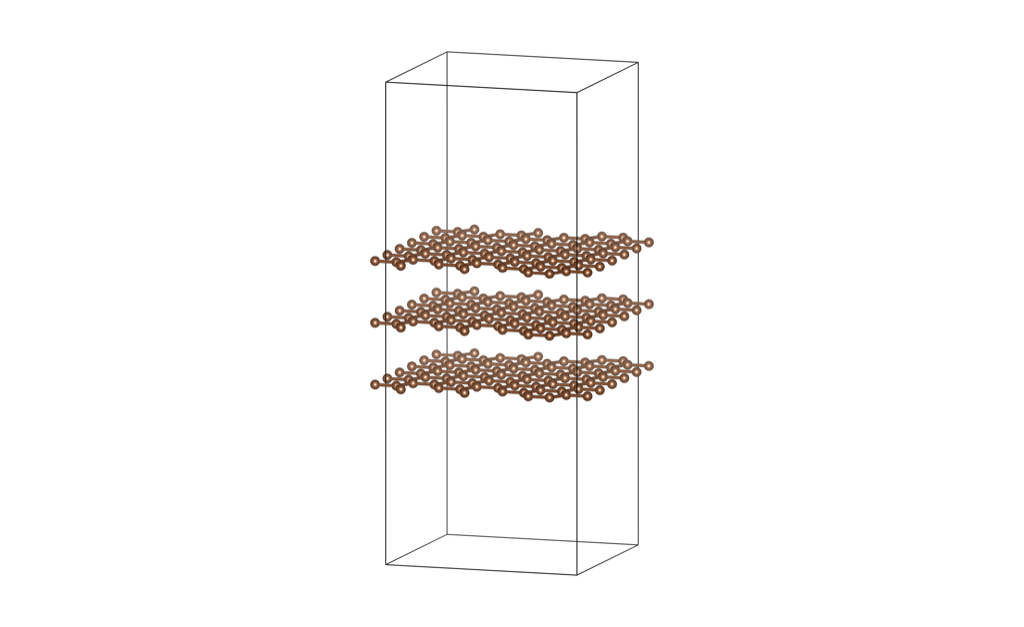}
        \caption{Graphene-2}
    \end{subfigure}\hfill
    \begin{subfigure}{.33\textwidth}
        \centering
        \includegraphics[width=\linewidth]{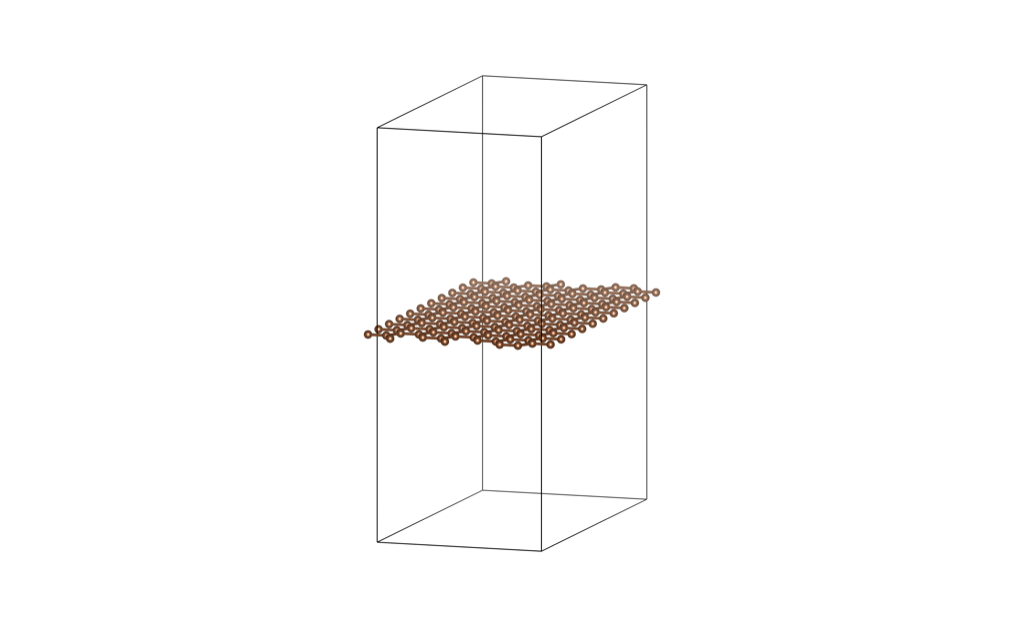}
        \caption{Graphene-3}
    \end{subfigure}\hfill

    \vspace{2mm}

    \begin{subfigure}{.33\textwidth}
        \centering
        \includegraphics[width=\linewidth]{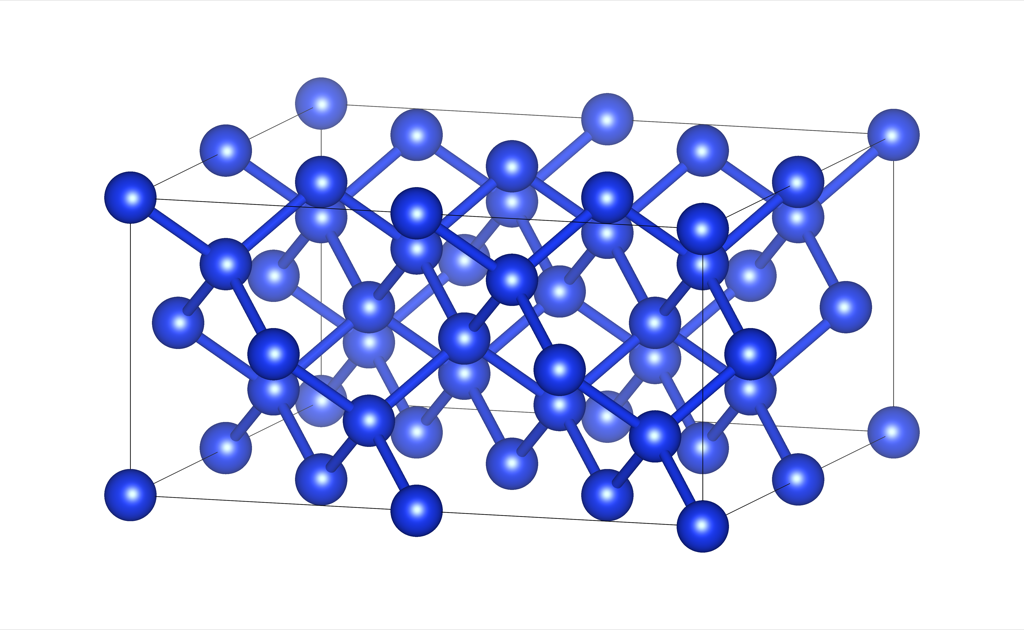}
        \caption{Silicon-1}
    \end{subfigure}\hfill
    \begin{subfigure}{.33\textwidth}
        \centering
        \includegraphics[width=\linewidth]{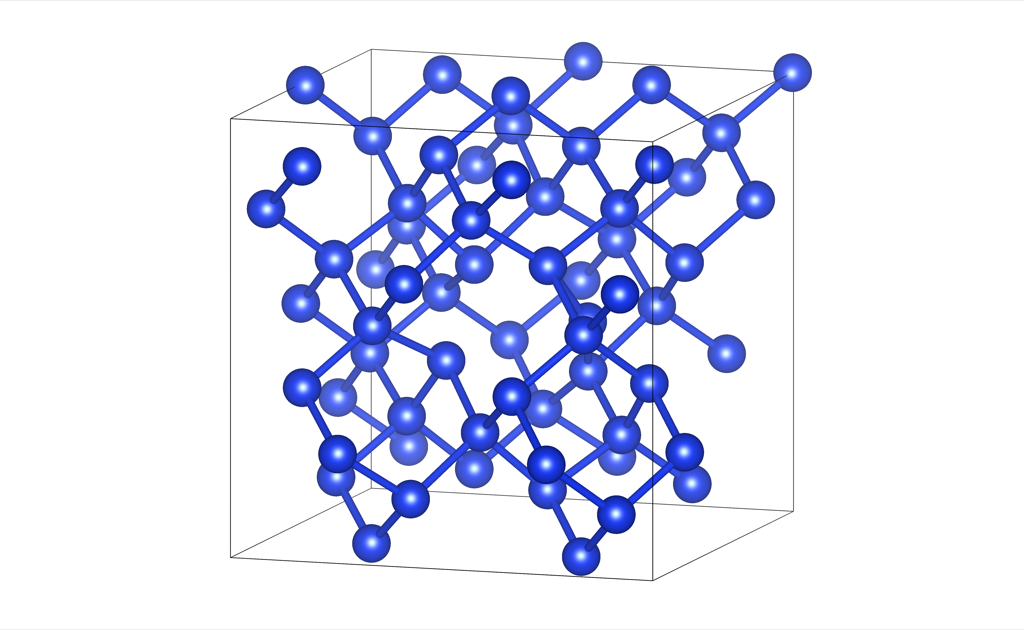}
        \caption{Silicon-2}
    \end{subfigure}\hfill
    \begin{subfigure}{.33\textwidth}
        \centering
        \includegraphics[width=\linewidth]{figures/predict/silicon/silicon2_out.png}
        \caption{Silicon-3}
    \end{subfigure}\hfill

    \caption{Structures used for independent validation: (a)--(d) Si/graphene interfaces, (e)--(g) graphene, and (h)--(j) bulk Si. Compositions are listed in Table~\ref{tab:validation}.}
    \label{fig:validation_structures}
\end{figure*}

Figure~\ref{fig:parity} compares the HDNNP predictions with the DFT reference for all training and test configurations. The predicted energies follow the identity line over the full range sampled by each data set [Figs.~\ref{fig:parity}(a)--\ref{fig:parity}(c)]. Because the normalization is a linear transformation, the shape of each distribution and the relative position of all points are preserved, whereas the absolute scale differs from that of the physical energies. The statistics of the physical per-atom reference energies of each data set, grouped by structure type, are listed in Table~\ref{tab:eref_stats}. The Si/graphene energies fall into two groups separated by an empty interval of approximately 0.48~eV/atom, from $-6.04$~eV/atom (the highest energy of the bilayer interfaces) to $-5.56$~eV/atom (the lowest energy of the monolayer interfaces), while the group means differ by 0.78--1.00~eV/atom [Table~\ref{tab:eref_stats} and Fig.~\ref{fig:dataset}(d)]. The separation is a composition effect: the bilayer interfaces ($x_{\mathrm{C}} = 0.65$) contain a larger fraction of the more strongly bound carbon atoms than the monolayer interfaces ($x_{\mathrm{C}} = 0.46$--0.48) and therefore form the lower-energy group. Because the normalization subtracts a single mean energy per atom, this offset is retained in the training targets. Both groups are reproduced with the same accuracy. Within each structure type, the reference energies span 0.27--0.34~eV/atom for Si/graphene, 0.34--0.44~eV/atom for graphene, and 0.58--0.67~eV/atom for bulk Si. The force parity plots are shown in Figs.~\ref{fig:parity}(d)--\ref{fig:parity}(f).

The Pearson correlation coefficients between the predicted and reference values (Table~\ref{tab:pearson}) summarize the parity plots. Because $r$ is invariant under the linear normalization of n2p2, the coefficients computed in normalized units are identical to those in physical units. For the energies, $r$ exceeds 0.9996 for all models and both data partitions. Since $r$ measures the error relative to the spread of the reference data, it is interpreted together with the RMSE. The energy correlation coefficients of the graphene potential ($r_E = 0.999992$ and $0.999991$ for the training and test sets, respectively) and of the Si/graphene potential ($r_E = 0.999998$ and $0.999996$) indicate a near-perfect linear correlation with the DFT reference energies. For Si/graphene, this value is further raised by the separation between the monolayer and bilayer interface groups (Table~\ref{tab:eref_stats}), which dominates the variance of the reference energies; the RMSEs in Table~\ref{tab:final_rmse} therefore provide the more direct measure of accuracy. The lowest energy correlation is obtained for bulk Si ($r_E = 0.999655$ on the test set), in line with its larger energy RMSE. For the forces, the graphene model attains $r_F = 0.9992$, followed by bulk Si ($r_F = 0.9911$) and Si/graphene ($r_F = 0.9689$). The correlation coefficient of the interface forces is thus distinctly lower than that of the other two models, which indicates that the interface force errors are large relative to the spread of the reference forces. In all cases, the training and test coefficients are nearly identical, consistent with the small generalization gaps in Table~\ref{tab:final_rmse}.

The residual distributions in Fig.~\ref{fig:residuals} provide a more detailed view of the errors; as in Fig.~\ref{fig:parity}, the residuals are given in normalized units. All energy residuals are centered close to zero, indicating that none of the potentials carries a significant systematic energy offset. For Si/graphene, the energy residuals are approximately Gaussian; most lie within $\pm 2\times10^{-3}$, and the extreme values reach approximately $\pm 4\times10^{-3}$ for the training set and $\pm 5\times10^{-3}$ for the test set [Figs.~\ref{fig:residuals}(a) and \ref{fig:residuals}(b)]. The graphene and bulk-Si energy residuals are more sharply peaked and heavy-tailed. For graphene, most residuals lie within $\pm 1\times10^{-3}$, with isolated values up to about $2.5\times10^{-3}$ [Figs.~\ref{fig:residuals}(e) and \ref{fig:residuals}(f)]. For bulk Si, the tails extend to approximately $\pm 8\times10^{-3}$ [Figs.~\ref{fig:residuals}(i) and \ref{fig:residuals}(j)]. The force residuals of all three models are sharply peaked at zero, with a symmetric central distribution. The test-set force residuals of graphene lie within approximately $\pm 0.5$ [Fig.~\ref{fig:residuals}(h)], whereas the Si/graphene test set contains the large outliers identified in Fig.~\ref{fig:parity}(d) [Fig.~\ref{fig:residuals}(d)].

Among the three potentials, the graphene model is the most accurate, with test RMSEs of 0.724~meV/atom and 66.2~meV\,\AA$^{-1}$. The bulk-Si energy RMSE is about six times that of the graphene model, and its force RMSE is about twice as large (128.2~meV\,\AA$^{-1}$), while the Si/graphene force RMSE (155.0~meV\,\AA$^{-1}$) is more than twice that of graphene. The higher force error of the interface model is consistent with the greater complexity of its data set, which combines covalent Si--Si and C--C bonding, Si--C interactions at the interface, nonlocal van der Waals interactions, and the structural disorder of amorphous Si within a single two-element potential. The larger energy error of the bulk-Si model probably arises from its reference data, which span 300--1600~K and include highly disordered high-temperature configurations. Additionally, sub-sampling every 100th frame from 21 trajectories (three structure types at seven temperatures) yields only $\approx$200 configurations per trajectory, which may provide insufficient coverage of the configurational space sampled at high temperatures.

\subsection{Independent validation and transferability}
\label{sec:validation}

\begin{table*}
\caption{\label{tab:validation}%
Independent validation of the three HDNNPs. $\Edft$ and $\Ennp$ are the total energies (eV) of each structure from DFT and from the HDNNP, $\Delta E = \Ennp - \Edft$ is the total deviation (eV), and $\Delta E/N$ is the deviation per atom (meV/atom). The last column gives $|\Delta E/N|$ relative to the test energy RMSE of the corresponding potential (0.989, 0.724, and 4.268~meV/atom for Si/graphene, graphene, and bulk Si; Table~\ref{tab:final_rmse}).}
\begin{ruledtabular}
\begin{tabular}{lllrrrrr}
Structure & Description & Composition & $\Edft$ & $\Ennp$ & $\Delta E$ & $\Delta E/N$ & $|\Delta E/N|/\mathrm{RMSE}$ \\
\hline
Interface-1 & Graphene/a-Si/graphene & C$_{120}$Si$_{64}$ & $-1161.03$ & $-1153.70$ & $+$7.33 & $+$39.8 & 40.3 \\
Interface-2 & a-Si/AA bilayer, one SV per layer & C$_{118}$Si$_{64}$ & $-1131.69$ & $-1133.39$ & $-$1.70 & $-$9.3 & 9.4 \\
Interface-3 & a-Si (3 Si removed)/monolayer & C$_{60}$Si$_{61}$ & $-682.10$ & $-680.30$ & $+$1.80 & $+$14.9 & 15.0 \\
Interface-4 & Interface-2 with 2 Si removed & C$_{118}$Si$_{62}$ & $-1124.31$ & $-1124.84$ & $-$0.53 & $-$2.9 & 3.0 \\[3pt]
Graphene-1 & AA bilayer, one SV per layer & C$_{118}$ & $-1073.29$ & $-1078.93$ & $-$5.64 & $-$47.8 & 66.0 \\
Graphene-2 & Pristine trilayer & C$_{180}$ & $-1660.01$ & $-1630.51$ & $+$29.50 & $+$163.9 & 226.4 \\
Graphene-3 & Pristine monolayer, doubled along $x$ & C$_{120}$ & $-1106.78$ & $-1106.61$ & $+$0.17 & $+$1.4 & 2.0 \\[3pt]
Silicon-1 & Diamond, $2\times2\times1$ (mp-149) & Si$_{32}$ & $-170.64$ & $-170.13$ & $+$0.51 & $+$15.9 & 3.7 \\
Silicon-2 & Diamond with Frenkel pair & Si$_{64}$ & $-336.75$ & $-336.56$ & $+$0.19 & $+$3.0 & 0.7 \\
Silicon-3 & $\beta$-Sn type, $2\times2\times2$ (mp-92) & Si$_{32}$ & $-176.27$ & $-176.42$ & $-$0.15 & $-$4.7 & 1.1 \\
\end{tabular}
\end{ruledtabular}
\end{table*}

\begin{figure}[!htbp]
\centering
\includegraphics[width=\linewidth]{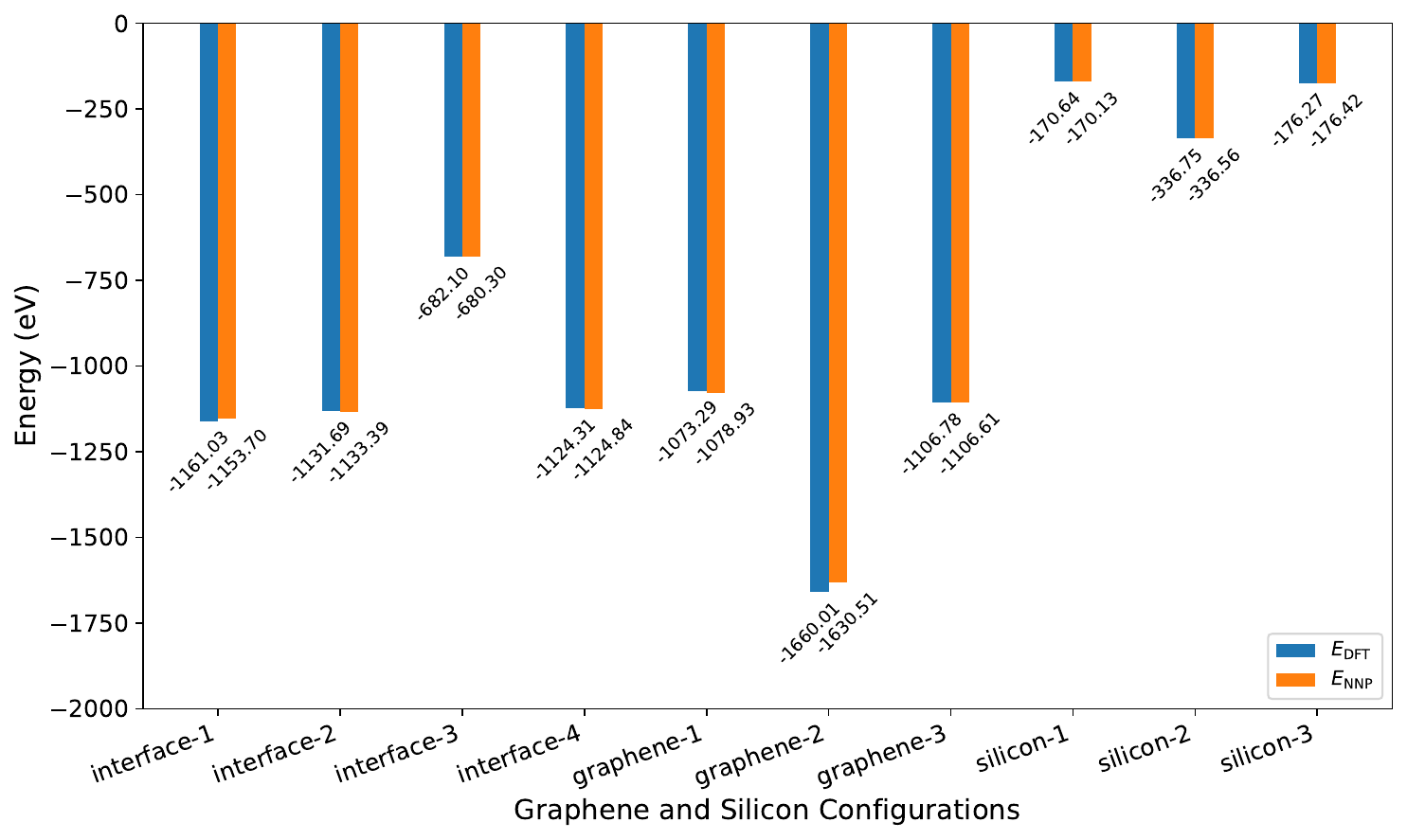}
\caption{\label{fig:validation_bar}Comparison of DFT ($E_{\mathrm{DFT}}$) and HDNNP ($E_{\mathrm{NNP}}$) total energies for the validation structures of Fig.~\ref{fig:validation_structures}.}
\end{figure}

\begin{figure*}[!htbp]
\centering
\includegraphics[width=\linewidth]{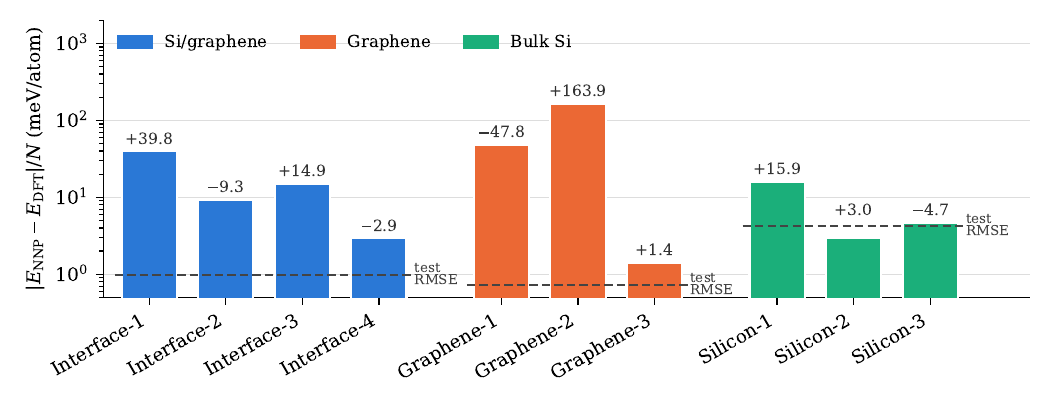}
\caption{\label{fig:validation_bar_error}Independent validation of the HDNNPs. Absolute deviation per atom between the HDNNP and DFT total energies on a logarithmic scale; the signed values are given above the bars. Dashed lines mark the test energy RMSE of the corresponding potential (Table~\ref{tab:final_rmse}).}
\end{figure*}

To assess transferability beyond the AIMD trajectories used for training, the HDNNPs were applied to the unseen structures (Fig.~\ref{fig:validation_structures}). The DFT and HDNNP total energies are listed in Table~\ref{tab:validation} and Figure~\ref{fig:validation_bar}, and the deviations per atom, $\Delta E/N = (\Ennp-\Edft)/N$, are compared with the test RMSEs in Fig.~\ref{fig:validation_bar_error}.

The deviations range from 1.4 to 164~meV/atom, i.e., from 0.7 to 226 times the test RMSE, and increase with the dissimilarity between the validation structures and the training data. Test-level accuracy is retained for structures whose local environments are represented in the training set: the doubled pristine monolayer (Graphene-3, 1.4~meV/atom), the Frenkel pair in Si$_{64}$ (Silicon-2, 3.0~meV/atom), whose vacancy and interstitial are each sampled in the bulk-Si data, and the defective-bilayer interface with two Si atoms removed (Interface-4, 2.9~meV/atom). Larger deviations arise for structures that contain features not present in the training data. Single vacancies occur in the Si/graphene training data only in monolayer interfaces, and the a-Si slab always contains 64 atoms; the SV defective bilayer interface (Interface-2) and the Si-deficient monolayer interface (Interface-3) deviate by $-9.3$ and $+14.9$~meV/atom, respectively. The deviation does not, however, increase systematically with the number of such features: Interface-4, obtained by removing two Si atoms from Interface-2, deviates by only $-2.9$~meV/atom, which suggests partial cancellation of errors and shows that agreement for an individual structure does not by itself establish transferability. The largest deviations occur for environments absent from the training data. In the graphene/a-Si/graphene structure (Interface-1), both surfaces of the a-Si slab contact graphene, whereas one surface faces vacuum in all training configurations; the deviation is $+39.8$~meV/atom. The AA bilayer with one SV in each layer (Graphene-1) deviates by $-47.8$~meV/atom, and the pristine trilayer (Graphene-2), whose central layer has neighbors on both sides, by $+163.9$~meV/atom.

Overall, the HDNNPs reproduce DFT energies with test-set accuracy for configurations represented in the training data but not for multilayer stacking, double interfaces, or new defect combinations. Applications to such structures require extending the training data accordingly.

\section{Conclusion}
\label{sec:conclusion}

Three system-specific HDNNPs were developed for Si/graphene interfaces, graphene, and bulk Si. The descriptor, network, and optimizer settings of each potential were determined by a sequential five-stage hyperparameter screening. All three potentials share eight radial parameter pairs combined with both narrow and wide angular symmetry functions and the hyperbolic-tangent activation function, whereas the optimal angular exponents, scaling mode, cutoff function, cutoff radius, and Kalman-filter parameters were found to be system dependent. Among the screened parameters, the minimum process noise of the Kalman filter had the largest influence on accuracy.

The final potentials reproduce the DFT reference with test energy RMSEs of 0.989, 0.724, and 4.268~meV/atom and test force RMSEs of 155.0, 66.2, and 128.2~meV\,\AA$^{-1}$ for the Si/graphene, graphene, and bulk-Si models, respectively. The training and test errors are nearly identical for all three models, indicating small generalization gaps. The graphene potential is the most accurate. The larger force error of the Si/graphene potential reflects the complexity of its reference data, which combine covalent Si--Si and C--C bonding, interfacial Si--C interactions, van der Waals interactions, and the structural disorder of amorphous Si. The bulk-Si potential improved only marginally during hyperparameter screening and extended training, suggesting that its accuracy is limited by the reference data and the descriptor rather than by the optimization. Independent validation shows that the HDNNPs retain test-level accuracy for structures represented in the reference data but deviate by up to 163.9~meV/atom for configurations absent from it, such as multilayer graphene and double interfaces. The potentials should therefore be applied within the configurational domain of their reference data.

Because the HDNNP accuracy is limited primarily by the coverage of the reference data, the potentials can be improved systematically without modifying the network architecture. Future work will extend the reference datasets to further improve the accuracy and transferability of the HDNNPs. Active learning strategies that identify poorly represented configurations during molecular-dynamics simulations offer a systematic route to this extension and to reducing the force error of the interface potential. 
\section{acknowledgments}
\label{sec:acknowledgments}

This work utilized computational resources provided by the Wulver High-Performance Computing (HPC) cluster at the New Jersey Institute of Technology (NJIT) and the Expanse supercomputer through the Advanced Cyberinfrastructure Coordination Ecosystem: Services and Support (ACCESS) program. This research was supported by the National Science Foundation (NSF) under Grant No.~CMMI-2237990. Computational resources on Expanse were allocated through ACCESS under Project Nos.~DMR180013 and MAT250009.

\textbf{R.H.}: Conceptualization, Simulation, Investigation, Data curation, Model development, Formal analysis, and Writing\textendash original draft.
\textbf{D.D.}: Supervision and Funding acquisition.
Both authors contributed to Writing\textendash review \& editing and approved the final version of the manuscript.

The authors declare no competing interests.

\section{data availability}

The data that support the findings of this study are openly available in a GitHub repository~\cite{HDNNPrepo}.

\bibliography{apssamp}

\end{document}